\documentclass[preprint,3p]{elsarticle}

\usepackage{color}
\usepackage{array}
\usepackage{amssymb}
\usepackage{amsmath}
\usepackage{makecell}
\usepackage{appendix}
\usepackage[table]{xcolor}
\usepackage{caption}
\usepackage{colortbl}
\usepackage{multicol}
\usepackage{url}
\usepackage{float}
\usepackage[T1]{fontenc}
\usepackage{multirow}

\definecolor{siggreen}{RGB}{198,224,180}
\definecolor{nonsiggray}{gray}{0.85}

\usepackage[normalem]{ulem}

\newtheorem{Ex}{Example}

\usepackage{booktabs}

\newtheorem{proofhead}{Proof}

\biboptions{sort&compress}
\journal{Mechanical Systems and Signal Processing}

\begin{document}

\begin{frontmatter}

\title{Kurtosis-inspired robust machine health indicators under non-Gaussian noise environment}

\author[inst1]{Aleksandra Grzesiek}\author[inst2]{Daniel Kuzio\corref{cor1}}
\author[inst1]{Justyna Witulska}
\author[inst2]{Rados{\l}aw Zimroz}
\author[inst3]{Tomasz Barszcz}
\author[inst1]{Agnieszka Wy{\l}oma{\'{n}}ska}

\cortext[cor1]{Corresponding author. Email: daniel.kuzio@pwr.edu.pl}

\affiliation[inst1]{organization={Faculty of Pure and Applied Mathematics, Hugo Steinhaus Center, Wroclaw University of Science and Technology},
            addressline={Hoene-Wronskiego 13c},
            city={Wroclaw},
            postcode={50-376},
                 country={Poland}}
                                  \affiliation[inst2]{organization={Faculty of Geoengineering, Mining and Geology, Wroclaw University of Science and Technology},
            addressline={Na Grobli 15},
            city={Wroclaw},
            postcode={50-421},
            country={Poland}}
                              \affiliation[inst3]{organization={Faculty of Mechanical Engineering and Robotics, Department of Robotics and Mechatronics, AGH University of Krakow},
            addressline={al. A. Mickiewicza 30},
            city={Krakow},
            postcode={30-059},
            country={Poland}}

\begin{abstract}
Kurtosis is a widely used measure of distribution shape and non-Gaussianity. While the classical sample kurtosis is extensively applied as a time-domain health indicator (HI) for local damage detection in rotating machinery, its reliance on the fourth moment makes it highly sensitive to non-Gaussian background noise. To overcome this limitation, this work explores alternative kurtosis-inspired population parameters and their sample estimators. We classify such metrics into four categories: (1) moment-based measures with sample modification, where outlier mitigation precedes estimation; (2) quantile- and tail-based measures; (3) L-moment-based measures; and (4) LQ-moment measures. While category (1) relies on signal conditioning prior to classical calculation, categories (2)-(4) introduce alternative parameters designed to capture heavy-tailed impulsiveness. Despite mathematical differences, all evaluated measures quantify distribution shape and tail heaviness against a standard Gaussian reference benchmark. Here, the corresponding sample estimators are adapted into the time-domain HI framework for local damage detection. Their performance is evaluated via Monte Carlo simulations under $\alpha$-stable and Gaussian contaminated noise, tracking healthy baselines and developing damage signatures. Quantitative metrics establish clear limitations of the discussed HIs, and their diagnostic capabilities are validated using benchmark vibration data.
\end{abstract}

\begin{keyword}

classical kurtosis \sep robust kurtosis  \sep health indicator \sep robust health indicator \sep non-Gaussian signal \sep local damage detection 
\end{keyword}

\end{frontmatter}

\section{Introduction}
Kurtosis provides a statistical measure of impulsiveness and distribution shape, with a specific focus on tail heaviness, which is commonly associated with leptokurtic distributions. In rotating machinery condition monitoring, the classical estimator of kurtosis is applied as a time-domain health indicator (HI) for local damage detection, calculated from the raw vibration signals. The main advantage of kurtosis-based HI lies in its mathematical simplicity and minimal computational cost, which enable straightforward implementation in real monitoring systems. Beyond utilizing kurtosis as an HI, its classical sample estimator has also been applied across frequency and time-frequency signal representations through established diagnostic tools such as spectral kurtosis and the kurtogram \cite{ANTONI2006308}. When the signal of interest (SOI) is corrupted solely by stationary Gaussian noise, classical sample kurtosis-based approaches, applied in the time, frequency, or time-frequency domains, serve as effective techniques for local damage detection.

Vibration signals are conventionally modeled as a combination of the SOI and non-informative background noise \cite{randall2001relationship}. Although analytical frameworks routinely assume Gaussian characteristics for the noise component \cite{randall2001relationship}, real-world industrial environments frequently introduce disturbances that are non-Gaussian and  impulsive \cite{Yu2013155}. In practice, diagnostic signals are routinely corrupted by non-fault impulsiveness originating from routine mechanical tasks such as crushing \cite{Wylomanska20165612}, cutting, packaging \cite{Cocconcelli2012667}, compression \cite{Barszcz2013473}, sieving \cite{Duda-Mroz2021}, and milling \cite{Kharchenko201725}. Beyond process-induced impacts, high-amplitude outliers frequently stem from instrumentation artifacts, including sensor degradations \cite{Jablonski2013248}, electromagnetic interference \cite{Mauricio2020,Smith2016371}, and control system transients \cite{Wodecki2025597}. Under such conditions, classical sample kurtosis loses its diagnostic efficiency. A single non-fault impulse can cause an artificial increase in the sample kurtosis, generating false alarms and conveying misleading diagnostic information that masks true mechanical degradation.

To address non-Gaussian noise in condition monitoring, research over the past decade has followed two strategies. The first approach relies on signal preprocessing to suppress non-Gaussian behavior and mitigate its impact prior to applying classical diagnostic metrics, see e.g. \cite{ZHOU2022117297, UMAMAHESWARI2017296,BORGHESANI201651,BHANUSHALI2025103310,KUZIO2026103077}. The second approach focuses on developing robust methods that inherently exhibit low sensitivity to extreme outliers, thereby minimizing the influence of non-fault impulsive shocks. In this article, we follow the second strategy and specifically focus on HI design algorithms. Thus, we limit our discussion to robust approaches used in HI methodologies. Nevertheless, robust methods have also found widespread applications across other areas of condition monitoring, such as informative frequency band selection, see e.g. \cite{ZULAWINSKI2024111367}.

Robust HI design constitutes a main research direction aimed at addressing the non-Gaussianity of the diagnostic signals.  As highlighted by Zhou et al. \cite{ZHOU2022117297}, classical indicators, such as kurtosis, peak-to-peak, and root mean square, degrade severely under non-Gaussian interference, underscoring the necessity for robust statistical alternatives. To decouple non-stationary effects from underlying impulsiveness, Antoni et al. \cite{ANTONI2019290} introduced condition indicators capable of independently tracking cyclostationary and non-Gaussian degradation symptoms. Further advancements in robust spectral indicators include divergence metrics computed on cyclic spectral coherence (CSC) maps using Spearman and Trimmed covariance estimators \cite{KUZIO2025113166}, alongside CSC-based performance indicators for validation \cite{ZULAWINSKI2024111367}. The vulnerability of second-order cyclostationary indicators to severe impulsive noise was systematically evaluated by Borghesani et al. \cite{BORGHESANI2017378}, while Peng et al. \cite{PENG2023110351} extended blind deconvolution frameworks to construct HIs under highly impulsive noise. A broader overview of recent HI design paradigms is discussed in \cite{ZHOU2024109356}. Alongside robust statistical formulations, artificial intelligence  and deep learning architectures have gained significant traction for HI extraction. Contemporary trends demonstrate a clear shift toward deep generative and regression models, including transformer quantile regression neural networks for prognosis \cite{10796172}, unsupervised feature learning strategies \cite{GUO2022108573}, deep Bayesian integrated frameworks \cite{kim2024deep}, and deep neural network prognostic pipelines combining random forest with principal component analysis \cite{AMIN2025104357}. A comprehensive survey detailing the operational challenges of artificial intelligent-driven health monitoring is provided in \cite{app151910494}. 

However, both mentioned strategies for dealing with non-Gaussian distributed signals in condition monitoring (signal preprocessing and application of robust approaches) carry a significant computational burden. Preprocessing techniques rely on complex data transformations and sensitive hyper-parameters, whereas robust algorithms often demand excessive computational time. The associated computational overhead limits their application in real-time online monitoring systems. Hence, a clear research gap remains: the need for simple, robust methods that preserve the low computational complexity of classical algorithms while offering high resilience to impulsive noise. In the context of HI construction, a natural strategy is to adopt population parameters that convey information similar to classical metrics while their sample estimators remain significantly less sensitive to non-fault outliers. Since kurtosis is one of the most widely used metrics in this domain, we propose replacing it within the HI framework with kurtosis-inspired population parameters discussed in different areas. 

The literature provides several parameters that, similarly to classical kurtosis, characterize the shape and tail properties of probability distributions while being less sensitive to extreme observations. Such  parameters have found applications in a wide range of fields, including hydrology, meteorology, and economics, where they have been used for distribution modeling, flood-frequency and extreme-value analysis, as well as for the characterization of financial returns and earnings distributions
\cite{VogelFennessey1993,HoskingWallis1997,MudholkarHutson1998, Ahmad2011,Bilkova2019,BilkovaMala2012,KimWhite2004,Bono2020,
Engbom2022}. A number of such alternatives have been proposed in the literature. In this study, we restrict the analysis to ten representative examples, namely: Trimmed kurtosis, Winsorized kurtosis, Moors kurtosis \cite{Moors1988}, Hogg kurtosis \cite{Hogg1974}, Crow-Siddiqui kurtosis \cite{CrowSiddiqui1967}, L-kurtosis \cite{Hosking1990}, TL-kurtosis \cite{ElamirSeheult2003}, and three LQ-kurtosis variants based on the median, Trimmed and Gastwirth location functionals \cite{MudholkarHutson1998}. However, it is worth mentioning that other approaches have also been considered in the literature, including parametric classes of quantile-based kurtosis measures \cite{Groeneveld1998}, alternative robust kurtosis families based on absolute deviations \cite{SeierBonett2003}, and decoupled robust measures of left and right tail weight \cite{BrysHubertStruyf2006}. In the field of condition monitoring, one of those alternatives, namely the L-kurtosis,  has already been introduced as a robust alternative to classical kurtosis for rolling-element bearing fault detection \cite{Liu2018}. More recently, L-kurtosis-based measures have also been proposed as health indicators \cite{Tang2026}. In addition, L-kurtosis has been incorporated into diagnostic methods such as L-kurtogram-based analysis and L-kurtosis-based filtering \cite{Ming2020,Ming2024}. However, to the best of our knowledge, a systematic comparison of a broader set of robust kurtosis-related measures as health indicators under different non-Gaussian background noise conditions has not yet been studied.

In this article, first, we recall the definitions of ten kurtosis-inspired population parameters discussed above. As mentioned, similar to classical kurtosis, such parameters characterize distribution shape; however, they remain well-defined for non-Gaussian heavy-tailed distributions, whereas classical kurtosis is strictly constrained by the required existence of the fourth moment. Consequently, we refer to them as robust alternatives to classical kurtosis and classify them into four distinct categories: (1) moment-based measures with sample modification, where outlier mitigation precedes standard estimation, (2) quantile- and tail-based measures, (3) L-moment-based measures, and (4) LQ-moment measures. While category (1) relies on signal conditioning prior to classical calculation, categories (2)--(4) introduce alternative population parameters designed to capture heavy-tailed impulsiveness, along with their sample counterparts. For each population parameter, we define its corresponding sample estimator and demonstrate its natural adaptation into the HI framework. The evaluation of  the proposed robust HIs is performed using synthetic signals under two distinct noise scenarios. In the first scenario, the background noise follows the $\alpha$-stable distribution \cite{stable1}, a broad class of continuous distributions where non-Gaussian behavior is governed by the stability parameter $\alpha$. Since $\alpha$-stable models are widely established in condition monitoring for modeling vibration signals (see e.g. \cite{ZULAWINSKI2024111367}), this scenario serves as a primary benchmark in our analysis. In the second, more intuitive scenario, the background noise is modeled as Gaussian noise contaminated by sparse impulses of fixed amplitude. This setup provides full control over both the number and magnitude of the impulses, unlike the $\alpha$-stable model, where $\alpha$ quantifies "the departure" from Gaussianity without explicitly determining the exact number or amplitude of the resulting outliers.

Robust alternatives to classical kurtosis are evaluated on an adapted signal model incorporating SOI (represented by a series of cyclic impulses imitating a fault component) and non-Gaussian background noise under the two aforementioned scenarios. Our analysis focuses on the behavior of robust HIs for healthy signals (i.e., without SOI) as well as under increasing fault. Visual inspection of HI trajectories is reinforced by a rigorous evaluation using selected metrics of HI evaluation (monotonicity, trendability, robustness, finesse score, and sensitivity to early stage damage), clearly highlighting the most effective measures and their respective limitations.  Furthermore, we analyze the computational efficiency of the discussed robust HIs, a critical aspect for practical real-time monitoring. The effectiveness of the proposed methodology is further validated on benchmark laboratory data that exhibit "light" non-Gaussian behavior. In this case, beyond the evaluation metrics applied to the synthetic data, the high separability of the discussed robust HIs between healthy and faulty regimes is also demonstrated. This aspect is crucial for detecting the exact point at which a machine transitions from a healthy state to early-stage damage.

Rather than identifying a single universally superior robust HI, our objective is to demonstrate the performance of the discussed robust HIs under impulsive noise regimes and to offer  recommendations for practitioners seeking resilient alternatives to classical kurtosis. Notably, our findings indicate that none of the ten robust measures performs best with respect to all considered criteria, nevertheless, some of them provide a favorable compromise between robustness and sensitivity and can therefore be recommended for specific monitoring conditions. This study focuses on comparing the selected robust kurtosis-inspired measures with classical kurtosis, which is used as the reference measure throughout the analysis. A comparison with other state-of-the-art approaches to robust health indicator design is beyond the scope of this work.

The main contributions and novelty of this work are summarized as follows:
\begin{itemize}
    \item Ten kurtosis-inspired population parameters  defined for non-Gaussian heavy-tailed distributions  are systematically classified into four distinct categories, and their sample estimators are defined as robust time-domain HIs for signals with impulsive background noise. A comprehensive summary of the discussed population parameters and corresponding estimators is presented in Tab.~\ref{tab:robust_kurtosis_summary_table} in \ref{app_tab}.
    \item The proposed robust HIs are evaluated using synthetic signals generated from an adapted model under two distinct non-Gaussian background noise regimes: an $\alpha$-stable noise process and a Gaussian contaminated model.
    \item The robust HIs are analyzed under both fault-free baseline stability and progressive fault growth using five quantitative criteria (monotonicity, trendability, robustness, finesse score, and early-stage damage sensitivity), combined with computational time analysis to assess real-time applicability.
    \item The proposed robust HIs are validated on a benchmark laboratory vibration dataset, which, together with the synthetic signal analysis, enables the identification of optimal robust HIs suitable for deployment in real-world environments.
\end{itemize}

The rest of the paper is organized as follows. In Section~\ref{section_theor}, ten kurtosis-inspired population parameters and their sample estimators are introduced, alongside an overview of their integration into the HI framework. Section~\ref{model} details the signal model and examines the baseline behavior of the sample estimators in the absence of SOI. This formulation provides the foundation for Section~\ref{sec:efficiency-synthetic}, where the diagnostic performance of the robust HIs is evaluated on synthetic signals from the two discussed scenarios. Section~\ref{comparison} presents a quantitative performance evaluation of the proposed HIs based on the five aforementioned metrics for synthetic signals. In Section~\ref{benchmark}, the practical effectiveness of the methodology is verified using benchmark experimental datasets. Finally, the last section concludes the article and outlines potential directions for future research. \ref{app_tab} provides a summary table of the discussed population parameters and their corresponding sample estimators for practical reference. In addition, for readers' convenience, we include the codes for the discussed robust measures on GitHub. In \ref{appx_simul}, we present additional plots for synthetic signals, whereas in \ref{app:definitions} definitions of the performance metrics for the comparison of HIs are presented. In \ref{app:rankings}, we present the additional analysis for synthetic signals, giving the ranks of the discussed estimators for specific performance metrics. \ref{appx_XJTU} presents additional results for the benchmark data set.
\section{Theoretical background}\label{section_theor}

This section outlines the kurtosis-inspired metrics evaluated in this study. We start with the classical definition of kurtosis and its standard calculation for sampled data, followed by robust alternatives designed to resist non-Gaussian noise and impulse disturbances. Throughout this article, theoretical quantities defined for an underlying random variable $X$ are referred to as \textit{population parameters}, while their practical counterparts computed from finite measured signals are termed \textit{sample estimators}.

All considered population parameters share the same core objective as classical kurtosis: quantifying probability concentration and tail heaviness by comparing the distribution shape against a standard normal baseline. For this reason, we regard them as \textit{kurtosis-inspired parameters}. However, they differ in their mathematical foundations, moving away from higher-order moments toward quantile positions or linear combinations of order statistics. Because these structural changes serve to mitigate the impact of extreme outliers, we specifically refer to them as \textit{robust population parameters}. Finally, we discuss how the sample estimators of the discussed population parameters can be adopted into robust time-domain HIs for condition monitoring.

\subsection{Kurtosis and its classical estimator}

Kurtosis is a classical measure of distributional shape related to the occurrence of observations far from the mean. Higher kurtosis is typically associated with heavier tails and a greater tendency to generate extreme observations, whereas lower kurtosis indicates a smaller contribution of extreme values to the overall variability of the distribution. To define kurtosis formally, let $X$ be a random variable with mean $\mu$. Its $r$-th central moment is given by
\begin{equation}
    \mu_r = \mathbb{E}\left[(X-\mu)^r\right].
\end{equation}

For a non-degenerate distribution,  i.e., a distribution that is not concentrated at a single point, the variance $\mu_2=\sigma^2$ is positive. Assuming additionally that the fourth central moment $\mu_4$ is finite, the classical population kurtosis is defined as follows
\begin{equation}
    \label{eq:kurtosis}
    K =
    \frac{\mu_4}{\mu_2^2}
    =
    \frac{\mathbb{E}\left[(X-\mu)^4\right]}
         {\left(\mathbb{E}\left[(X-\mu)^2\right]\right)^2}.
\end{equation}

The normalization by $\mu_2^2$ makes kurtosis dimensionless and independent of the scale of $X$. Since for the Gaussian distribution $K=3$, kurtosis is also sometimes expressed as excess kurtosis, $K_{\mathrm{exc}} = K-3$, which is equal to zero for the Gaussian distributed random variable $X$. For a finite sample $\mathbf{x}=\{x_1,\ldots,x_N\}$, where $N$ denotes the number of observations, the classical sample estimator of kurtosis $K$ is given by the formula
\begin{equation}
    \widehat{K} = \frac{m_4}{m_2^2},
    \label{eq:classical_sample_kurtosis}
\end{equation}
where $m_2$ and $m_4$ denote the second and fourth sample central moments, respectively, and $\bar{x}$ denotes the sample mean, namely
\begin{equation}
    m_2 =
    \frac{1}{N}
    \sum_{i=1}^{N}
    (x_i-\bar{x})^2, \quad
    m_4 =
    \frac{1}{N}
    \sum_{i=1}^{N}
    (x_i-\bar{x})^4, \quad
    \bar{x} = \frac{1}{N}\sum_{i=1}^{N}x_i.
\end{equation}

The main practical limitation of the estimator given in Eq.~\eqref{eq:classical_sample_kurtosis} results from the fourth-power term in the numerator. Observations with large deviations from the sample mean can therefore have a dominant influence on the estimated value, and even a single outlier may cause a substantial change in the kurtosis estimate \cite{KimWhite2004,HubertDebruyne2009,Bastianin2019}.

\subsection{Robust alternatives to classical kurtosis}
\label{subsec:robust_alternatives}

As mentioned, the classical sample kurtosis is heavily distorted by  extreme values. To address this, two main strategies can be used: either to clean the sample data before calculating the standard sample estimator of kurtosis or to use alternative mathematical definitions of shape. In the second scenario, in this article we propose to use the robust kurtosis-inspired population parameters. Accordingly, the evaluated measures are grouped into four categories: (1) moment-based measures with sample modification, (2) quantile- and tail-based measures, (3) L-moment-based measures, and (4) LQ-moment-based measures. 

\subsubsection{Moment-based measures with sample modification} \label{sec:momentbased}

The first group introduces robustness directly at the sample level by modifying the observations before the classical moment-based estimator is calculated. Rather than defining a completely new population parameter describing distributional shape, this approach retains the classical moment-based concept of classical sample kurtosis and reduces the influence of extreme observations through sample
modification. Two common approaches are trimming and winsorization. Let $x_{(1)} \leq x_{(2)} \leq \ldots \leq x_{(N)}$ denote the ordered sample, and let $n_c = \lfloor c N \rfloor$, where $0 \leq c < 0.5$ determines the proportion of observations modified in each tail. In the Trimmed approach, the $n_c$ smallest and $n_c$ largest observations are removed. The central moments of the remaining sample are
\begin{equation}\label{trim}
    m_{r,\mathrm{tr}}
    =
    \frac{1}{N-2n_c}
    \sum_{i=n_c+1}^{N-n_c}
    \left(x_{(i)}-\bar{x}_{\mathrm{tr}}\right)^r, \quad \text{where} \quad
    \bar{x}_{\mathrm{tr}}
    =
    \frac{1}{N-2n_c}
    \sum_{i=n_c+1}^{N-n_c}x_{(i)},
\end{equation}
and the corresponding \textbf{Trimmed kurtosis} is then given by
\begin{equation}
    \widehat{K}_{\mathrm{tr}}
    =
    \frac{m_{4,\mathrm{tr}}}{m_{2,\mathrm{tr}}^2}.
    \label{eq:Trimmed_kurtosis}
\end{equation}

The trimming level $c$ controls the protection against extreme observations and, at the same time, the amount of information removed from the sample. In the second approach, extreme observations are not removed but replaced by boundary values, forming the Winsorized sample of the following form
\begin{equation}
    x_i^{(w)}
    =
    \begin{cases}
        x_{(n_c+1)}, & x_i < x_{(n_c+1)}, \\
        x_i, & x_{(n_c+1)} \leq x_i \leq x_{(N-n_c)}, \\
        x_{(N-n_c)}, & x_i > x_{(N-n_c)}.
    \end{cases}
\end{equation}

The Winsorized central moments are then given as follows
\begin{equation}
    m_{r,w}
    =
    \frac{1}{N}
    \sum_{i=1}^{N}
    \left(x_i^{(w)}-\bar{x}_w\right)^r, \quad \text{where} \quad \bar{x}_w=\frac{1}{N}\sum_{i=1}^{N}x_i^{(w)}.
\end{equation}
Finally, the corresponding
\textbf{Winsorized kurtosis} is given by the formula
\begin{equation}
    \widehat{K}_{w}
    =
    \frac{m_{4,w}}{m_{2,w}^2}.
    \label{eq:Winsorized_kurtosis}
\end{equation}
Unlike trimming, winsorization keeps the original sample size but limits the magnitude of extreme observations. Increasing $c$ improves protection against outliers but also introduces a stronger modification of the original sample.

\subsubsection{Quantile- and tail-based measures}

In contrast to the previous group, here we consider certain population parameters that may replace the measure presented in Eq.~\eqref{eq:kurtosis}. They are based on quantiles or quantile-based functionals defined for selected parts of the distribution.
Although the measures from this group do not describe the classical population kurtosis directly, they provide alternative theoretical characterizations of the tail-related shape described by this parameter. In particular, they are constructed as ratios comparing the outer parts of the distribution with its central part. 

To standardize the notation, let $Q_X(\zeta)$ be the $\zeta$-th quantile of the distribution of $X$, for $0<\zeta<1$ while $\widehat{Q}_X(\zeta)$ be the empirical quantile calculated for a random sample $\mathbf{x}=\{x_1,\ldots,x_N\}$\footnote{The empirical $\zeta$-th quantile is defined as $\widehat{Q}_X(\zeta)=\widehat{F}_N^{-1}(\zeta)=\inf\left\{z : \widehat{F}_N(z) \geq \zeta\right\}$, $0<\zeta<1$, where  $ \widehat{F}_N(z)=\frac{1}{N}\sum_{i=1}^{N}\mathbb{I}(x_i \leq z)$ is the empirical cumulative distribution function for sample $\mathbf{x}$.}.

The first measure in this group is \textbf{Moors kurtosis} \cite{Moors1988}, defined at the population level by the following formula
\begin{equation}\label{moors}
    K_{\mathrm{M}}
    =
    \frac{
    \left(Q_X(3/8)-Q_X(1/8)\right)
    +
    \left(Q_X(7/8)-Q_X(5/8)\right)}
    {Q_X(6/8)-Q_X(2/8)}.
\end{equation}
The numerator describes the spread in the outer parts of the distribution, while the denominator represents its central part. Since the measure is based only on quantiles, it does not require the existence of any moments of the random variable $X$. For a non-degenerate distribution, the denominator is positive and the measure is well defined. In the standard Gaussian distribution case, the population value of $K_{\mathrm{M}}$ is approximately $1.233$ \cite{Bastianin2019}. The sample estimator of the measure defined in Eq. (\ref{moors}) is obtained by replacing the population quantiles with their empirical counterparts,
\begin{equation}
    \widehat{K}_{\mathrm{M}}
    =
    \frac{
    \left(\widehat{Q}_X(3/8)-\widehat{Q}_X(1/8)\right)
    +
    \left(\widehat{Q}_X(7/8)-\widehat{Q}_X(5/8)\right)}
    {\widehat{Q}_X(6/8)-\widehat{Q}_X(2/8)}.
    \label{eq:moors_kurtosis}
\end{equation}
Another population parameter based on a similar idea was proposed by Hogg \cite{Hogg1974}. Instead of individual quantiles, it uses averages over selected parts of the distribution. Namely, for a given fraction $c$, we define the lower and upper tail as follows
\begin{equation}
    L_{c}
    =
    \frac{1}{c}
    \int_{0}^{c}
    Q_X(u)\,du,
    \qquad
    U_{c}
    =
    \frac{1}{c}
    \int_{1-c}^{1}
    Q_X(u)\,du,
\end{equation}
and the population \textbf{Hogg kurtosis} is then given by the formula
\begin{equation}\label{Hogg}
    K_{\mathrm{H}}
    =
    \frac{
    U_{0.05}-L_{0.05}}
    {U_{0.50}-L_{0.50}}.
\end{equation}
The above measure compares the separation between the upper and lower tails with the corresponding separation between the two halves of the distribution. It does not require the existence of second- or higher-order moments of the given random variable $X$, but the corresponding tail averages have to be finite. A sufficient condition for this is the existence of the first absolute moment, i.e., $\mathbb{E}|X|<+\infty$. For a non-degenerate distribution with finite corresponding tail averages, the denominator in Eq.~\eqref{Hogg} is positive, and thus the population Hogg kurtosis is well defined. For the standard Gaussian distribution, the value of $K_H$ is approximately equal to $2.585$ \cite{Bastianin2019}. For a finite sample, let $n_{c}=\lfloor c N\rfloor$, and let us introduce
\begin{equation}
    \widehat{L}_{c}
    =
    \frac{1}{n_{c}}
    \sum_{i=1}^{n_{c}}x_{(i)},
    \qquad
    \widehat{U}_{c}
    =
    \frac{1}{n_{c}}
    \sum_{i=N-n_{c}+1}^{N}x_{(i)},
\end{equation}
where $x_{(1)} \leq x_{(2)} \leq \ldots \leq x_{(N)}$ is the ordered sample. The corresponding sample estimator has the following form
\begin{equation}
    \widehat{K}_{\mathrm{H}}
    =
    \frac{
    \widehat{U}_{0.05}-\widehat{L}_{0.05}}
    {\widehat{U}_{0.50}-\widehat{L}_{0.50}}.
    \label{eq:hogg_kurtosis}
\end{equation}
Finally, the \textbf{Crow--Siddiqui kurtosis} \cite{CrowSiddiqui1967} is the last quantile-based population measure in this group, and it is defined as follows
\begin{equation}\label{KCS}
    K_{\mathrm{CS}}
    =
    \frac{
    Q_X(0.975)-Q_X(0.025)}
    {Q_X(0.75)-Q_X(0.25)}.
\end{equation}
It compares the width of the outer part of the distribution with its interquartile range. Similarly to Moors kurtosis, this measure is based only on quantiles and therefore does not require the existence of any moments of the random variable $X$. For a non-degenerate distribution, the denominator is positive, and thus the population Crow--Siddiqui kurtosis is well defined. For the standard Gaussian distribution, the population value of $K_{\mathrm{CS}}$ is approximately equal to $2.906$ \cite{Bastianin2019}. The corresponding sample estimator is given by the formula
\begin{equation}
    \widehat{K}_{\mathrm{CS}}
    =
    \frac{
    \widehat{Q}_X(0.975)-\widehat{Q}_X(0.025)}
    {\widehat{Q}_X(0.75)-\widehat{Q}_X(0.25)}.
    \label{eq:crow_siddiqui_kurtosis}
\end{equation}

\subsubsection{L-moment-based measures}

The third group defines alternative population parameters of distributional shape based on L-moments which are constructed as linear combinations of order statistics rather than powers of deviations from the mean \cite{Hosking1990,Bastianin2019}. The population L-moment of order $r$ is defined by the formula
\begin{equation}
    \lambda_r
    =
    \frac{1}{r}
    \sum_{j=0}^{r-1}
    (-1)^j
    \binom{r-1}{j}
    \mathbb{E}
    \left[
        X_{r-j:r}
    \right],
    \label{eq:l_moment}
\end{equation}
where $X_{i:r}$ denotes the $i$-th order statistic of a random sample $X_1,\ldots,X_r$, i.e., a sequence of independent and identically distributed random variables from the same distribution. The L-moments are well defined when the corresponding expectations of the order statistics are finite. A sufficient condition for the existence of L-moments of any order is $\mathbb{E}|X_1|<+\infty$.

The second L-moment $\lambda_2$ can be interpreted as a measure of scale since it is defined as one half of the expected difference between the larger and smaller observation in an ordered sample of size two. The fourth L-moment $\lambda_4$, in turn, describes the shape of the distribution by combining the outer and inner order statistics of an ordered sample of size four. For a non-degenerate distribution we have $\lambda_2>0$, and assuming that $\lambda_2$ and $\lambda_4$ are finite, the population \textbf{L-kurtosis} is defined as
\begin{equation}
    K_{\mathrm{L}}
    =
    \frac{\lambda_4}{\lambda_2}=\frac{\frac{1}{4}
    \mathbb{E}
    \left[
        X_{4:4}-3X_{3:4}+3X_{2:4}-X_{1:4}
    \right]}{\frac{1}{2}
    \mathbb{E}
    \left[
        X_{2:2}-X_{1:2}
    \right]}.
    \label{eq:l_kurtosis_population}
\end{equation}
For the standard Gaussian distribution it is approximately equal to $0.123$ \cite{Bastianin2019}. For a finite sample $\mathbf{x}=\{x_1,\ldots,x_N\}$, let $x_{(1)} \leq x_{(2)} \leq \ldots \leq x_{(N)}$ denote the corresponding ordered observations. Then, the L-moments are estimated as
\begin{equation}
    l_r
    =
    \sum_{j=0}^{r-1}
    p^{*}_{r-1,j} b_j, \  \text{where} \ 
    p^{*}_{r,j}
    =
    (-1)^{r-j}
    \binom{r}{j}
    \binom{r+j}{j}, \ 
    b_j
    =
    \frac{1}{N}
    \sum_{i=1}^{N}
    \frac{(i-1)(i-2)\cdots(i-j)}
         {(N-1)(N-2)\cdots(N-j)}
    x_{(i)},
    \label{eq:sample_l_moment}
\end{equation}
and the corresponding sample estimator of \textbf{L-kurtosis} is then given by the formula
\begin{equation}
    \widehat{K}_{\mathrm{L}}
    =
    \frac{l_4}{l_2}.
    \label{eq:l_kurtosis}
\end{equation}

Since L-moments are definied as linear functions of order statistics, L-kurtosis is less sensitive to extreme observations than classical moment-based kurtosis \cite{Hosking1990,Bastianin2019}. Moreover, the L-moment framework can be extended to Trimmed L-moments (TL-moments), in which trimming is introduced directly into the order-statistic construction \cite{ElamirSeheult2003,Bastianin2019}. Namely, the population TL-moment of order $r$ is defined as
\begin{equation}
    \lambda_r^{(s,k)}
    =
    \frac{1}{r}
    \sum_{j=0}^{r-1}
    (-1)^j
    \binom{r-1}{j}
    \mathbb{E}
    \left[
        X_{r+s-j:r+s+k}
    \right],
    \label{eq:tl_moment}
\end{equation}
where $s$ and $k$ determine the trimming in the lower and upper tails, respectively. The TL-moments are well defined when the expectations of the corresponding order statistics in Eq.~\eqref{eq:tl_moment} are finite. A sufficient condition ensuring this is $\mathbb{E}|X_1|<+\infty$. For finite $\lambda_2^{(s,k)}$ and $\lambda_4^{(s,k)}$, the corresponding population
\textbf{TL-kurtosis} is defined as
\begin{equation}
    K_{\mathrm{TL}}^{(s,k)}
    =
    \frac{\lambda_4^{(s,k)}}
         {\lambda_2^{(s,k)}}.
    \label{eq:tl_kurtosis_population}
\end{equation}
In case of a non-degenerate distribution, the scale term $\lambda_2^{(s,k)}$ is positive, so the denominator in Eq.~\eqref{eq:tl_kurtosis_population} is nonzero, and the measure is well-defined. As one can notice, TL-moments reduce to ordinary L-moments for $s=k=0$, and therefore TL-kurtosis reduces to L-kurtosis. For a finite sample, the corresponding sample estimator of the measure in Eq. \eqref{eq:tl_kurtosis_population} is given by the formula \cite{Bastianin2019}
\begin{equation}
    \widehat{K}_{\mathrm{TL}}^{(s,k)}
    =
    \frac{l_4^{(s,k)}}
         {l_2^{(s,k)}},
    \label{eq:tl_kurtosis_general}
\end{equation}
where
\begin{equation}
    l_r^{(s,k)}
    =
    \frac{1}{r\binom{N}{r+s+k}}
    \sum_{j=s+1}^{N-k}
    \sum_{i=0}^{r-1}
    (-1)^i
    \binom{r-1}{i}
    \binom{j-1}{r+s-i-1}
    \binom{N-j}{k+i}
    x_{(j)}.
    \label{eq:sample_tl_moment}
\end{equation}
A commonly used case of $s=k=1$ corresponds to excluding the smallest and largest order statistics from the TL-moment construction, and for the standard Gaussian distribution its population value, denoted as $K_{TL}^{(1,1)}$, is approximately equal to $0.062$ \cite{Bastianin2019}. The sample estimator is then denoted as $\widehat{K}_{TL}^{(1,1)}$. TL-kurtosis should not be confused with the Trimmed kurtosis introduced previously. In TL-kurtosis, trimming is part of the L-moment construction, whereas Trimmed kurtosis applies the conventional moment-based statistic to a reduced sample.

\subsubsection{LQ-moment-based measures} \label{sec:lqmoments}

The last group defines alternative population parameters of distributional shape based on LQ-moments, introduced by Mudholkar and Hutson \cite{MudholkarHutson1998} as analogues of L-moments. While ordinary L-moments are constructed from the expected values of order statistics, LQ-moments replace these expectations by quantile-based location functionals. Consequently, their definition does not require the existence of any moments of the random variable $X$, and LQ-moment-based measures can therefore also be defined without assuming that the moments of $X$ are finite. First, let us define the $r$-th population LQ-moment given by the formula \cite{MudholkarHutson1998}
\begin{equation}
    \xi_r
    =
    \frac{1}{r}
    \sum_{k=0}^{r-1}
    (-1)^k
    \binom{r-1}{k}
    \tau_{p,c}
    \left(X_{r-k:r}\right),
    \label{eq:lq_moment}
\end{equation}
where $X_{j:r}$ has the same meaning as in Eq. \eqref{eq:l_moment}, and $\tau_{p,c}$ is a quantile-based location functional of the form
\begin{equation}
    \tau_{p,c}\left(X_{j:r}\right)
    =
    p\,Q_{X_{j:r}}(c)
    +(1-2p)\,Q_{X_{j:r}}(0.5)
    +
    p\,Q_{X_{j:r}}(1-c),
    \ \text{where} \  0\leq p\leq0.5,  0\leq c\leq0.5.
    \label{eq:lq_location_general}
\end{equation}
To rewrite the location functional in another form, we use the fact, that for a continuous distribution of the random variable $X$, we have $F_X\left(X_{j:r}\right) \sim \mathrm{Beta}(j,r-j+1),$ and therefore $Q_{X_{j:r}}(u)= Q_X\left(B^{-1}_{j,r-j+1}(u)\right),$ where $B^{-1}_{j,r-j+1}(u)$ denotes the $u$-th quantile of the beta distribution with parameters $j$ and $r-j+1$. This, in turn, leads to the following alternative formula of the expression given in Eq. \eqref{eq:lq_location_general}
\cite{MudholkarHutson1998}
\begin{equation}
    \tau_{p,c}\left(X_{j:r}\right)
    =
    p\,Q_X
    \left(
        B^{-1}_{j,r-j+1}(c)
    \right)
    +
    (1-2p)\,Q_X
    \left(
        B^{-1}_{j,r-j+1}(0.5)
    \right)
    +
    p\,Q_X
    \left(
        B^{-1}_{j,r-j+1}(1-c)
    \right).
    \label{eq:lq_location}
\end{equation}
Now, analogously to the L-moment-based measure introduced in the previous section, the second and fourth LQ-moments are used to define a kurtosis-type ratio. Again, the second LQ-moment $\xi_2$ can be interpreted as a measure of scale, and the fourth LQ-moment $\xi_4$ describes distributional shape. Assuming that the distribution is non-degenerate, so that $\xi_2>0$, the population \textbf{LQ-kurtosis} is then defined as follows
\begin{equation}
    K_{\mathrm{LQ}}
    =
    \frac{\xi_4}{\xi_2}=\frac{\frac{1}{4}
    \Big[
        \tau_{p,c}(X_{4:4})
        -3\tau_{p,c}(X_{3:4})
        +3\tau_{p,c}(X_{2:4})
        -\tau_{p,c}(X_{1:4})
    \Big]}{\frac{1}{2}
    \left[
        \tau_{p,c}(X_{2:2})
        -
        \tau_{p,c}(X_{1:2})
    \right]}.
    \label{eq:lq_kurtosis_population}
\end{equation}
For a finite sample, the unknown population quantile function $Q_X$ is replaced by the empirical quantile function $\widehat{Q}_X$. Thus,
\begin{equation}
    \widehat{\tau}_{p,c}\left(X_{j:r}\right)
    =
    p\,\widehat{Q}_X
    \left(
        B^{-1}_{j,r-j+1}(c)
    \right)
    +
    (1-2p)\,\widehat{Q}_X
    \left(
        B^{-1}_{j,r-j+1}(0.5)
    \right)
    +
    p\,\widehat{Q}_X
    \left(
        B^{-1}_{j,r-j+1}(1-c)
    \right),
    \label{eq:sample_lq_location}
\end{equation}
and the sample LQ-moments are
\begin{equation}
    \widehat{\xi}_r
    =
    \frac{1}{r}
    \sum_{k=0}^{r-1}
    (-1)^k
    \binom{r-1}{k}
    \widehat{\tau}_{p,c}
    \left(X_{r-k:r}\right).
    \label{eq:sample_lq_moment}
\end{equation}

The corresponding sample estimator of \textbf{LQ-kurtosis} is therefore given by
\begin{equation}
    \widehat{K}_{\mathrm{LQ}}
    =
    \frac{\widehat{\xi}_4}
         {\widehat{\xi}_2}.
    \label{eq:lq_kurtosis}
\end{equation}

Different LQ-kurtosis measures are obtained by selecting different quantile-based location functionals. The three popular variants correspond to $(p,c)= (0,\cdot)$, $(p,c) =\left(\frac{1}{4},\frac{1}{4}\right)$, and $(p,c)=\left(0.3,\frac{1}{3}\right),$ which lead to the \textbf{median-based LQ-kurtosis} ${K}_{\mathrm{LQ,MED}}$, \textbf{trimean-based LQ-kurtosis} ${K}_{\mathrm{LQ,TRI}}$, and
\textbf{Gastwirth-based LQ-kurtosis} ${K}_{\mathrm{LQ,G}}$, respectively \cite{MudholkarHutson1998}. For $p=0$, the value of $c$ is irrelevant, since only the median term remains in the location functional. For the standard Gaussian distribution, the corresponding population values are approximately $0.116$, $0.118$, and $0.117$, respectively \cite{MudholkarHutson1998}. Their corresponding sample estimators are denoted by $\widehat{K}_{\mathrm{LQ,MED}}$, $\widehat{K}_{\mathrm{LQ,TRI}}$, and $\widehat{K}_{\mathrm{LQ,G}}$. 

Table.~\ref{tab:robust_kurtosis_summary_table} in \ref{app_tab} summarizes the population parameters and the corresponding sample estimators considered in this section. In addition, the Python codes with all sample estimators discussed in this paper are available on \textcolor{black}{GitHub}\footnote{Zenodo stable link: \url{https://doi.org/10.5281/zenodo.24265435}}.

\subsection{Constructing robust health indicators for condition monitoring}
To apply the robust kurtosis-inspired population parameters in real-world condition monitoring, we adapt them into scalar HIs. For baseline comparison, the classical time-domain health indicator relies on the standard sample kurtosis, denoted as $\hat{K}(\mathbf{x})$, calculated for a measured discrete signal frame $\mathbf{x} = \{x_1, \ldots, x_N\}$. In contrast, a robust health indicator (RHI) is constructed by replacing $\hat{K}(\mathbf{x})$ with any of the robust sample estimators, generalized here as $\hat{M}(\mathbf{x})$
\begin{equation}
    Y = \hat{M}(\mathbf{x}).
\end{equation}
The specific population parameters ($M$) and their corresponding sample estimators ($\hat{M}$) evaluated in this study are summarized in Tab.~\ref{tab:robust_kurtosis_summary_table}.

For continuous condition monitoring, the vibration signal is divided into sequential or overlapping segments $\mathbf{x}_j$, where $j = 1, 2, \ldots, M$ represents the segment index. The health index trajectory of the machine over time is then tracked as
\begin{equation}
    Y_j = \hat{M}(\mathbf{x}_j).
\end{equation}

By replacing the outlier-sensitive classical sample kurtosis $\hat{K}$ with a robust estimator $\hat{M}$, we expect that the resulting trajectory will suppress false alarms caused by non-fault transient noise spikes while preserving high sensitivity to cyclic impacts from emerging local damage.

\section{Model of the  signal }\label{model}
This section introduces the signal model used in subsequent analyses, focusing specifically on two impulsive background noise types. We evaluate the behavior of the sample estimators introduced in Section \ref{section_theor} under fault-free conditions for both noise scenarios. Analyzing the indicators under healthy conditions is essential to establish a stable baseline and verify that non-Gaussian noise alone does not trigger false alarms. Such analyses serve as a crucial starting point for assessing the diagnostic capability and robustness of the proposed HIs in the presence of local damage discussed in the next section.

In this article, we consider the model of the signal defined as follows
\begin{eqnarray}\label{model2}
X_t=s(t)+Z_t, \quad t\in\mathbb{Z},
\end{eqnarray}
where $s(t)$ is the signal of interest (SOI), and $Z_t$ is a background noise, i.e.  a sequence of independent and identically distributed (i.i.d.) random variables. In the  model (\ref{model2}), $s(t)$ is a series of individual impulses with a frequency of $\epsilon_f$, which represents a fault frequency. A single impulse is described by the formula corresponding to the decaying harmonic oscillator
\begin{equation} \label{imp_structure}
    h(t)=B\sin{(2\pi f_c t)}e^{-dt}, \quad t\geq 0,
\end{equation}
where $B$ is the amplitude of SOI. We recall that a larger $B$ value corresponds to greater damage, and $B=0$ corresponds to the healthy state of the machine; i.e., in this case $s(t)=0$ in model (\ref{model2}). In the adopted model, $f_c$ is the carrier frequency, $d$ is the decay coefficient, and $t$ represents the time. 
\subsection{Scenario 1 -  $\alpha-$stable distributed background noise}
\begin{figure}[h!]
    \centering
    \includegraphics[width=0.8\textwidth]{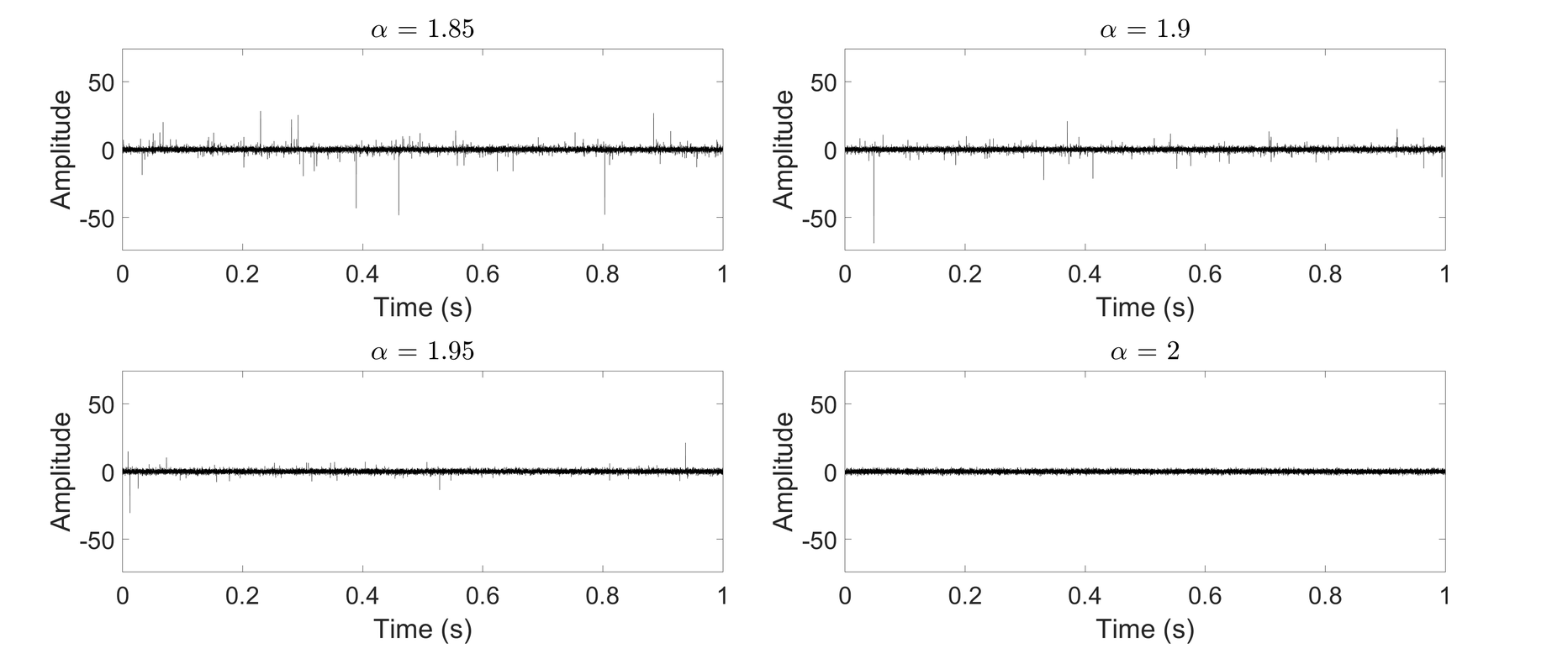}
    \caption{Example signals from the $\alpha$-stable distribution, i.e.,  signal from model (\ref{model2}) for $B=0$ (healthy case).}
    \label{fig_stable}
\end{figure}

In the first scenario, we assume that the background noise $Z_t$ is an i.i.d. sequence drawn from the general class of $\alpha$-stable distributions \cite{stable1,stable3}. The $\alpha$-stable distributions are widely used in various applications, including condition monitoring, to model background noise in diagnostic signals \cite{Zhang202621570,XU2026106505, CUI2024922}.  We assume that for each $t$, $Z_t$ follows a symmetric $\alpha$-stable distribution ($\mathcal{S}(\alpha,\sigma)$) defined by the following characteristic function
\cite{stable1}
\begin{eqnarray}
\Phi(z)=\mathbb{E}\exp\left\{iZ_tz\right\}=\exp{\left( -\sigma^{\alpha} |z|^{\alpha}\right)}, \quad \quad z \in \mathbb{R},
\end{eqnarray}
 where $0<\alpha\leq2$ is the stability parameter and $\sigma>0$ is the scale parameter. 
The parameter $\alpha$ corresponds to the heavy-tailedness of $\mathcal{S}(\alpha,\sigma)$ distribution, that is, for $\alpha<2$ the distribution has infinite second moment and belongs to the class of the heavy-tailed distributions. The $\alpha$-stable distributions belong to the class of heavy-tailed distributions, for which large observations are much more likely than in the Gaussian case. For $\alpha=2$, $\mathcal{S}(\alpha,\sigma)$ is reduced to the Gaussian one and only then the variance of this distribution is finite. This means that there are no large outliers in the signal. In Fig. \ref{fig_stable}, we present the example signals from the model (\ref{model2}) with $B=0$ (i.e. without SOI) of length $1$s with frequency sampling $25000$Hz with four different values of $\alpha$ parameter. In each case $\sigma=\dfrac{1}{\sqrt{2}}$. This value of $\sigma$ is selected to receive standard Gaussian distribution in case $\alpha=2$. It can be observed that for $\alpha < 2$, the simulated signals exhibit high-magnitude values, particularly for $\alpha = 1.85$, where multiple observations fall outside the range $[-20, 20]$. Conversely, for $\alpha = 2$, no impulsive behavior is present, as the model reduces to the standard Gaussian distribution.

\begin{figure}[!ht]
    \centering
    \includegraphics[width=0.7\textwidth]{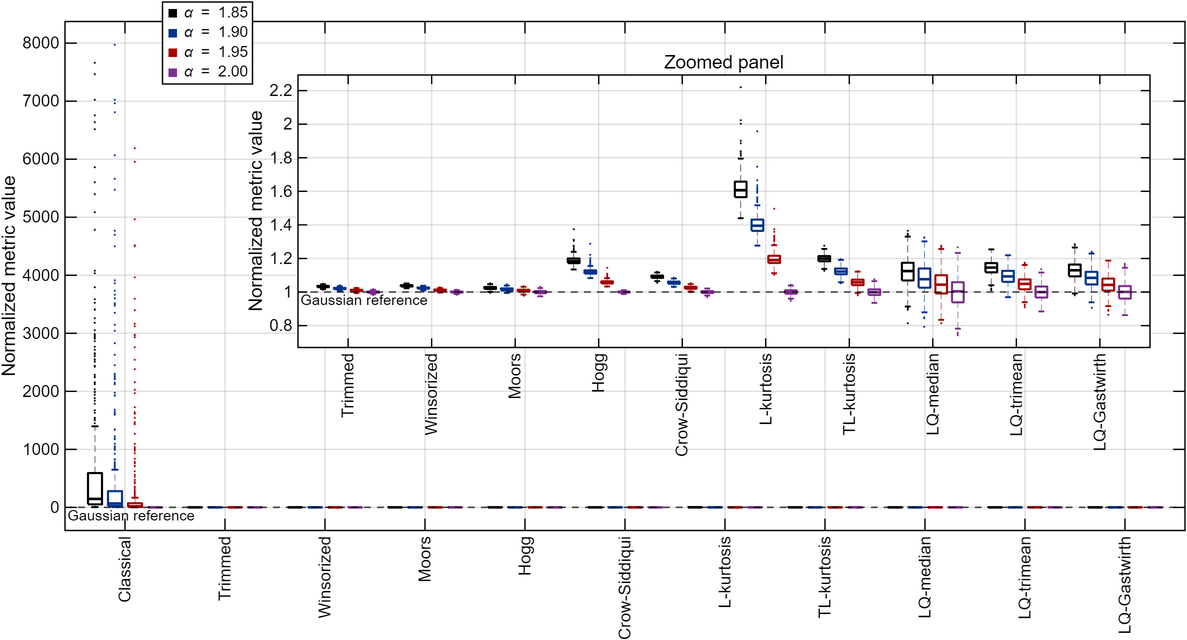}
    \caption{Normalized values of the considered estimators for the
    $\alpha$-stable distributed background noise for four values of $\alpha$ parameter. Each boxplot is based on $M=500$ Monte Carlo realizations. The values are
    normalized by the corresponding Gaussian reference obtained for
    $\alpha=2$. The zoomed panel presents the robust estimators (i.e. without
    classical kurtosis).}
    \label{fig_stable_boxplots}
\end{figure}

To investigate how the differences in the noise behavior are reflected by
the measures considered in Section \ref{section_theor}, a Monte Carlo analysis is performed. We generate $M=500$ realizations of the $\alpha$-stable distributed background noise (i.e., signals corresponding to model (\ref{model2}) without the SOI), with the same parameter choices as in Fig.~\ref{fig_stable}, and  calculate the estimators of classical kurtosis as well as the robust alternatives. The obtained results are presented in Fig.~\ref{fig_stable_boxplots}, where the main panel includes all considered measures, whereas the zoomed panel presents only the robust alternatives. Since the considered measures have different numerical scales, each value is divided by the corresponding Gaussian reference obtained for $\alpha=2$. Therefore, a normalized value equal to $1$ corresponds to the Gaussian case, while values larger than $1$ indicate how many times larger the given value is compared with its Gaussian reference. 

As expected, estimator of the classical kurtosis behaves very differently from the robust estimators. For $\alpha<2$, even the second moment of the symmetric
$\alpha$-stable distribution is infinite and, consequently, classical population kurtosis is not defined. Nevertheless, its finite-sample estimator can still be calculated, but its values become extremely large. As can be seen, even for $\alpha=1.95$, we observe the values several thousand times larger than the Gaussian reference. This confirms the very high sensitivity of classical kurtosis estimator to the outliers present in the sample. The robust estimators remain much more stable, which is visible both in their normalized values and in the considerably smaller spread of the boxplots. However, their sensitivity to changes in $\alpha$ is different. The Trimmed, Winsorized and Moors estimators are the most conservative, as they remain close to the Gaussian reference and show only small differences between the considered values of $\alpha$. Crow-Siddiqui also shows a relatively weak change. In contrast, Hogg, L-kurtosis and TL-kurtosis provide a more clear separation between the distributions. Their values increase as $\alpha$ decreases, which is consistent with the increasing heaviness of the tails. The strongest response is observed for L-kurtosis, although its variability also increases. The LQ-based measures follow the same general trend, but their spread is larger than for \mbox{L-kurtosis} and TL-kurtosis, particularly for the median-based version.

\subsection{Scenario 2- Gaussian contaminated background noise} \label{sec:scenario2_withoutsoi}
In the second scenario, we assume that the model of the background noise is defined as follows
\begin{eqnarray}\label{model11}
    Z_t=W_t+O_t,
\end{eqnarray}
where $W_t$ is a sequence of i.i.d. random variables from a Gaussian distribution $\mathcal{N}(0,\sigma=1)$ (i.e. $\mathcal{S}(2,1/\sqrt{2})$), and $O_t$ represents additive impulses (here the impulse is a single value) with an amplitude $A>0$, i.e. $O_t=A\cdot\eta_t\cdot\mathbb{I}_{t\in T}$, where $T$ is the set of time points where the added impulses appear, $\mathbb{I}_{t\in T}$ is the indicator function (i.e. $\mathbb{I}_{t\in T}=1$ if $t\in T$ and $0$ otherwise), and $\eta_t$ are i.i.d. random variables, such that $P(\eta_t=1)=P(\eta_t=-1)=0.5$.
In our analysis, we consider a simple model with a fixed number of added impulses ($p=|T|$), where each impulse independently takes a positive ($A$) or negative ($-A$) value with probability $0.5$.
 
Since the background noise $Z_t$ is assumed to have no temporal dependencies, the positioning of the impulses is irrelevant in this case. Therefore, the parameters $A$ and $p$ are the only factors that influence the sensitivity of the discussed algorithms. We decided to analyze such a background noise model to have full control over the number of additive outliers and their amplitude, in contrast to the $\alpha$-stable background noise, where the parameter $\alpha$ determines neither the exact number of large observations in the signal nor their amplitude. 

\begin{figure}[H]
    \centering
    \includegraphics[width=0.8\textwidth]{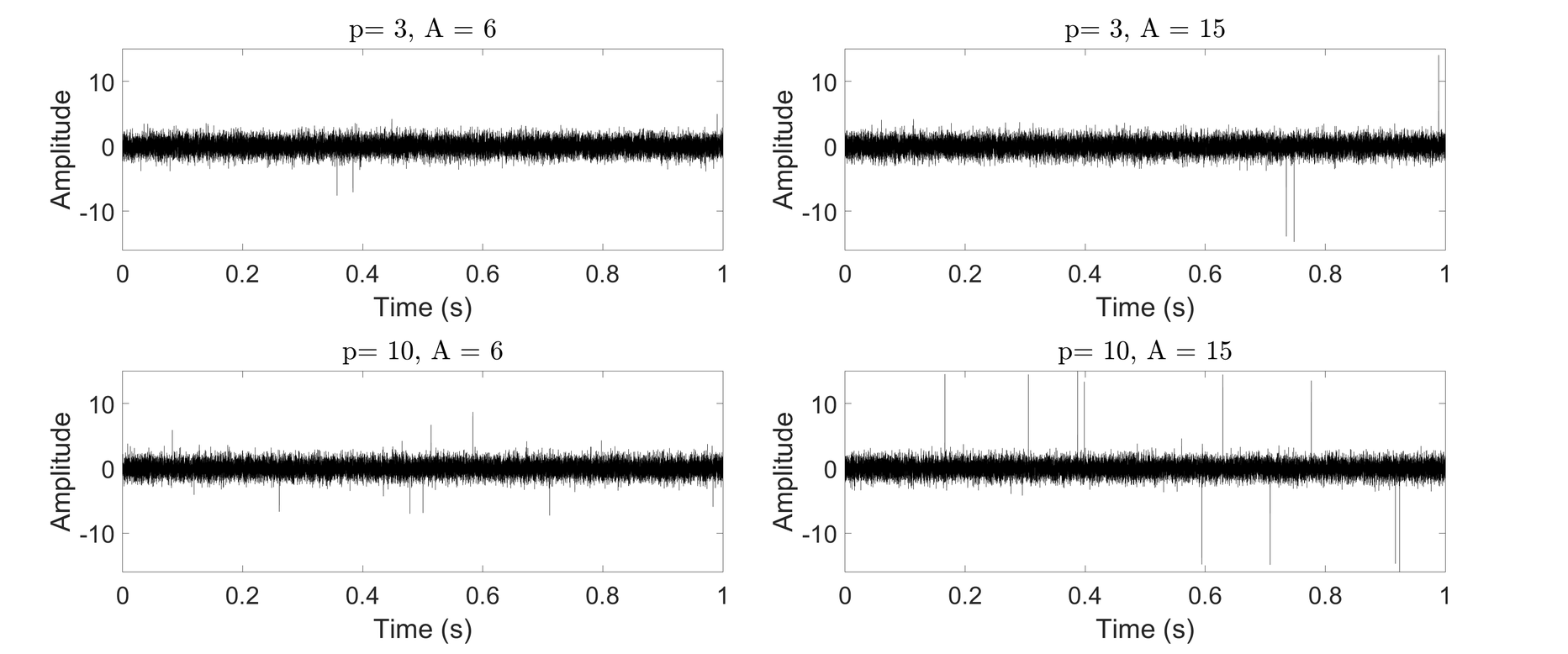}
    \caption{Example signals from the contaminated Gaussian distribution, i.e., signal from model (\ref{model2}) for $B=0$ (healthy case).}
    \label{fig_outlies}
\end{figure}

Fig. \ref{fig_outlies} shows four example signals from the model (\ref{model2}) without a SOI (i.e., for $B=0$) with selected $p$ and $A$ parameters. Similar to scenario 1, we assume that each signal has a duration of $1$s with a sampling frequency of $25000$Hz. In Fig. \ref{fig_outlies}, we present example signals from the assumed model for two different values of $p=\{3,10\}$ and two amplitudes of outliers $A=\{6,15\}$. 

\begin{figure}[!ht]
    \centering
    \includegraphics[width=0.7\textwidth]{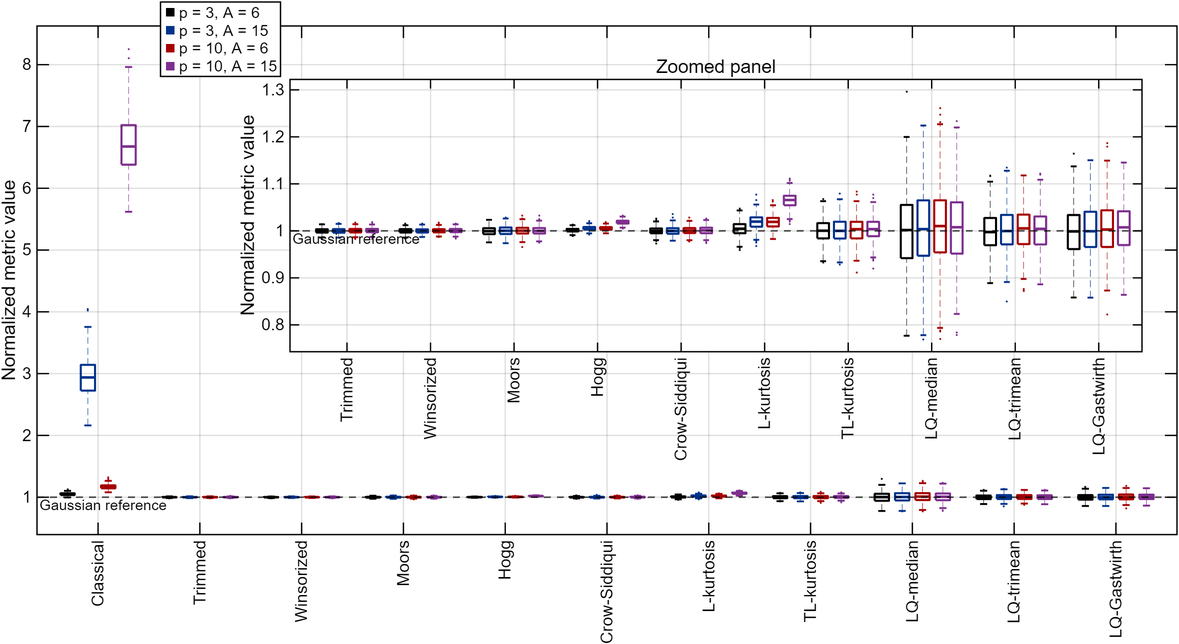}
    \caption{Normalized values of the considered estimators for the Gaussian
    contaminated background noise for four parameters' sets. Each boxplot is based on $M=500$ Monte Carlo realizations. The values
    are normalized by the corresponding Gaussian reference obtained for the
    model without outliers. The zoomed panel presents the robust estimators (i.e 
    without classical kurtosis).}
    \label{fig_outliers_boxplots}
\end{figure}

Again, to investigate how a small number of outliers affects the measures considered in Section~\ref{section_theor}, we generate $M=500$ realizations of the Gaussian contaminated background noise with the parameters $p$ and $A$ as in Fig.~\ref{fig_outlies}. Then, we calculate the estimators of classical kurtosis and the robust alternatives. Similarly to the experiment for $\alpha$-stable background noise, the obtained results are presented as the values normalized by the reference for the pure Gaussian noise, see Fig.~\ref{fig_outliers_boxplots}. Again, the main panel includes all considered estimators, whereas the zoomed panel presents only the robust alternatives. Let us notice that for the chosen parameters, only a very small part of the signal is contaminated. The value of $p=3$ corresponds to only $0.012\%$ of the observations, while $p=10$ corresponds to $0.04\%$ of the samples. In this case, the measures are expected to remain relatively close to the Gaussian reference, with normalized values close to $1$, since the disturbance is sparse and should not dominate the overall description of the background
noise. However, the results show that classical kurtosis is highly sensitive even to such a small number of outliers. Already for $p=3$ and $A=6$, its value increases above the Gaussian reference. Increasing the outlier amplitude to $A=15$ produces even stronger response - we observe the values up to four times larger than in the Gaussian case. The largest values are observed for $p=10$ and $A=15$, where the classical kurtosis is up to eight times larger than in the Gaussian case. The results also indicate that classical kurtosis is affected more strongly by the amplitude of the outliers than by their number, although increasing $p$ further increases its value. In contrast, the robust alternatives remain much closer to the Gaussian reference. The Trimmed, Winsorized, Moors, and Crow-Siddiqui estimators
show only small changes between the considered cases, which indicates that a few isolated outliers have a limited influence on them. L-kurtosis shows a stronger response, especially for larger outlier amplitudes,
while Hogg and TL-kurtosis differentiate the cases, but remain more conservative. However, the normalized values of Hogg, L-kurtosis, and TL-kurtosis are still close to the Gaussian reference on the overall scale. The LQ-based measures are centered close to the Gaussian reference, and their boxplots show a larger spread between the Monte Carlo realizations.

\section{Efficiency analysis of robust HIs for synthetic data from the adopted model}\label{sec:efficiency-synthetic}

In this section, we discuss the efficiency of the robust health indicators for the synthetic signals from the adopted model (\ref{model2}) through visual inspection of the corresponding HI trajectories (in their original scales). The quantitative performance evaluation and comparison of the discussed HIs (also based on the synthetic signals) is presented in Section \ref{comparison}. The experiment is performed as follows: we simulate signals from the model with an increasing amplitude of SOI, i.e., the $B$ parameter. For each signal independently, we apply the discussed kurtosis estimators. Then, arranging them for increasing values of $B$ (related to developing damage), we obtain the HI trajectories. We repeat this experiment using $MC$ Monte Carlo simulations to assess the general behavior of the discussed estimators. 
It is expected that for a healthy state of a machine, the derived HI is small (e.g. it is equal to $3$ for the classical estimator of kurtosis for the Gaussian-distributed signal) and increases monotonically for developing damage. Additionally, the efficient HI reacts possibly the earliest to the damage, i.e., it increases for the smallest values of $B$. Finally, the obtained HI trajectories for Monte Carlo simulations with the same parameter settings (i.e., for the fixed  parameters responsible for background noise distribution) should remain similar. The large dispersion between the trajectories can lead to an inappropriate diagnosis of the actual health state of a machine.
In each simulation experiment, the parameters of SOI (see Eq. (\ref{imp_structure})) are as follows: $B = \{0,2,4,\ldots,20\}$, $f_c = 5000$ Hz with a bandwidth of $[3500 \text{Hz}, 6500 \text{Hz}]$, $d = 3000$, and a sampling frequency of $25000$ Hz.
We assume that cyclic impulses related to the damage appear with a frequency of $\epsilon_f = 30$ Hz. 
Furthermore, we consider the number of Monte Carlo realizations $MC = 100$ of 1s duration signals.
For clear visualization, in each figure, results for particular kurtosis estimators are organized by their respective groups discussed in Section \ref{section_theor} and summarized in Tab. \ref{tab:robust_kurtosis_summary_table}. In particular, in the upper panel, we show the HI trajectories for classical kurtosis estimators with moment-based estimators with sample modification. In the second panel, we demonstrate the results for quantile- and tail-based estimators. In the third panel, L-moment-based estimators are presented. Finally, in the bottom panel, the LQ-moment-based estimators are shown.

\subsection{Scenario 1}

In this part we assume  that the background noise has the $\alpha$-stable distribution. In the analysis, we consider four different stability parameters $\alpha=\{1.85,1.9,1.95,2\}$. The example signals used for the derivation of the kurtosis estimators are presented in \ref{appx_simul} in Fig. \ref{fig_stable_with_SOI}.

\begin{figure}[H]
    \centering
    \includegraphics[width=0.8\textwidth]{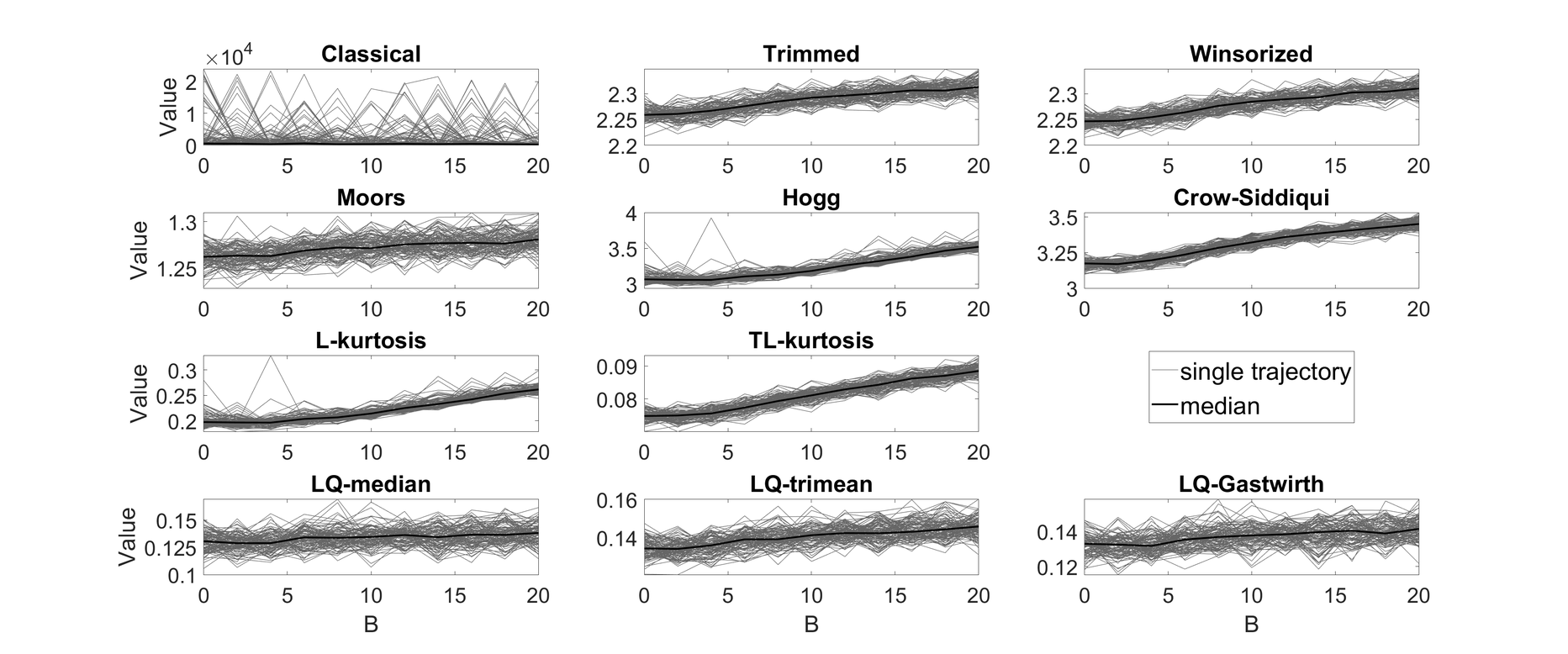}
    \caption{HI trajectories derived for simulated signals from scenario 1 with $\alpha=1.85$.}
    \label{simulated_alpha_1_85}
\end{figure}

The results for $\alpha=1.85$, are presented in Fig. \ref{simulated_alpha_1_85}. The thin gray lines represent the HI trajectories for Monte Carlo realizations, while the bold black lines represent the median of these trajectories.
Comparing the groups of estimators reveals clear differences in stability, scale, and sensitivity to developing damage. The classical kurtosis estimator is highly unstable. Individual trajectories take very large values over the whole range of $B$, and no increasing trend can be seen. In contrast,  estimators from  groups (1)-(4) remain more stable. However, their sensitivity to increase $B$ varies significantly between groups. Most of the estimators from groups (1), (2), and (3)  show a clear increasing trend from the healthy state ($B=0$) to the faulty state ($B=20$). The estimators from group (4) show relatively large dispersion (but significantly less than for the classical kurtosis estimator), and the trajectories are almost flat. 
The Trimmed and Winsorized estimators demonstrate nearly identical performance. The trajectories are generally monotonic, with a relatively small dispersion, but the overall change is also relatively small.  Moors kurtosis remains almost flat, indicating low sensitivity to the developing damage.
The Hogg and Crow-Siddiqui shows a clearer increase with $B$ than Moors, and relatively small dispersion between the  trajectories, except for a single anomaly for Hogg for $B=4$. 
Both L-kurtosis and TL-kurtosis are increasing for developing fault 
with relative small dispersion. 
However, L-kurtosis presents single unstable trajectory, whereas TL-kurtosis gives a smoother and more stable increasing trend. All three estimators in group (4) behave similarly. They remain almost constant over the considered range of $B$ and show relatively large dispersion, which indicates a low sensitivities to increasing SOI amplitude.

\begin{figure}[H]
    \centering
    \includegraphics[width=0.8\textwidth]{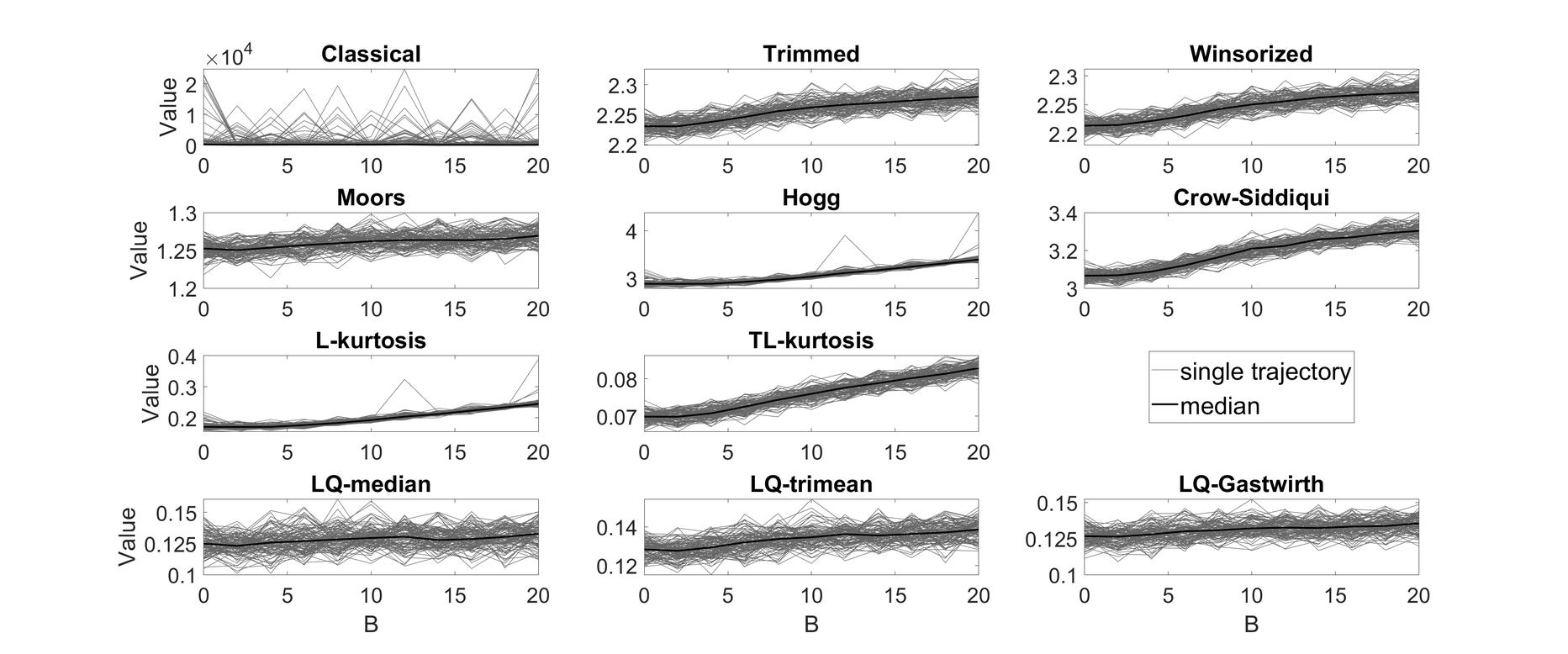}
    \caption{HI trajectories derived for simulated signals from scenario 1 with $\alpha=1.9$.}
    \label{simulated_alpha_1_9}
\end{figure}

The corresponding results for $\alpha = 1.9$ are presented
in Fig. \ref{simulated_alpha_1_9}. Similarly to the previous case, the classical kurtosis estimator is highly unstable, while other estimators describe the fault progression more effectively. 
Estimators from group (1) react starting from $B=4$, while for other groups, only selected estimators react to similar $B$. The Trimmed and Winsorized estimators perform identically, showing a monotonic trend, but the total change of the HI is still small. The Moors kurtosis again shows only a weak response with almost flat trajectories and relatively high dispersion. Hogg kurtosis also shows an increasing trend, although isolated anomalies can still be observed for individual Monte Carlo realizations. The Crow-Siddiqui reacts earlier than Moors and Hogg kurtosis and provides an earlier and clearer increase. L-kurtosis provides a stronger response to increasing $B$,
 but increases slower than TL-kurtosis, showing also individual anomaly trajectories. TL-kurtosis gives a smoother and more stable trajectory with a smaller relative increase. Estimators from group (4) behave similarly to those for $\alpha = 1.85$ and remain close to their initial levels, showing weak sensitivity to increasing $B$.

\begin{figure}[H]
    \centering
    \includegraphics[width=0.8\textwidth]{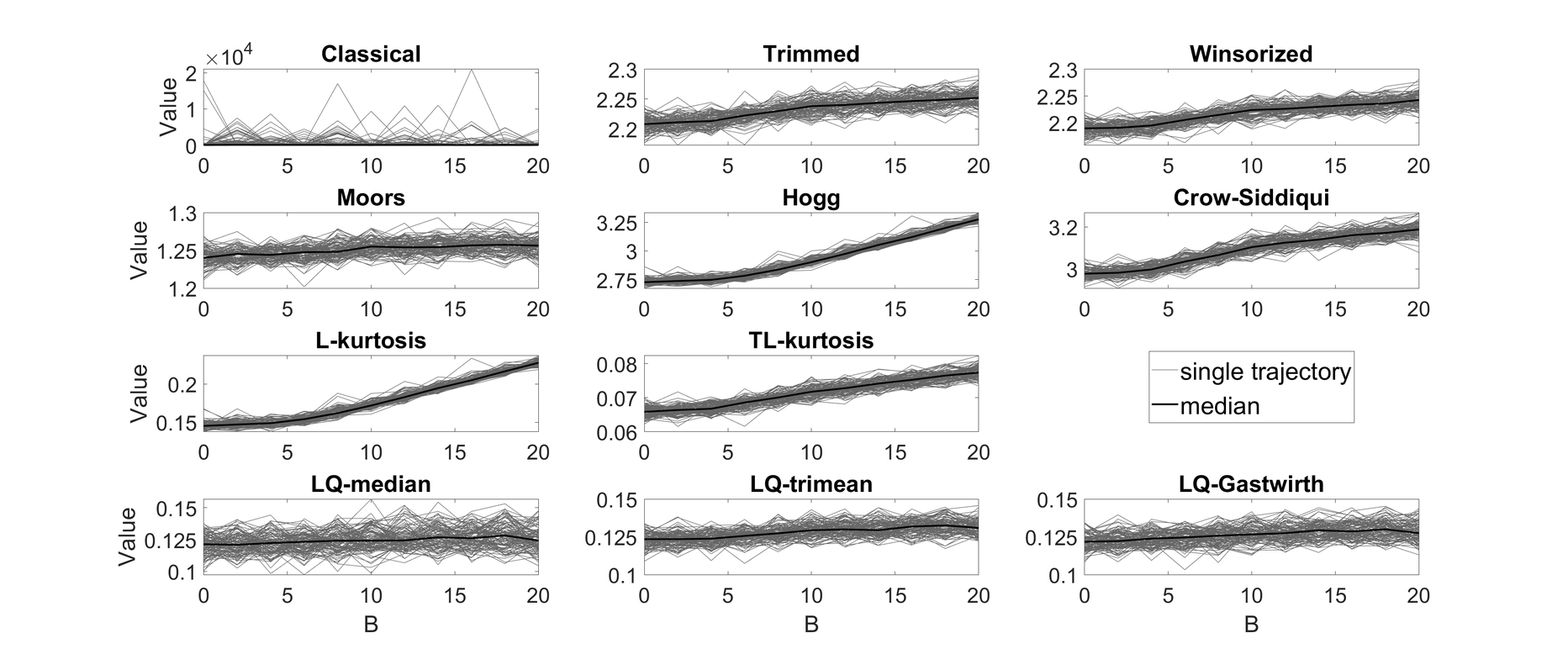}
    \caption{HI trajectories derived for simulated signals from scenario 1 with $\alpha=1.95$.}
    \label{simulated_alpha_1_95}
\end{figure}

The results for $\alpha=1.95$ are presented in Fig. \ref{simulated_alpha_1_95}. Although the background noise distribution is now closer to the Gaussian case, the classical kurtosis estimator is still ineffective and remains unstable. 
The estimators in group (1) are significantly more stable than the classical estimator, but the improvement in stability compared to the estimators from group (1) for $\alpha=1.9$ is negligible. 

The other robust estimators show a further improvement in stability, particularly Hogg, Crow-Siddiqui, L-kurtosis, and TL-kurtosis; there are no significant anomalies. 
The results for the Trimmed and Winsorized estimators provide a smoothly increasing trend, but their sensitivity remains limited. Moors kurtosis is again almost insensitive to the increasing $B$. Hogg and Crow-Siddiqui show a monotonic increase with relatively small dispersions, however, Hogg seems to react later than the Crow-Siddiqui. L-kurtosis also gives a strong response and, compared with smaller values of $\alpha$, the trajectories are more stable. TL-kurtosis remains regular and monotonic, although its relative change in values is more moderate. For estimators from group (4), the trajectories remain almost flat, therefore, their ability to indicate the developing fault remains limited.

\begin{figure}[H]
    \centering
    \includegraphics[width=0.8\textwidth]{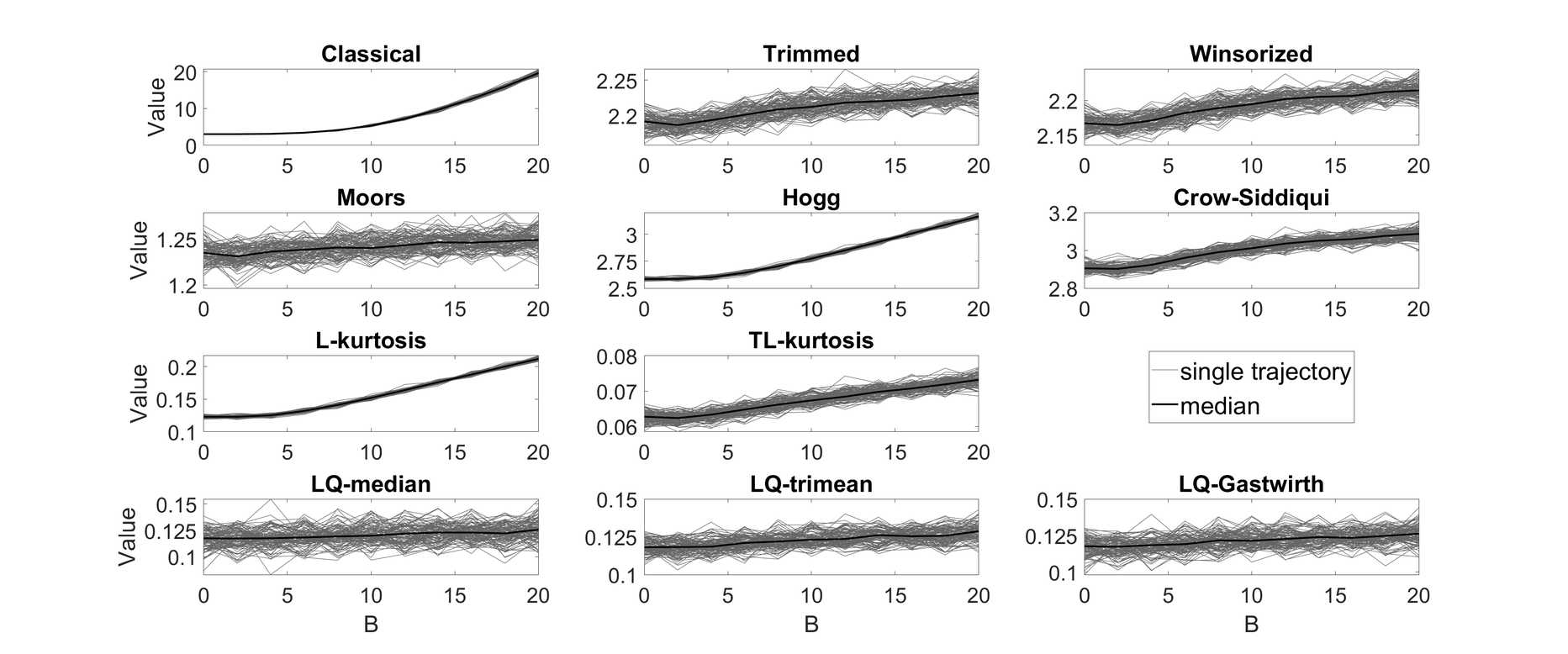}
    \caption{HI trajectories derived for simulated signals from scenario 1 with $\alpha=2$.}
    \label{simulated_alpha_2}
\end{figure}

\textcolor{black}{Finally, the results for $\alpha=2$, corresponding to the Gaussian background noise, are presented in Fig.~\ref{simulated_alpha_2}.} In this case, the classical kurtosis seems to be the most efficient. What is important in this case is that the robust measures show behavior similar to that observed for smaller values of $\alpha$, but their trajectories are more compact. 

\begin{figure}[H]
    \centering
    \includegraphics[width=0.8\textwidth]{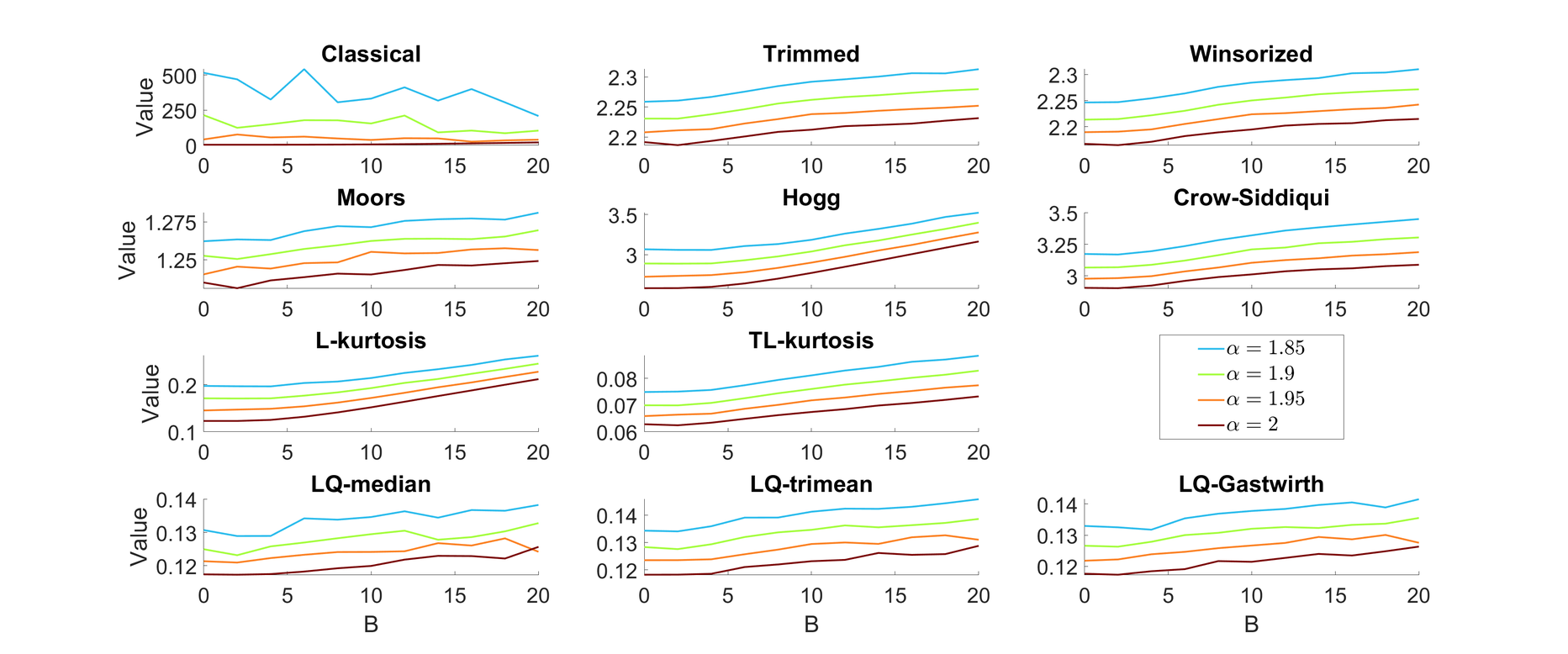}
    \caption{Comparison of median HI trajectories for considered values of $\alpha$.}
    \label{HI_comparison_all_alpha}
\end{figure}

The comparison of the median HI trajectories for different stability parameters $\alpha$ is presented in Fig. \ref{HI_comparison_all_alpha}. It can be seen that the classical kurtosis estimator is insufficient for non-Gaussian cases. The medians of HI trajectories are non-monotonic and sometimes decrease with developing damage. The estimators from the other groups provide considerably more regular trajectories.  Estimators from group (1) show smooth and monotonic increases with
$B$, although the overall change in their values is relatively small. In the group (2), the worst results are obtained for Moors kurtosis, with low relative change and a late reaction for $B$. In contrast, Hogg and Crow-Siddiqui show clear increasing trends. The L-kurtosis and TL-kurtosis are similar, exhibiting high smoothness and an early reaction to damage. The estimators from group (4) show weaker dependence on $B$; the total change over
the considered range of $B$ is small. Furthermore, these trajectories are not as smooth as, e.g., those for estimators from group (1). Another important observation is that the levels of the HI trajectories depend on the stability parameter $\alpha$; i.e., smaller values of $\alpha$ result in higher
values of several estimators. At the same time, their HI trajectories increase with $B$ (with different sensitivity), showing that for the given models, these estimators are able to reflect both changes in the background noise characteristics and the increasing amplitude of the SOI.

The results are consistent with the previous analysis performed without SOI. Hogg and L-kurtosis provide a good trade-off between robustness to heavy-tailed background noise and sensitivity to the developing fault. Similarly, Crow-Siddiqui and
TL-kurtosis also provide stable increasing HI trajectories, although their response is more moderate. In contrast, more conservative ones (such as Moors and the LQ-based) which were observed to be less affected by the background noise, are also shown to have lower sensitivity to the increasing SOI amplitude.

\subsection{Scenario 2}

In this part, we demonstrate the results obtained for simulated signals from scenario 2, which is the case when the background noise has a contaminated Gaussian distribution. We analyze two values of the parameter $p$ (number of outliers) and $A$ (amplitude of outliers). 
The exemplary simulated signals of the model considered are shown in \ref{appx_simul} in Fig. \ref{fig_outlies_SOI}.

\begin{figure}[H]
    \centering
    \includegraphics[width=0.8\textwidth]{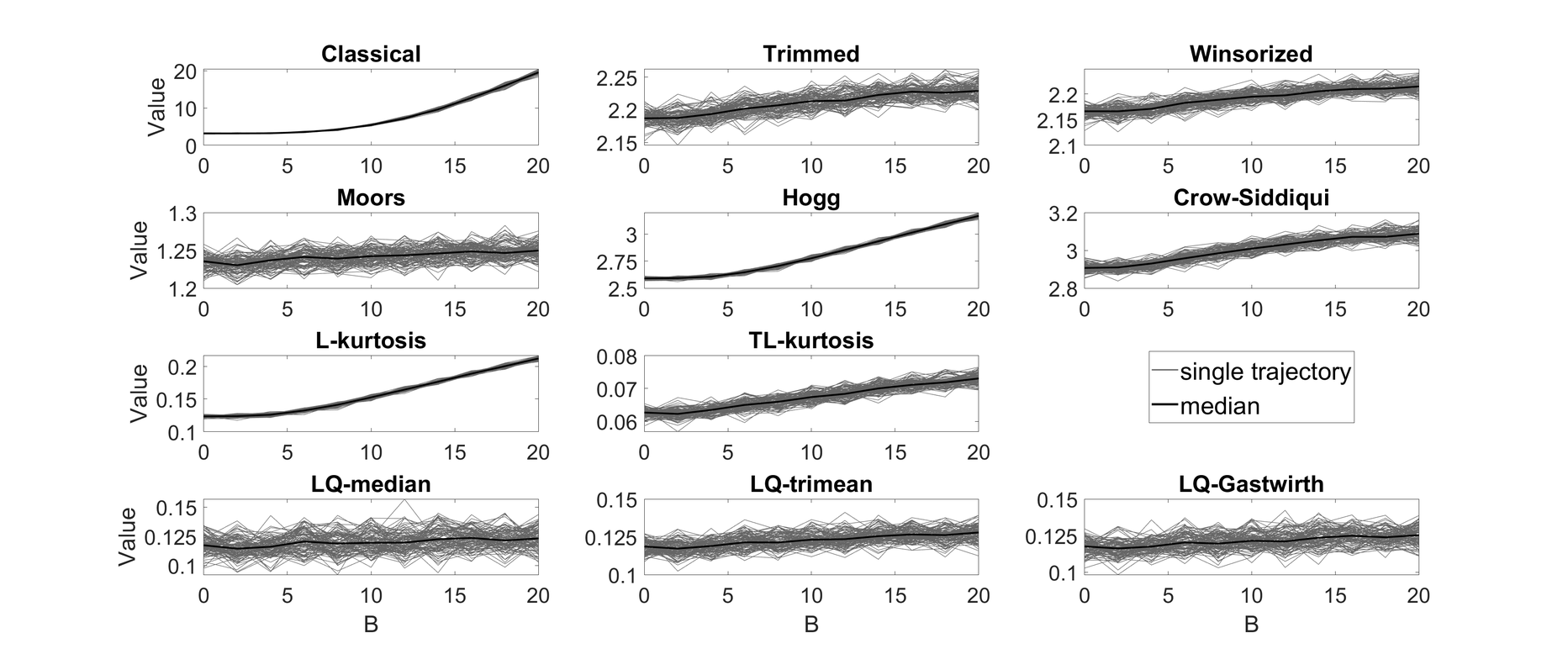}
    \caption{HI trajectories derived for simulated signals from scenario 2 with $p=3$ and $A=6$.}
    \label{simulated_outliers_p3_out_6}
\end{figure}

In Fig. \ref{simulated_outliers_p3_out_6}, we present the HI trajectories for $p=3$ and $A=6$.  It can be seen that for this number and the amplitudes of outliers, the classical estimator of kurtosis \textcolor{black}{provides a clear and stable increasing trajectories and reacts strongly to the changes in SOI amplitude. Most of the robust estimators also show increasing trends, although their sensitivity differs.} The least convincing results are obtained for the estimators in group (4), as well as Moors estimator, where the HI trajectories are unstable and insensitive to $B$. 
The other estimators display higher sensitivity. The Hogg and L-kurtosis estimators are nearly as stable as the classical kurtosis estimator and react clearly to increasing $B$; however, in this case, the classical kurtosis is obviously the most efficient HI. 

\begin{figure}[H]
    \centering
    \includegraphics[width=0.8\textwidth]{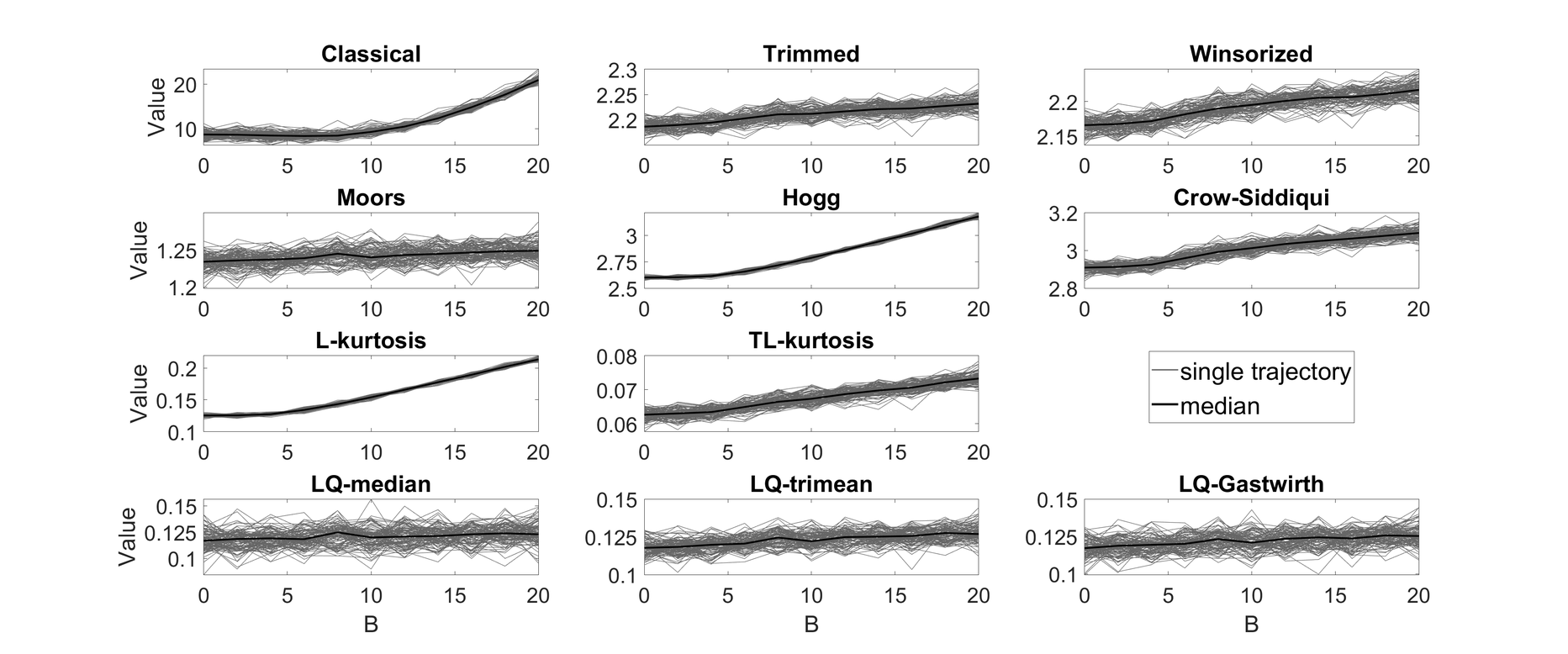}
    \caption{HI trajectories derived for simulated signals from scenario 2 with $p=3$ and $A=15$.}
    \label{simulated_outliers_p_3_out_15}
\end{figure}

The results for $p=3$ and $A=15$ are demonstrated in Fig. \ref{simulated_outliers_p_3_out_15}.
The classical kurtosis estimator in this case is less stable, which shows that even a small number of high-amplitude outliers  can strongly affect the estimator values. Robust kurtosis estimators behave similarly to the results for $p=3$ and $A=6$. \textcolor{black}{In particular, Hogg, Crow-Siddiqui, L-kurtosis and TL-kurtosis preserve regular increasing trajectories and remain substantially less affected by the outliers than classical kurtosis.}

\begin{figure}[H]
    \centering
    \includegraphics[width=0.8\textwidth]{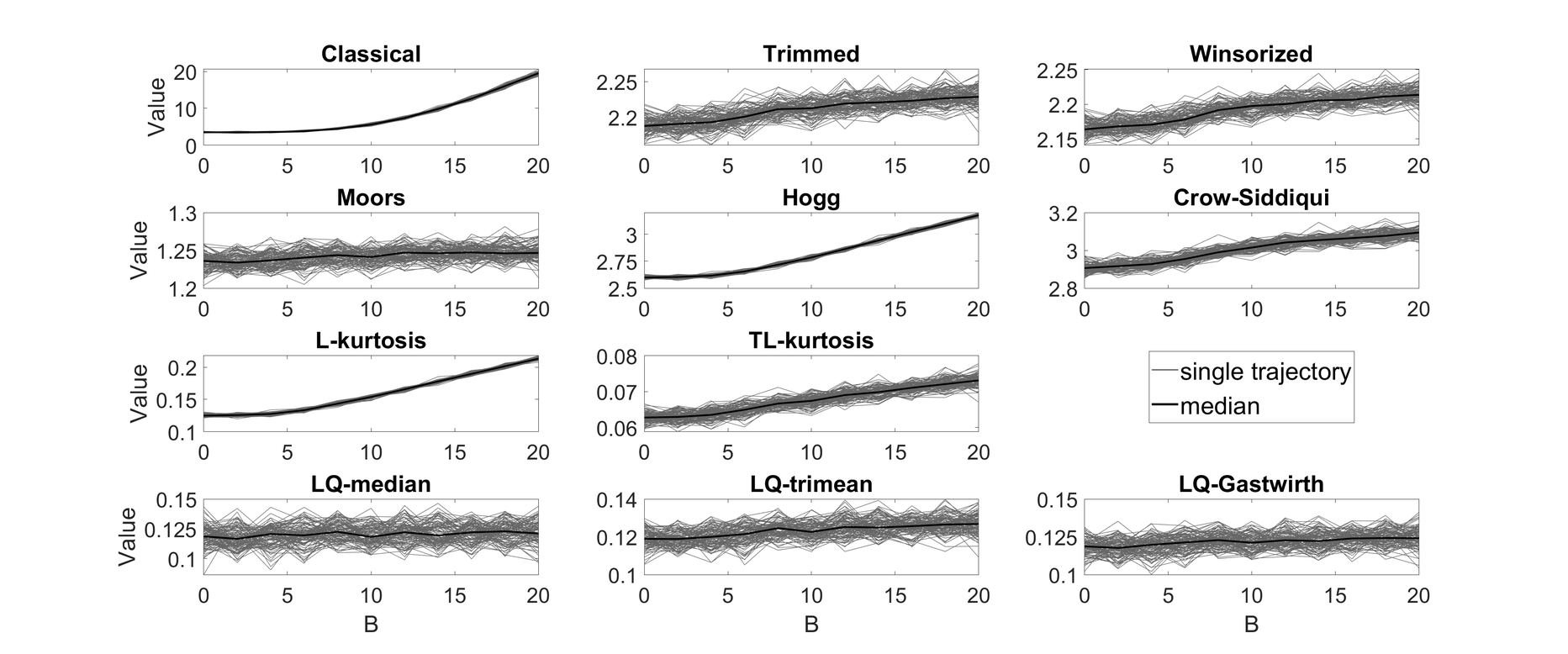}
    \caption{HI trajectories derived for simulated signals from scenario 2 with $p=10$ and $A=6$.}
    \label{simulated_outliers_p_10_out_6}
\end{figure}

Figure \ref{simulated_outliers_p_10_out_6} shows the HI trajectories for $p=10$ and $A=6$. The performance of classical kurtosis is similar to the case where $p=3$ and $A=6$. Thus, a higher number of small-amplitude impulses has no significant impact on this estimator. Estimators from group (1) have relatively high dispersion and their total increase remains small. Moors kurtosis again shows limited sensitivity.  Hogg, Crow-Siddiqui, L-kurtosis and TL-kurtosis follow the increase in $B$ clearly. Moreover, Hogg and L-kurtosis exhibit relatively small dispersion. The LQ-based measures again show only weak sensitivity to the increasing SOI amplitude.

\begin{figure}[H]
    \centering
    \includegraphics[width=0.8\textwidth]{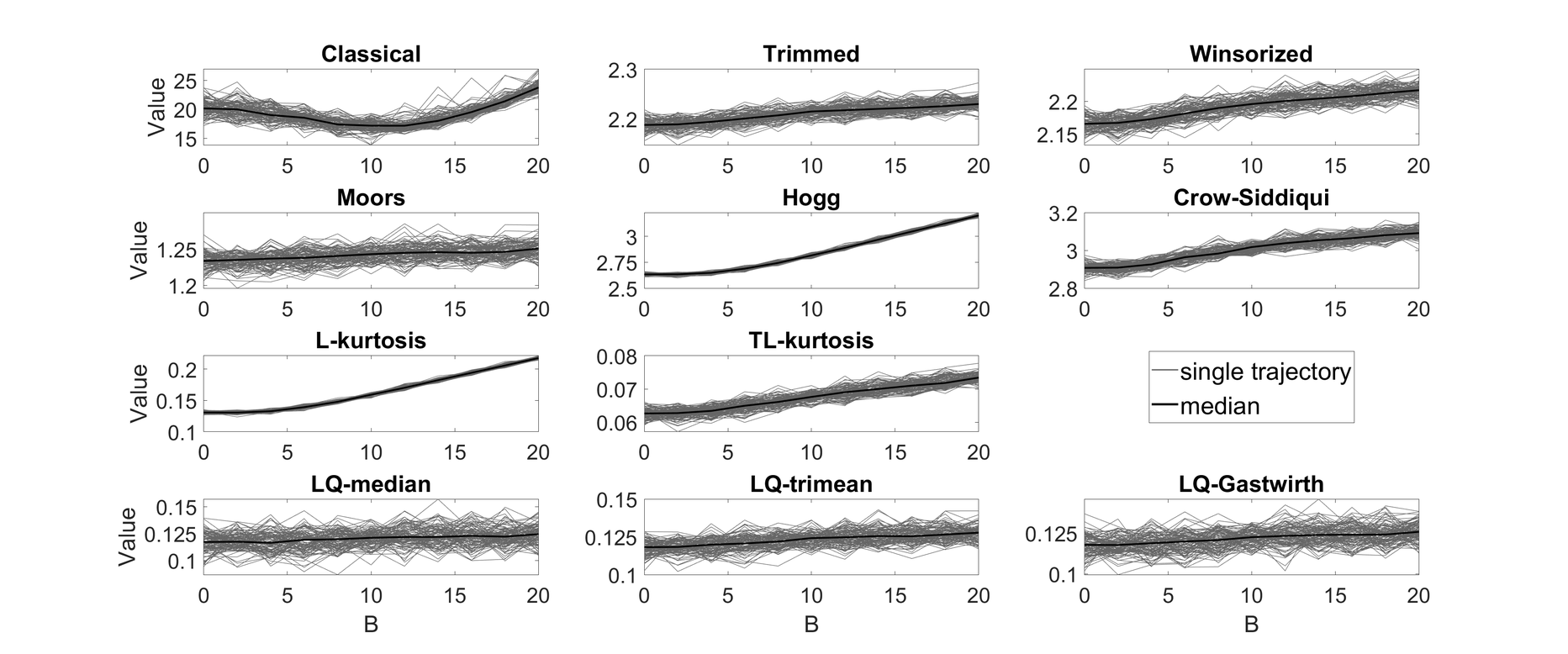}
    \caption{HI trajectories derived for simulated signals from scenario 2 with $p=10$ and $A=15$.}
    \label{simulated_outliers_p_10_out_15}
\end{figure}

Finally, we consider the case where a high number of high-amplitude impulses ($p=10, A=15$) appear in the background noise. The corresponding results are presented in Fig. \ref{simulated_outliers_p_10_out_15}. In this case the classical kurtosis estimator no longer provides a reliable monotonic HI. The HI trajectories for this estimator decrease up to $B=12$, which can lead to incorrect diagnostic information.

The estimators in group (1) show an increasing trend, however, the difference in HI values between $B=0$ and $B=20$ is rather small. A similar trend is observed for estimators in group (4); as well as Moors kurtosis, which provide almost flat trajectories therefore, they are less sensitive to developing damage. Hogg and L-kurtosis provide clear increasing trajectories with small dispersion, while Crow-Siddiqui and TL-kurtosis also clearly reflect the fault development. 

\begin{figure}[H]
    \centering
    \includegraphics[width=0.8\textwidth]{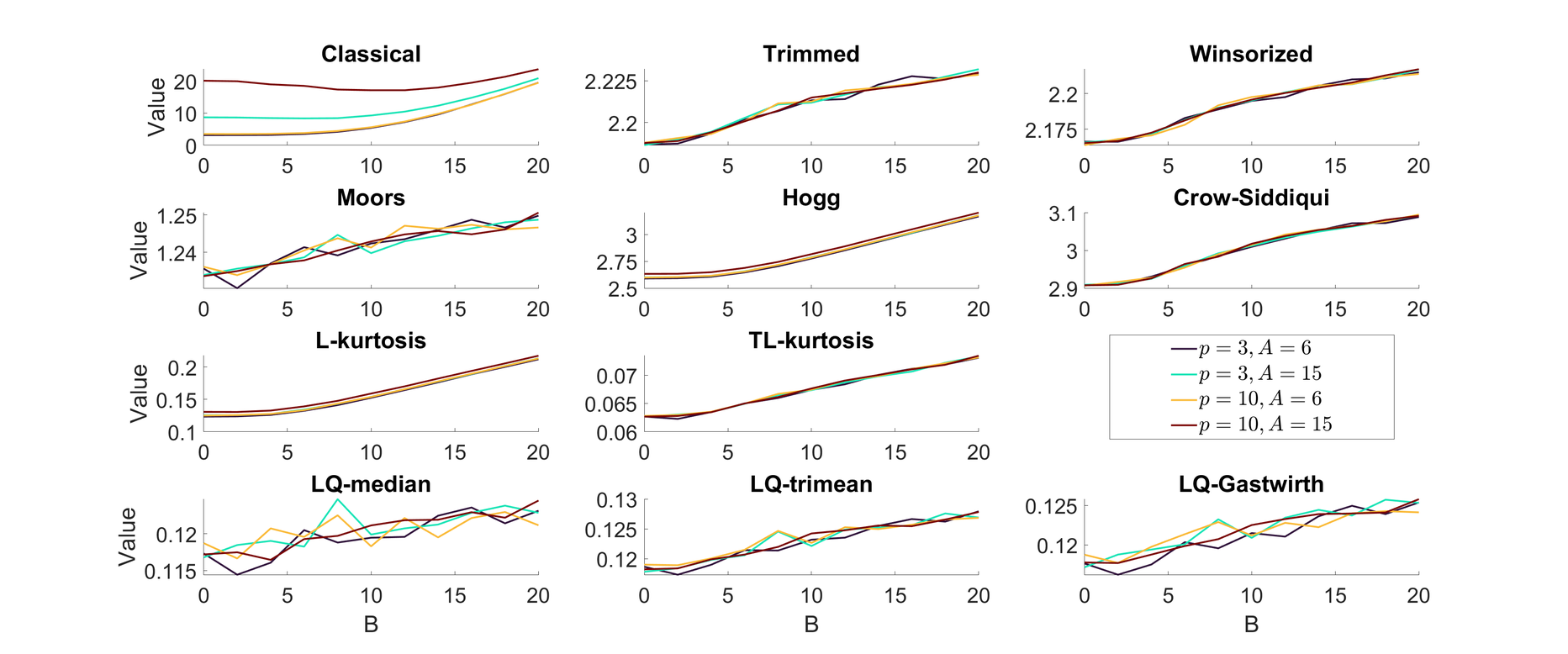}
    \caption{Comparison of median HI trajectories for considered values of $p$ and $A$.}
    \label{HI_comparison_all_outliers}
\end{figure}

A comparison of the median HI trajectories for signals from scenario 2 is presented in Fig. \ref{HI_comparison_all_outliers}. Classical kurtosis is clearly sensitive to $p$ and $A$, showing a visible separation between its median trajectories. For the robust alternatives, the median trajectories corresponding to different values of $p$ and $A$ are much closer to each other. This indicates that, as highlighted in Section \ref{sec:scenario2_withoutsoi}, the small number of isolated outliers has very limited influence on these estimators. At the same time, few of them preserve a clear increasing trend with $B$. The estimators in group (1) behave similarly: they start increasing very early, but their relative increase with $B$ is small. Similar results are obtained for both estimators in group (3) and two estimators from group (2): Hogg and Crow--Siddiqui. In group (2), only the medians for Moors estimator are non-monotonic. All estimators in group (4) are non-monotonic with local fluctuations, moreover, their dependence on $B$ is relatively weak.

The results are consistent with the previous experiments. Hogg and L-kurtosis again provide a good compromise between robustness and sensitivity. Their HI trajectories remain almost unchanged for different outlier configurations, while still showing a clear increase with the SOI amplitude. This means that they are relatively insensitive to sparse background contamination but remain sensitive to the developing fault. Crow-Siddiqui and TL-kurtosis also provide stable and useful HI trajectories, although their response is generally more moderate. In contrast, Trimmed, Winsorized, Moors and the LQ-based estimators are more conservative and show lower sensitivity to the SOI.

\section{Quantitative performance evaluation of robust HIs based on synthetic signals}\label{comparison}

While the evaluation of the sample estimators in Section~\ref{sec:efficiency-synthetic} is based on visual analysis of HI trajectories, this section provides a quantitative and objective assessment using a systematic framework based on multiple evaluation metrics. Similar to the previous section, the synthetic signals are generated according to the adopted signal model defined in~(\ref{model2}), with the SOI described by the impulse structure in Eq.~(\ref{imp_structure}). For both scenarios, we take the same parameters as in Section \ref{sec:efficiency-synthetic}. Namely, the SOI amplitude is varied over $B=\{0,2,4,\ldots,20\}$, while the remaining parameters are fixed at $f_c=5000$~Hz, $d=3000$, a bandwidth of $[3500,6500]$~Hz, a sampling frequency of $25\,000$~Hz, and an impulse repetition frequency of $\epsilon_f=30$~Hz. Each realization is a 1-s signal, and $MC=100$ independent Monte Carlo realizations are performed for each parameter configuration. The HIs are obtained by applying the considered kurtosis estimators to the synthetic signals for successive values of $B$. Two background-noise models  are considered. In scenario~1, the noise follows an $\alpha$-stable distribution with $\alpha\in\{1.85,1.9,1.95,2\}$. In scenario~2, the noise follows a contaminated Gaussian distribution, with four parameter configurations: $(p,A)\in\{(3,6),(3,15),(10,6),(10,15)\}$, where $p$ and $A$ denote the number and amplitude of outliers, respectively. The resulting HI trajectories are evaluated across the considered SOI amplitudes and background-noise configurations. {Throughout the remainder of this section, the term background-noise configurations refers collectively to the parameter settings considered in scenario~1 (different values of $\alpha$) and scenario~2 (different combinations of $p$ and $A$).}

Accordingly, in Section~\ref{subsec:perf_metr} four complementary performance metrics are considered: monotonicity, trendability, robustness, and a fitness score. Such indicators are used to evaluate estimator bias, monotonic behavior, and the ability to preserve consistent trends in the presence of disturbances. Furthermore, two additional aspects of estimators' performance are investigated. The first is sensitivity to incipient damage (Section~\ref{subsec:sensitivity_early_stage_damage}). The second aspect is computational complexity, assessed by comparing the computational times of the discussed sample estimators (Section~\ref{subsec:comp_time}). 

Finally, the results of all analyses are integrated into a comprehensive ranking of the considered estimators (Section~\ref{subsec:summary}). The ranking allows us to identify the conditions under which individual sample estimators may underperform or fail to provide an advantage over the classical kurtosis estimator. The results are summarized using radar plots, heatmaps and a table that highlight the strengths and limitations of each sample estimator across the investigated scenarios. This integrated assessment provides a basis for selecting the most appropriate estimators according to the requirements of the target application.

\subsection{Performance metrics analysis}
\label{subsec:perf_metr}
To compare the suitability of the considered kurtosis-based HIs, we evaluate the properties of their trajectories along the simulated degradation path. An effective health indicator should provide a consistent response to increasing damage, show a reproducible degradation pattern, and be insensitive to random fluctuations that are not related to the damage progression. To investigate these properties, we calculated four classical metrics: monotonicity, trendability, robustness, and the fitness score defined in \ref{app:definitions}. The metrics are calculated for each HI trajectory with the increasing value of $B$ -- separately for each sample estimator and each fixed background-noise configuration. As the final result, we present the arithmetic mean of the metrics calculated for the HI values obtained from the Monte Carlo simulations.

\begin{figure}[H]
    \centering
    \includegraphics[width=0.75\textwidth]{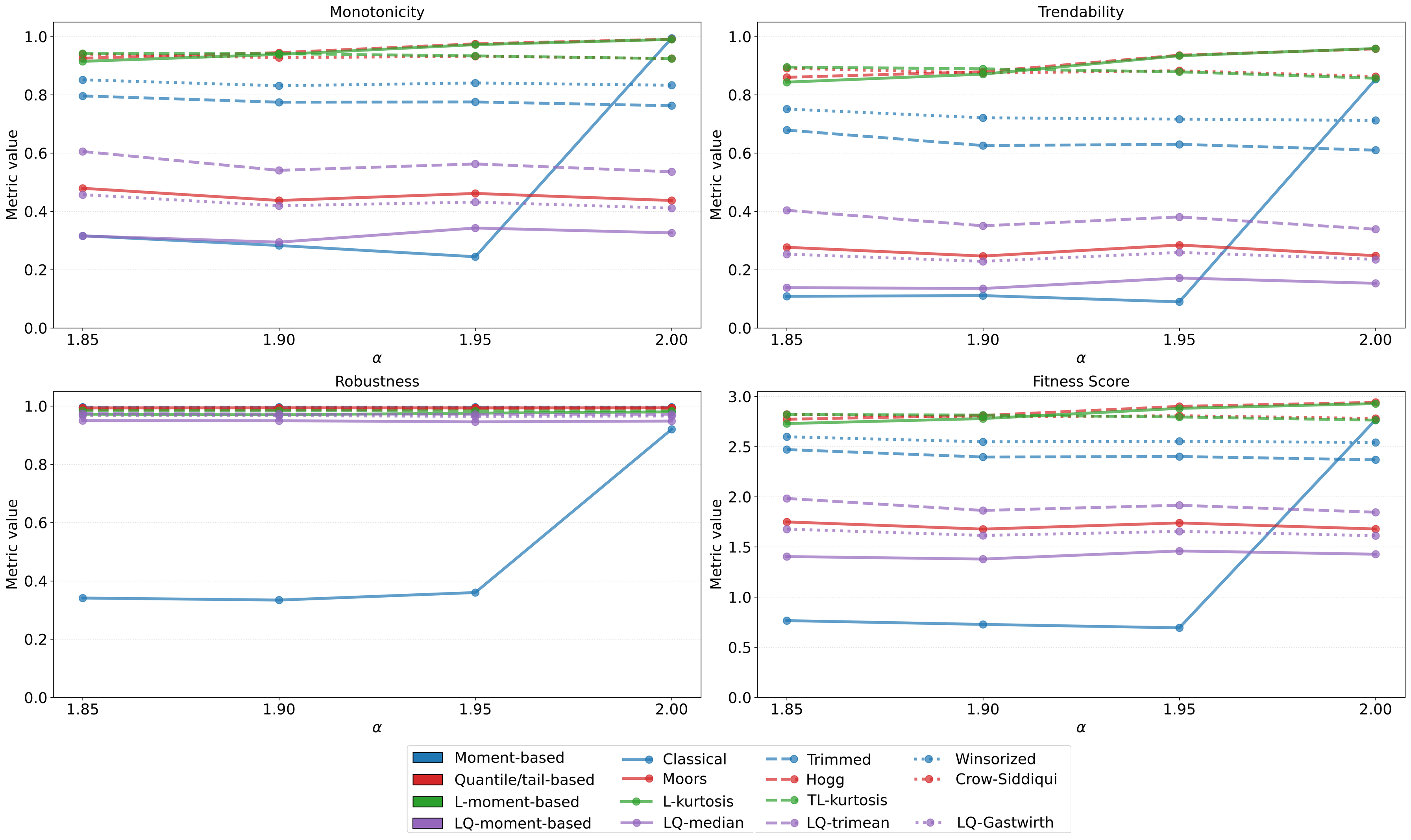}
    \caption{Performance metrics of estimators for scenario 1 for various values of $\alpha$. }
    \label{fig:metric-alpha}
\end{figure}

\begin{figure}[H]
    \centering
    \includegraphics[width=0.75\textwidth]{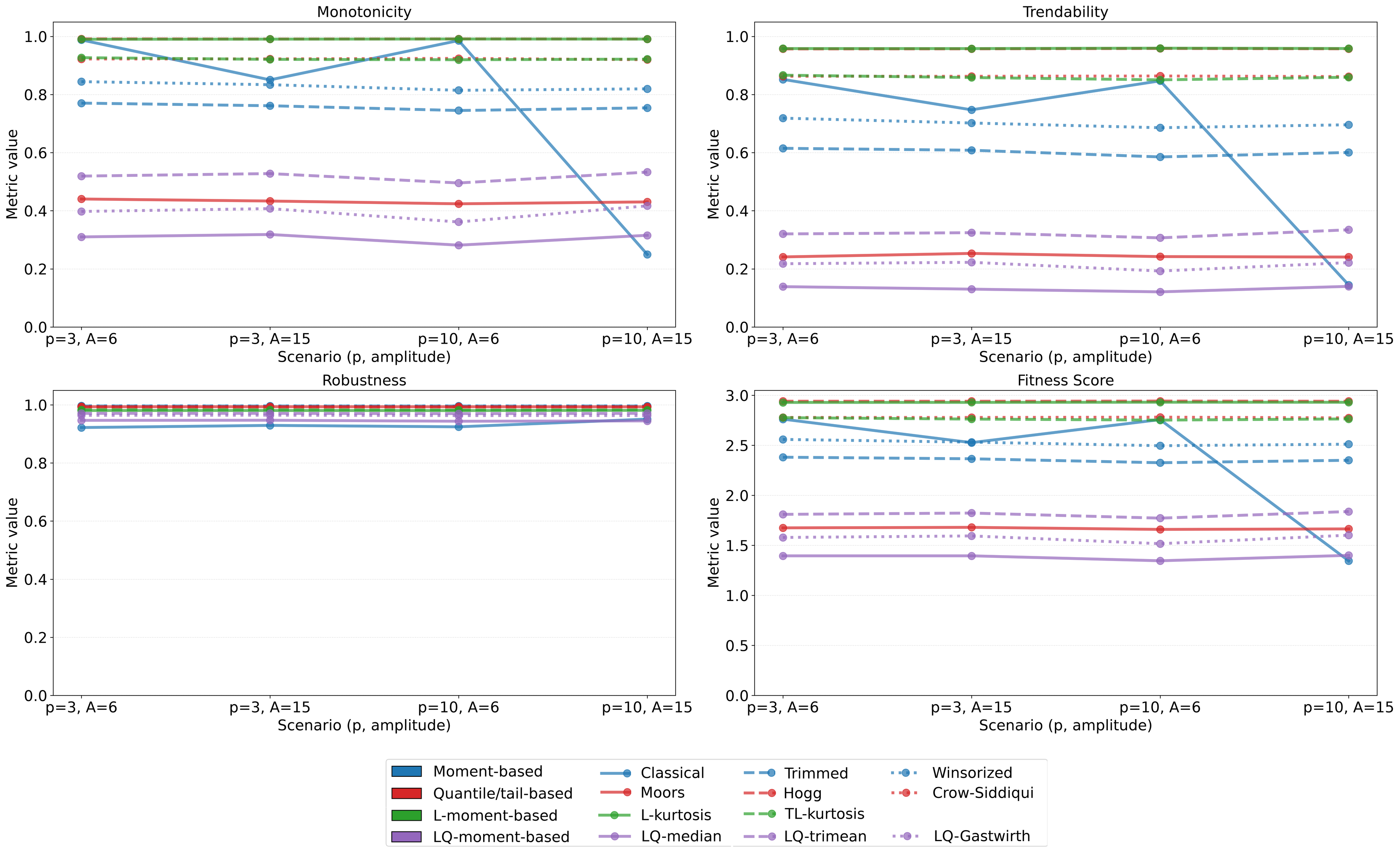}
    \caption{Performance metrics of estimators for scenario 2.}
    \label{fig:metric-outliers}
\end{figure}

 Figure~\ref{fig:metric-alpha} presents the mean of performance metrics obtained for scenario 1. It shows that the classical kurtosis estimator exhibits a deterioration in monotonicity, trendability, and robustness, and consequently in the overall fitness score, as the tails become heavier ($\alpha \neq 2$). This finding is consistent with the large dispersion and non-monotonic behavior observed in Figs.~\ref{simulated_alpha_1_85}-\ref{simulated_alpha_1_95}. The robust sample estimators generally maintain high robustness, with all of them achieving comparable values exceeding 0.95. In terms of monotonicity and trendability, the L-moment-based estimators and the Hogg estimator achieve the best overall performance. However, the Hogg estimator and L-kurtosis exhibit a slight sensitivity to tail heaviness, with both metrics decreasing as the tails become heavier, although the magnitude of these changes is relatively small. The moment-based estimators, excluding classical kurtosis, rank second in terms of overall performance, achieving monotonicity scores between 0.75 and 0.85 and trendability scores between 0.6 and 0.8. The remaining estimators generally exhibit weaker performance. Notably, the Hogg estimator is the only estimator in the quantile/tail-based group that achieves high scores for both monotonicity and trendability. 

Figure~\ref{fig:metric-outliers} shows analogous results for scenario 2. In each subplot, the first two positions on the x-axis correspond to configurations with a low number of impulses, whereas the last two correspond to configurations with a high number of impulses. The classical kurtosis estimator is substantially more sensitive to impulse amplitude than to the number of impulses. For a low amplitude of impulses (A=6), it exhibits satisfactory behavior in terms of monotonicity and trendability, while its robustness score consistently exceeds 0.95. In contrast, for a high amplitude of impulses (A=15), the classical kurtosis estimator exhibits a noticeable decreasing in both monotonicity and trendability, with the decline becoming substantially more pronounced as the impulse density increases.

\subsection{Sensitivity to early-stage damage}
\label{subsec:sensitivity_early_stage_damage}

The trajectory-based metrics discussed above describe the overall behavior of a HI as the damage amplitude increases. They do not, however, directly quantify how early an estimator departs from its healthy-state behavior. Therefore, we additionally evaluate the sensitivity of each estimator to incipient damage. The analysis is performed separately for each sample estimator and each background-noise configuration defined in the preceding section. 

For a given estimator and background-noise configuration, let $Y_r(B)$ denote the HI value obtained in Monte Carlo realization $r$, where $r=1,\ldots,\mathrm{MC}$. Let $Y(0)$ denote the random HI value corresponding to the healthy state, i.e. for $B=0$. The healthy-state reference interval is estimated from the empirical distribution of $\{Y_r(0)\}_{r=1}^{\mathrm{MC}}$
\begin{equation}
    L=\widehat{Q}_{Y(0)}(0.025),
    \qquad
    U=\widehat{Q}_{Y(0)}(0.975),
\end{equation}
where $\widehat{Q}_{Y(0)}(\zeta)$ denotes the empirical $\zeta$-th quantile calculated from the Monte Carlo sample
$\{Y_r(0)\}_{r=1}^{\mathrm{MC}}$.

This calibration is performed independently for every sample estimator and every background-noise configuration. Consequently, the reference interval is estimator-specific and does not impose a common numerical scale on the compared HIs. For each positive damage amplitude $B$, a Monte Carlo realization is classified as detected if its HI value lies outside the healthy-state interval: $Y_r(B)<L
\text{ or }  Y_r(B)>U.$ Let $n_{\mathrm{out}}(B)$ denote the number of realizations classified as detected. The detection sensitivity is then defined as
\begin{equation}
    S(B)=100\,\frac{n_{\mathrm{out}}(B)}{\mathrm{MC}}
    \quad(\%).
    \label{eq:sensitivity}
\end{equation}
Thus, $S(B)$ is calculated separately for each positive value of $B$ and is not averaged over the degradation trajectory. The healthy state ($B=0$) is used only to calibrate the reference interval.

This simple measure quantifies how frequently the HI departs from the variability observed under healthy conditions. High values of $S(B)$ for small $B$ indicate that a sample estimator reacts early to weak damage. Conversely, low values of $S(B)$ over the complete range of $B$ indicate that the estimator is insensitive to the damage. A high value of $S(B)$ should nevertheless be interpreted together with the trajectory metrics, because departure from the healthy interval may result from either an increase or a decrease of the HI and does not by itself guarantee a monotonic or diagnostically interpretable response.

\begin{figure}[h!]
    \centering
    \includegraphics[width=0.85\textwidth]{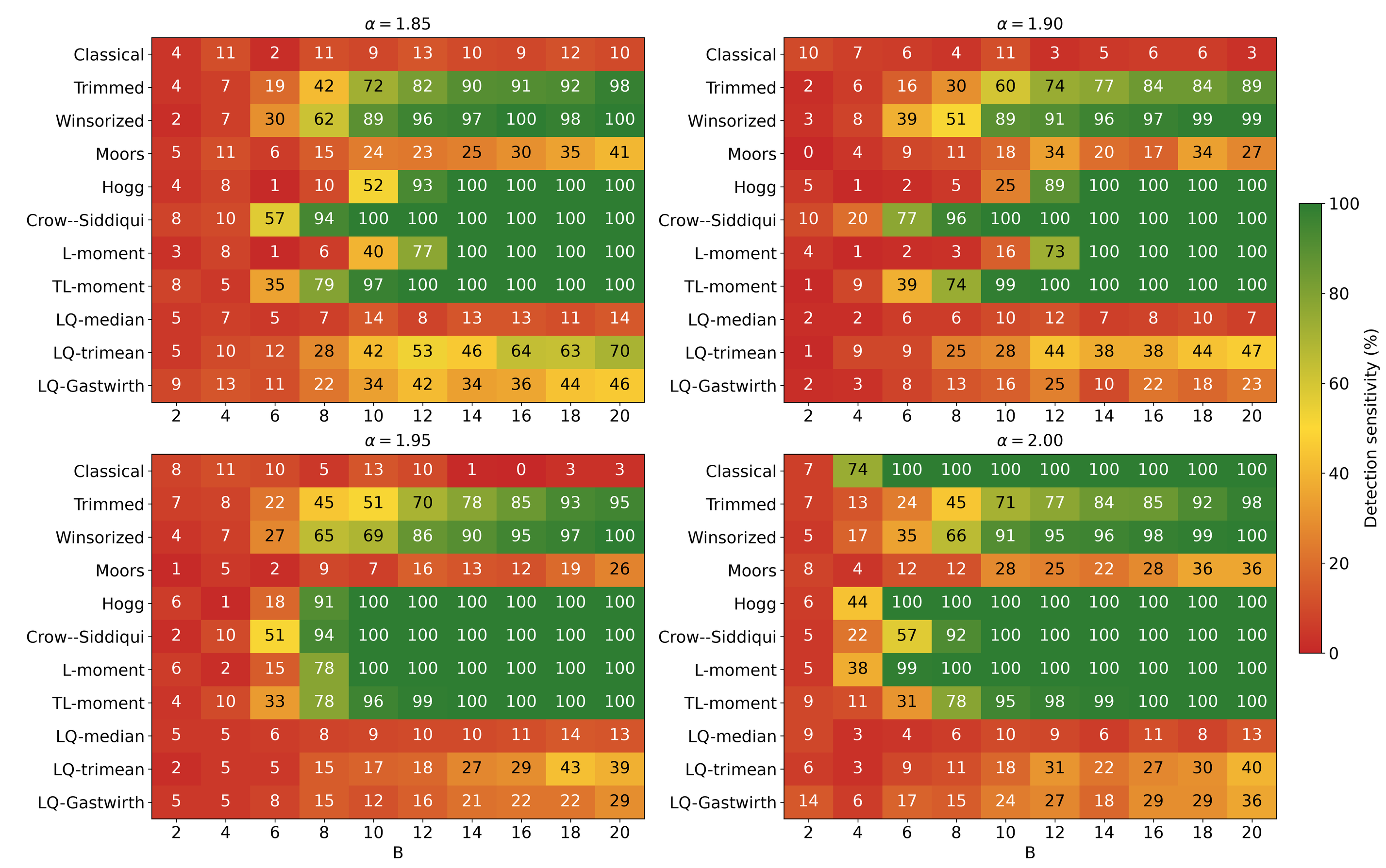}
    \caption{Sensitivity to early-stage damage for scenario 1.}
    \label{fig:sensitivity_alpha}
\end{figure}

\begin{figure}[h!]
    \centering
    \includegraphics[width=0.85\textwidth]{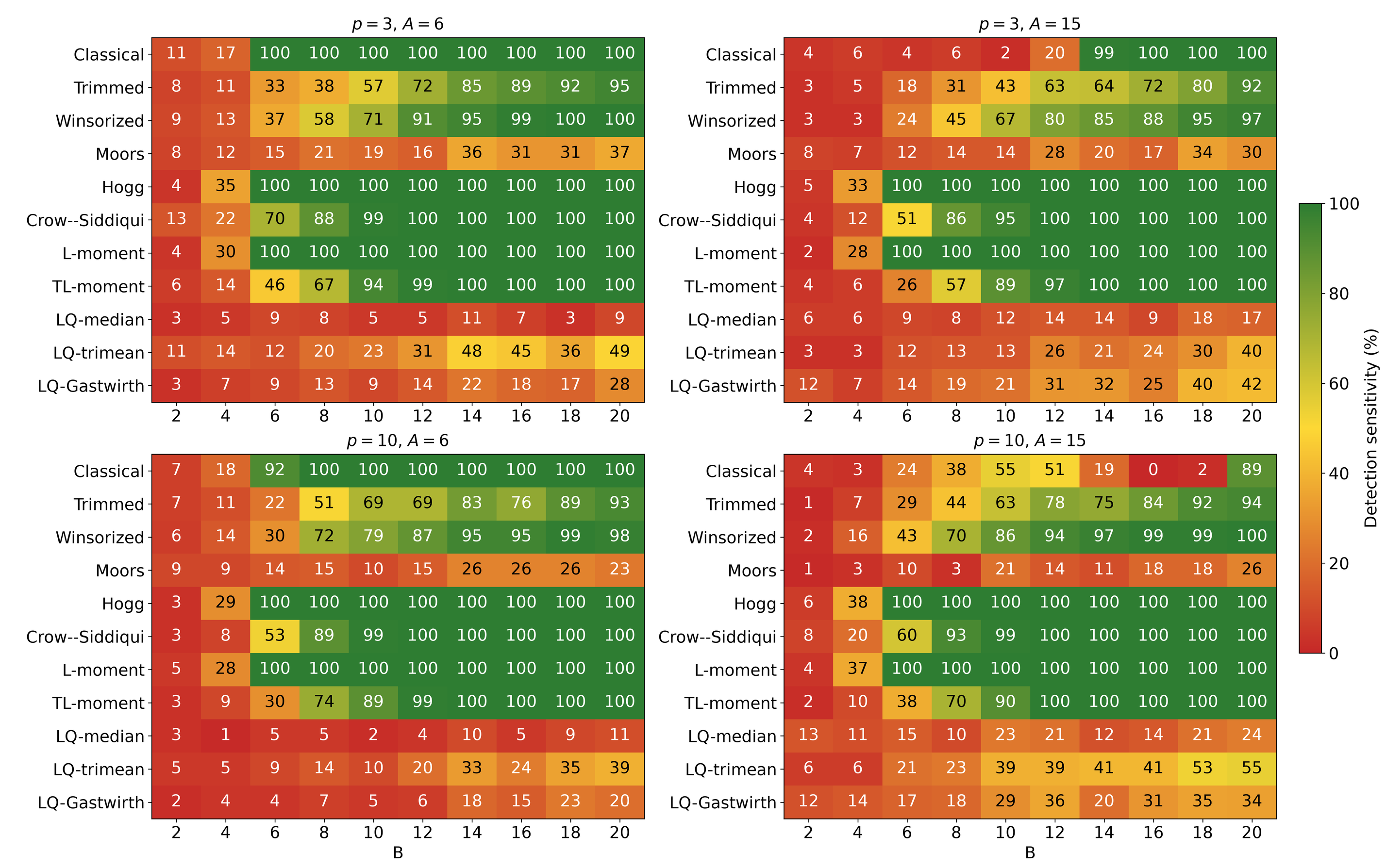}
    \caption{Sensitivity to early-stage damage for scenario 2.}
    \label{fig:sensitivity_outliers}
\end{figure}

Figures~\ref{fig:sensitivity_alpha} and~\ref{fig:sensitivity_outliers} present the detection sensitivity for scenarios~1 and~2, respectively. In scenario~1, the classical kurtosis estimator performs poorly for the heavy-tailed $\alpha$-stable background noise. This result agrees with the trajectory analysis, where classical kurtosis exhibits very large dispersion and non-monotonic behavior for $\alpha<2$. Its sensitivity improves substantially for $\alpha=2$, which corresponds to the Gaussian case. Among the robust sample estimators, the results reveal a trade-off between stability against background impulses and sensitivity to the developing fault. The Trimmed and Winsorized estimators provide smooth trajectories but relatively small changes over the considered range of $B$. Moors kurtosis and the LQ-based estimators are even more conservative and consequently show limited early-stage sensitivity. In contrast, Hogg, Crow--Siddiqui, L-kurtosis, and TL-kurtosis generally depart from their healthy-state reference at smaller values of $B$. This is consistent with their clearer increasing trajectories and higher monotonicity and trendability scores.

The results for scenario~2 show a similar trade-off. The classical sample estimator can detect low-amplitude contamination reliably when $A=6$, but its performance deteriorates for $A=15$, particularly when the number of outliers increases from $p=3$ to $p=10$. This agrees with the earlier observation that classical kurtosis is affected more strongly by the amplitude of the background impulses than by their number. The robust sample estimators are much less affected by changes in $(p,A)$. Hogg and L-kurtosis provide the clearest and earliest response while maintaining relatively small dispersion. Crow-Siddiqui and TL-kurtosis also preserve useful increasing trajectories, although their response is generally more moderate. The Trimmed, Winsorized, Moors, and LQ-based estimators remain more conservative: their lower sensitivity to isolated background outliers is accompanied by a weaker response to the increasing SOI amplitude.

Overall, the sensitivity analysis confirms that no estimator is optimal with respect to all considered properties. Hogg and L-kurtosis offer the most favorable compromise between early detection (i.e., detection for small $B$ when damage is not huge), robustness to non-Gaussian background noise, and trajectory regularity. The more conservative estimators are effective at limiting the influence of background impulses, but may delay the detection of weak damage.

\subsection{Assessment of the computational cost}
\label{subsec:comp_time}

\begin{figure}[!ht]
    \centering
    \includegraphics[width=0.6\textwidth]{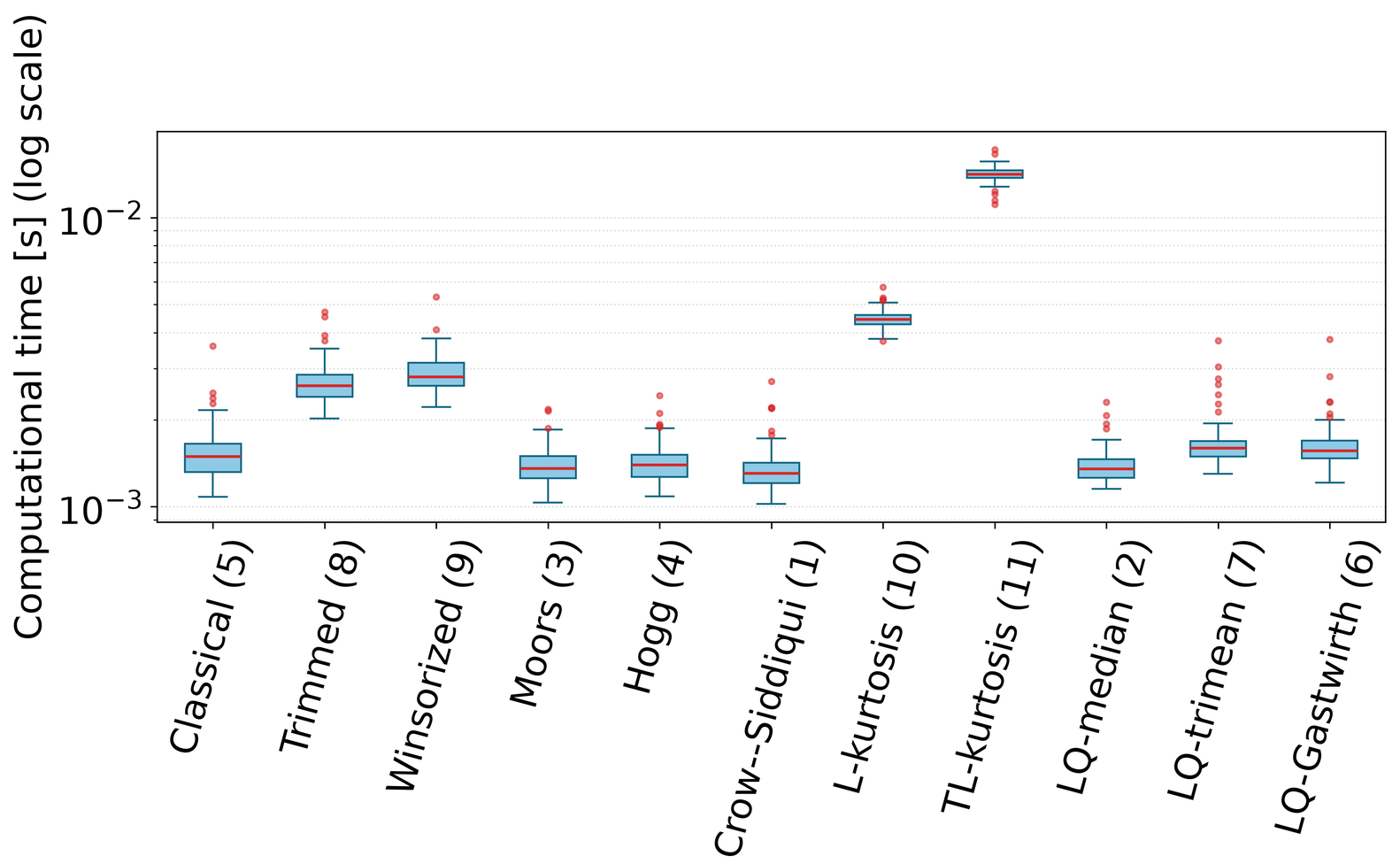}
    \caption{Computational time distributions for the considered estimators over 100 Monte Carlo repetitions. The vertical axis is shown on a logarithmic scale. The numbers in parentheses following the name of an estimator indicate its position in the ranking, where (1) is the fastest and (11) is the slowest.}
    \label{fig:hi_execution_time_boxplots}
\end{figure}

To assess the computational cost of the eleven considered estimators, we recorded their computational times during all simulations described above, using the same models, sampling frequencies, and simulation settings. The resulting distributions are presented as boxplots in Fig.~\ref{fig:hi_execution_time_boxplots}. All experiments were conducted on a workstation equipped with an \textit{AMD64 Family 25 Model 80 Stepping 0, AuthenticAMD} processor and \textit{31 GB of RAM}, running \textit{Windows 10}. All computations were performed using \textit{MATLAB R2024b}. No GPU acceleration was used. 

The computational times vary substantially across the considered sample estimators. Consequently, a linear time scale would make the differences between shorter computational times difficult to distinguish. Therefore, a logarithmic scale is used for the vertical axis to ensure a clear representation of the results across the entire range of measured computational times.

The computational time results presented in Fig. \ref{fig:hi_execution_time_boxplots} show a clear separation between the discussed sample estimators. Crow--Siddiqui is the fastest method, with a median time of approximately $1.30$~ms, followed closely by LQ-median, Moors, and Hogg. Classical kurtosis is only slightly slower, whereas LQ-trimean and LQ-Gastwirth remain within the same order of computational time. The Trimmed and Winsorized estimators require approximately twice as much time as the fastest methods, while L-kurtosis and TL-kurtosis are progressively more expensive.

TL-kurtosis is the  slowest estimator, with a median computational time of about $14.1$~ms, roughly eleven times larger than that of Crow--Siddiqui. Nevertheless, all methods complete a single evaluation in less than $20$~ms in this experiment, which indicates that the computational burden of the estimators themselves is compatible with online processing when evaluations are performed sequentially.

\subsection{Comparative analysis - summary}
\label{subsec:summary}
While the preceding subsections examined individual trajectory quality metrics, early-stage damage sensitivity, and computational cost, selecting an optimal HI for condition monitoring requires evaluating such complementary properties jointly. A specific estimator may respond early to incipient degradation (exhibiting a high detection rate at small fault amplitudes $B$) yet produce irregular or weakly monotonic trajectories at advanced stages, whereas another may offer high stability and low computational time at the expense of delayed fault detection. To synthesize these trade-offs and compare all eleven sample estimators on equal terms across all simulation settings, a multi-criterion evaluation is presented below using radar plots, supported by per-scenario rank heatmaps presented in \ref{app:rankings} and an aggregated podium ranking demonstrated in Tab. \ref{tab:hi-ranking-winners}.
\begin{figure}[h!]
    \centering
    \includegraphics[width=\linewidth]{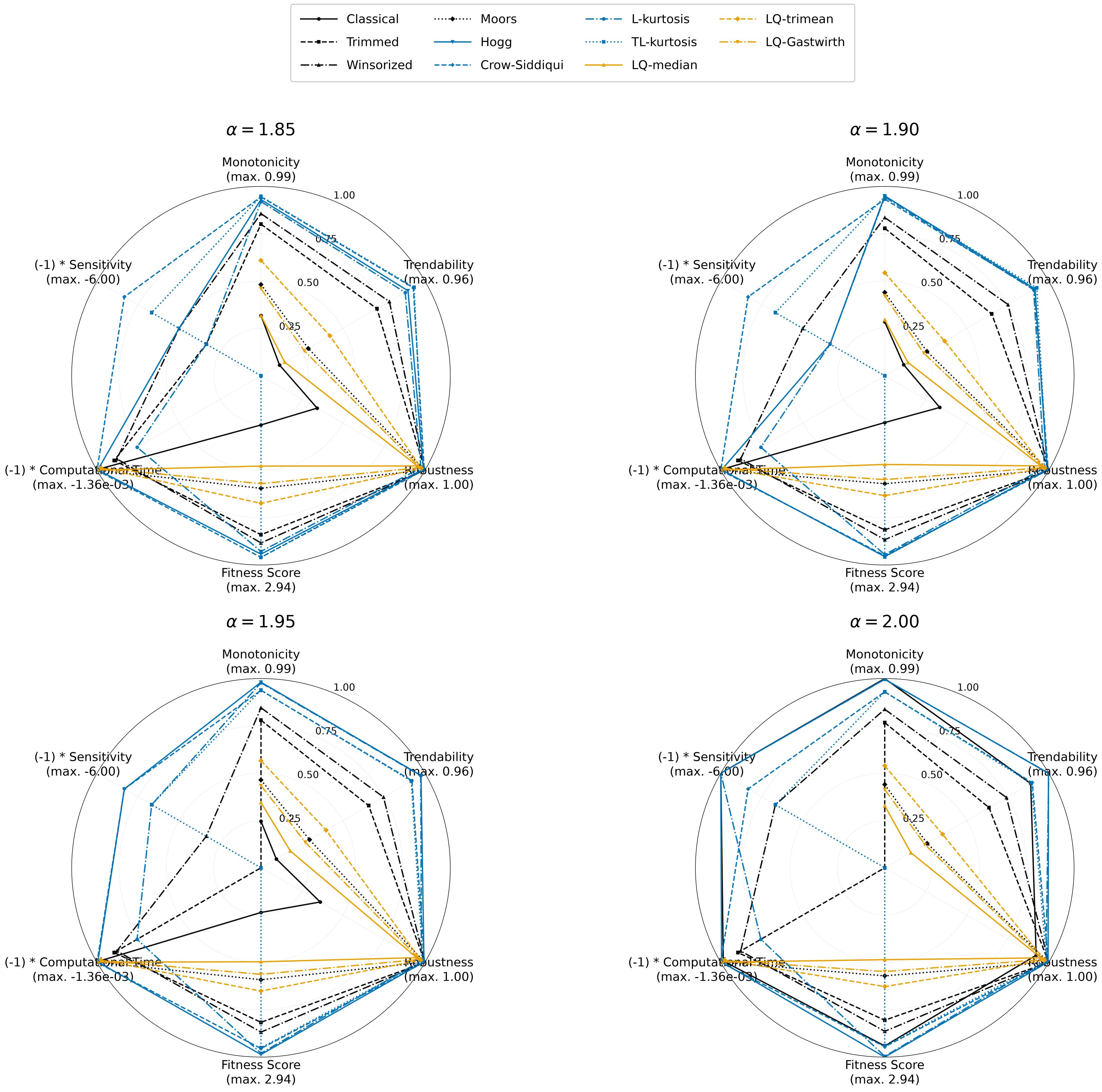}
    \caption{Radar plots of the  criterion values for scenario~1. The computational time and sensitivity axes are inverted so that smaller values are plotted outward.}
    \label{fig:radar_alpha}
\end{figure}

\begin{figure}[h!]
    \centering
    \includegraphics[width=\linewidth]{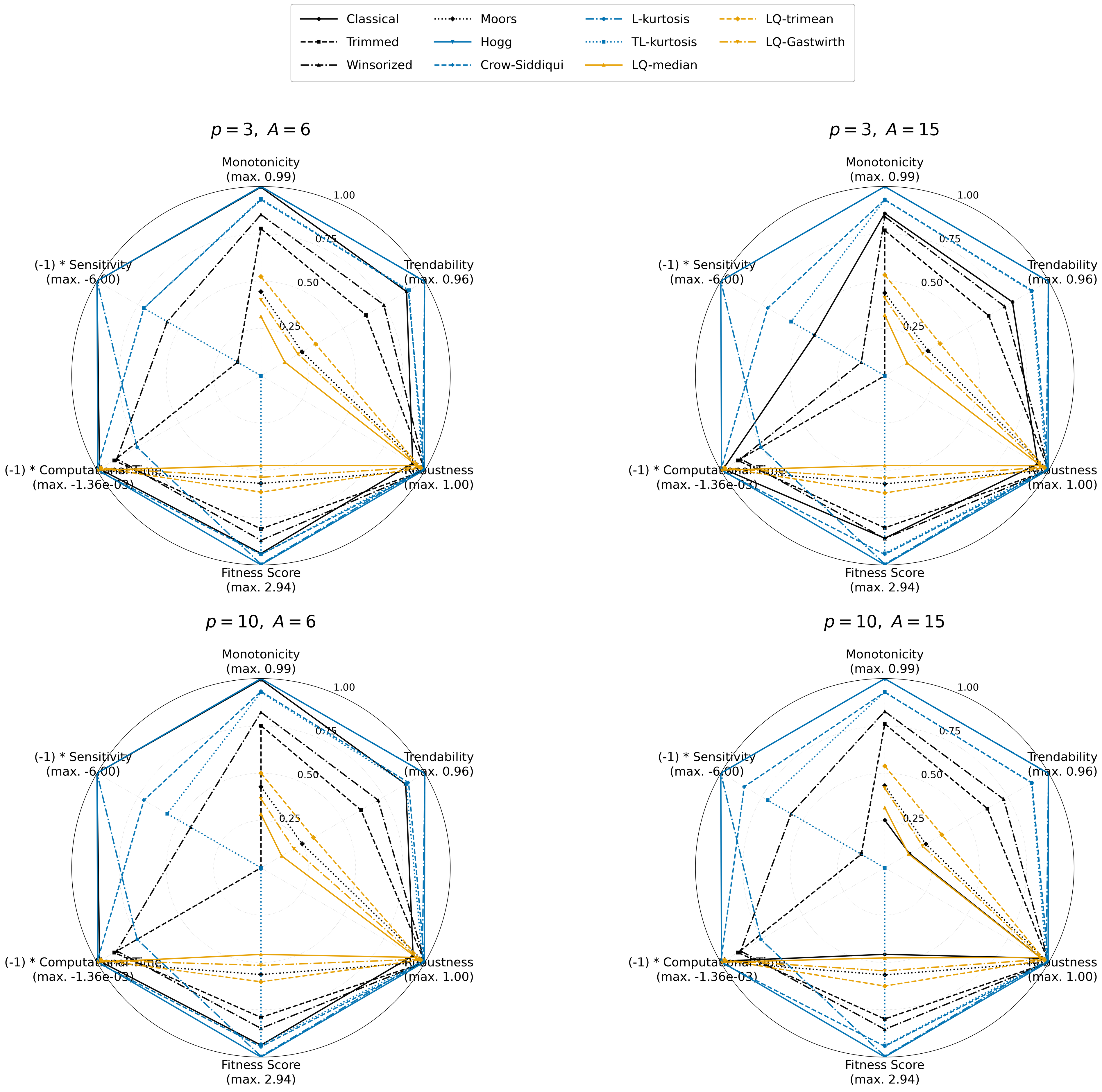}
    \caption{Radar plots of the criterion values for scenario~2. The computational time and sensitivity axes are inverted so that smaller values are plotted outward.}
    \label{fig:radar_outliers}
\end{figure}
The radar plots in Figs.~\ref{fig:radar_alpha} and~\ref{fig:radar_outliers} provide, for each fixed background-noise configuration, an explicit analysis of six criteria: monotonicity, trendability, robustness, and fitness score (mean over Monte Carlo replicates); sensitivity, defined as the smallest $B>0$ for which $S(B)\geq 90\%$; and  computational time (mean computational time from the benchmark table, shared across scenarios). The axes are scaled independently because the six criteria have different units and ranges; consequently, the radial extent should be compared within a criterion and scenario, not as a direct cross-axis magnitude. Because the criteria have different interpretations (a higher value is better for the four trajectory metrics; a lower value is better for sensitivity and computational time) - we decide that inverting computational time and sensitivity makes an outward displacement favorable for all six criteria, while gaps indicate that the $90\%$ sensitivity threshold was not reached. The radar plots show that while no single estimator wins on all six criteria, clear leaders stand out depending on the diagnostic priority. Across both noise scenarios, Hogg-kurtosis and L-kurtosis form the widest outer envelopes for trajectory quality (monotonicity, trendability, and fitness score) and maintain strong sensitivity to early damage. On the robustness axis, Winsorized  and Trimmed kurtosis achieve the highest values, though all robust estimators remain close to the maximum. In contrast, classical kurtosis collapses toward the center in all non-Gaussian conditions. Meanwhile, Crow--Siddiqui offers the best overall balance, combining the fastest computational time with strong diagnostic performance across all axes.

Table~\ref{tab:hi-ranking-winners} complements the results presented in radar plots. This table was prepared on the basis of the rankings demonstrated in \ref{app:rankings} for the $\alpha-$stable distributed background noise (Fig. \ref{fig:ranking_alpha}) and the Gaussian contaminated background noise  (Fig. \ref{fig:ranking_outliers}), and it demonstrates the ranking of estimators based on a specific criterion (i.e., monotonicity, trendability, robustness, fitness score, sensitivity to early-stage damage, and computational time). It ranks the estimators based on the eight background-noise configurations (four for $\alpha$-stable - scenario 1; and four for Gaussian contaminated  settings - scenario 2).  Each table entry names the estimator(s) ranked by the number of wins based on a specific criterion; ties list all co-leaders at that podium place. The numbers in parentheses indicate how many of the 8 cases (four $\alpha$ levels in scenario 1 and four (p, A) pairs in scenario 2) a given estimator achieved a specific rank.

The conclusions are similar to those obtained based on the analysis of radar plots. 
Hogg-kurtosis most often ranks first for monotonicity, fitness score, and sensitivity; this is consistent with a strong early response in the trajectory analysis demonstrated  in  Section \ref{subsec:sensitivity_early_stage_damage}, but it is not the leader in robustness or computational time. However, Fig.~\ref{fig:metric-alpha} and Fig.~\ref{fig:metric-outliers} show that all robust estimators exhibit a high degree of robustness across all analyzed cases. Therefore, this is not the primary criterion. The L-kurtosis leads in trendability at the first podium and is second for the fitness score. Winsorized and Trimmed kurtosis occupy the top two podium places for robustness. Crow--Siddiqui is the fastest in the majority of discussed  configurations (of background noise) and frequently appears on the third fitness score podium. The classical sample estimator reaches only the third podium for monotonicity, in line with its limited utility under heavy-tailed or strongly contaminated noise.
\begin{table}[h!]
\centering
\footnotesize
\caption{Estimators with the most rankings at positions 1--3 per criterion across all simulation settings. The numbers in parentheses indicate in how many of the 8 cases (four $\alpha$ levels in scenario 1 and four (p, A) pairs in scenario 2) a given estimator achieved a specific rank.}
\label{tab:hi-ranking-winners}
\begin{tabular}{lcccccc}
\toprule
Podium & Monotonicity & Trendability & Robustness & Fitness score  & Sensitivity & Computational time \\
\midrule
1. & Hogg (6) & L-kurtosis (5) & Winsorized (8) & Hogg (6) & Hogg (6) & Crow-Siddiqui (8) \\ \hline 
2. & L-kurtosis (5) & Hogg (6) & Trimmed (8) & L-kurtosis (6) & TL-kurtosis (2) &  LQ-median (8) \\ \hline 
\multirow{3}{*}{3.}
    & Classical (2)   & Crow-Siddiqui (6) & Moors (6) & Crow-Siddiqui (7) & Crow-Siddiqui (2) &  Moors (8) \\
    & L-kurtosis (2)  &                  &            &                    &   Winsorized (2)         &  \\
    & TL-kurtosis (2) &                  &            &                    &           &             \\ 
\bottomrule
\end{tabular}
\end{table}

\section{Experimental validation on benchmark signals}\label{benchmark}

In this section,  the effectiveness of the proposed approach is demonstrated on the XJTU-SY benchmark data set. The  description of this data set is presented in Section \ref{XJTU_descr} and the analysis is shown in Section \ref{XJTU_analysis}.

\subsection{Description of the XJTU-SY data set}\label{XJTU_descr}

\begin{figure}[H]
    \centering
    \includegraphics[width=0.5\textwidth]{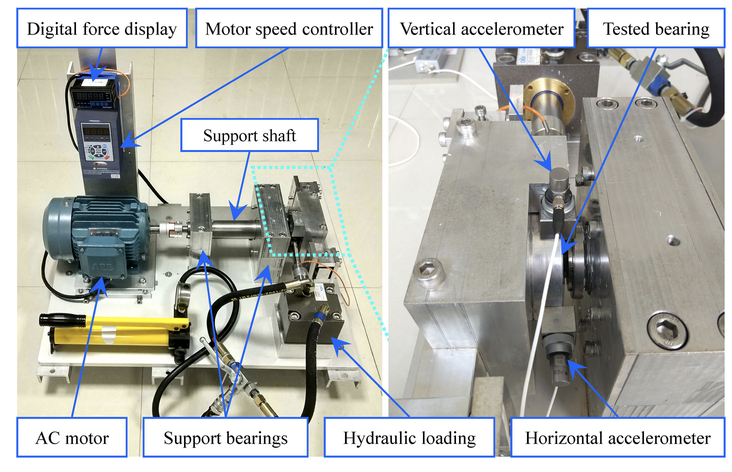}
    \caption{Testbed of XJTU-SY data set  \cite{wang2018hybrid}.}
    \label{XJTU_SY_test_rig}
\end{figure}

To further verify the proposed robust approaches, we utilize the benchmark XJTU-SY bearing data set provided by Xi'an Jiaotong University in collaboration with Changxing Sumyoung Technology Co., Ltd.  \cite{wang2018hybrid}. 
We treat this data set as a "light" non-Gaussian scenario, given that the background noise impulsiveness is not pronounced and the non-cyclic impulses are characterized by low occurrence frequency and limited magnitude.
The data set comprises run-to-failure signals recorded from rolling element bearings under various operating conditions, including three motor speeds (2100 RPM, 2250 RPM, 2400 RPM) and three radial loads (12000 N, 11000 N, 10000 N). 
Vibration signals were captured every minute at a sampling frequency of 25600 Hz, yielding 32768 samples per segment (equivalent to 1.28 s duration). The failure of each component was verified via physical inspection.  
In this study, our analysis focuses on the horizontal vibration signals of Bearing 1\_1.
The experimental setup is illustrated in Fig.~\ref{XJTU_SY_test_rig}.

\subsection{Analysis of the XJTU-SY data set}\label{XJTU_analysis}

\begin{figure}[H]
    \centering
    \includegraphics[width=0.7\textwidth]{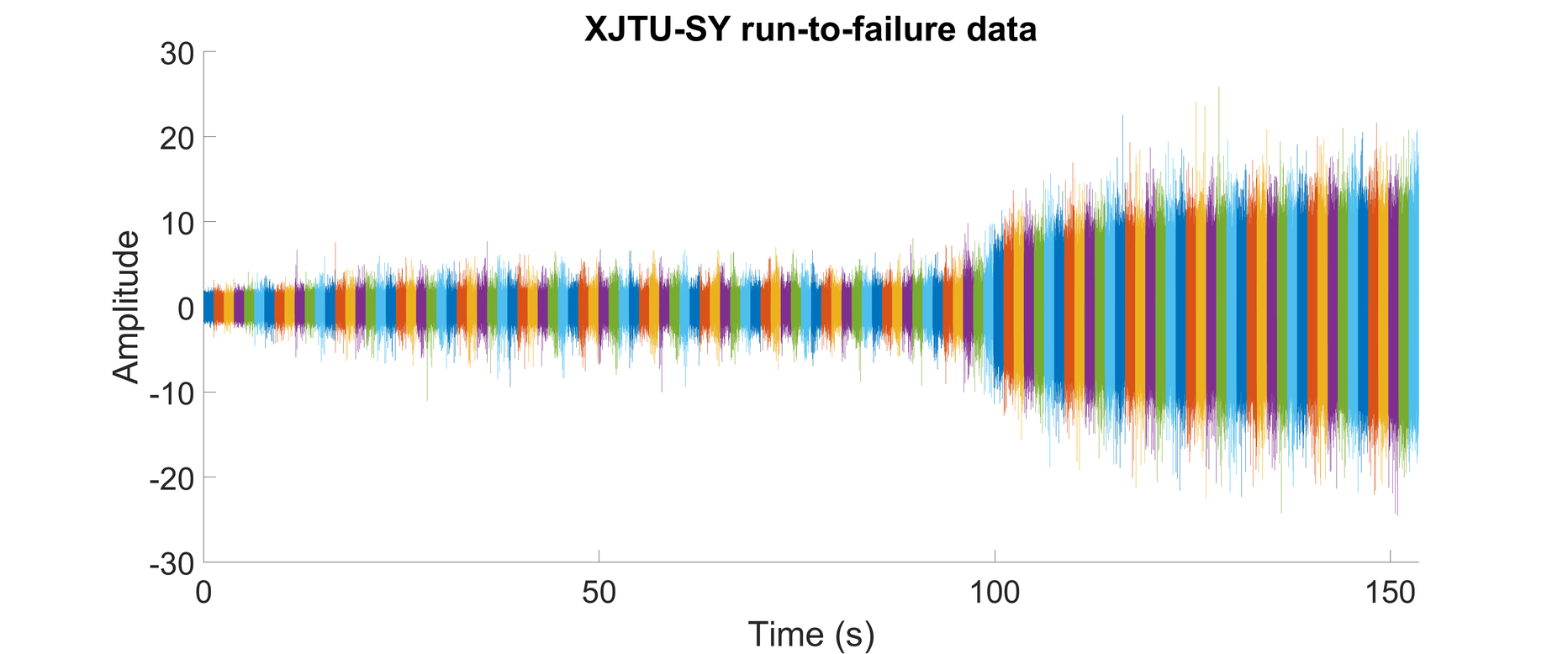}
    \caption{Consecutive segments for XJTU-SY run-to-failure data set.}
    \label{fig_XJTU_run_to_failure}
\end{figure}

In this section, the results for the XJTU-SY test rig data are presented. In Fig. \ref{fig_XJTU_run_to_failure}, the run-to-failure data are shown for consecutive segments. It can be seen that up to 95 s (segment no. 74) of the entire signal, there is almost no visible change in signal variance. From 95 s to 100 s (segment no. 78), there is a rapid increase in signal variance. Then, the energy of the following segments slowly increases up to segment no. 120.

\begin{figure}[H]
    \centering
    \includegraphics[width=0.8\textwidth]{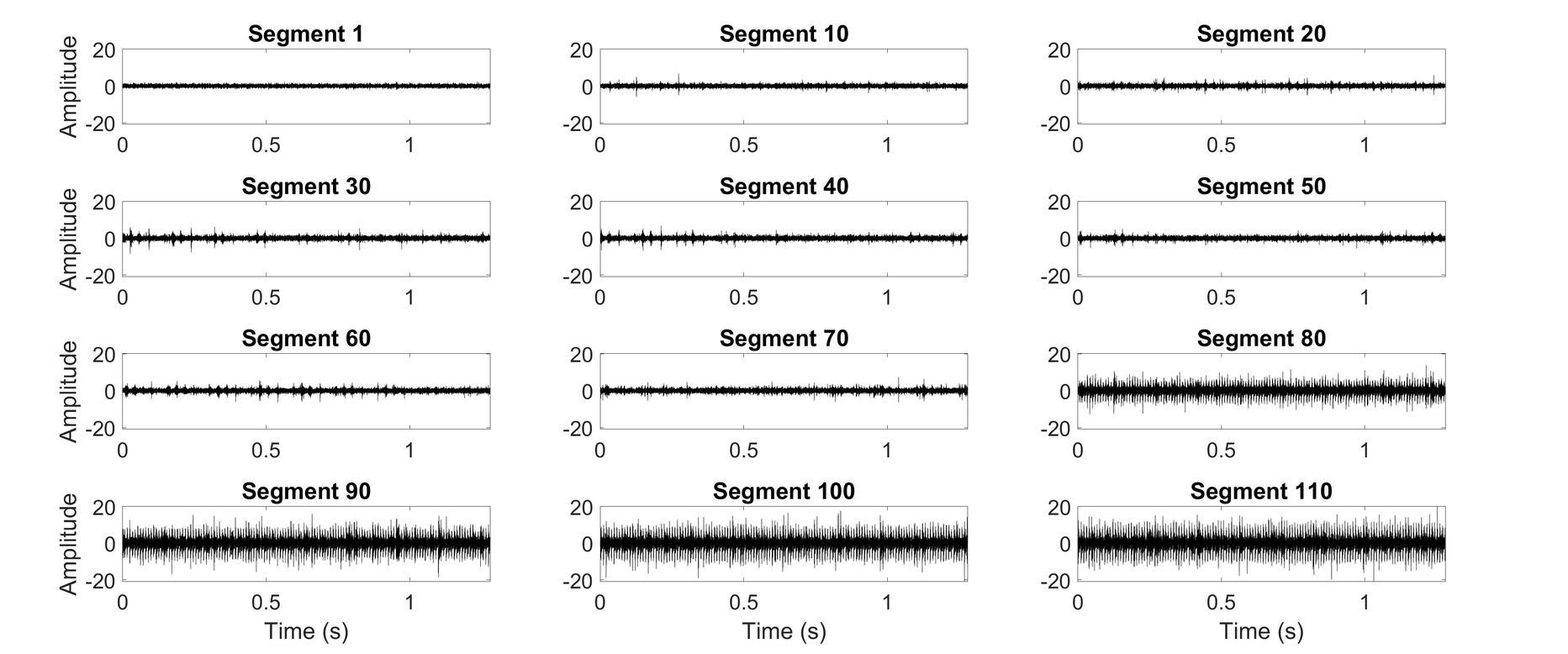}
    \caption{Example raw signals from the XJTU-SY data set.}
    \label{fig_XJTU_raw}
\end{figure}

In Fig. \ref{fig_XJTU_raw}, the example segments of the XJTU-SY data are shown. One can see that up to segment no. 70, there are no visible cyclic impulses related to the progressing damage. Furthermore, the energy of the signal is very small. Segment no. 80 contains significant cyclic impulses; thus, this segment can be considered as obtained from the faulty state of the machine. The following segments present developing damage -- the amplitude of the cyclic impulses is higher, and the energy of the signal is also greater than that of the previous segments.

\begin{figure}[H]
    \centering
    \includegraphics[width=0.8\textwidth]{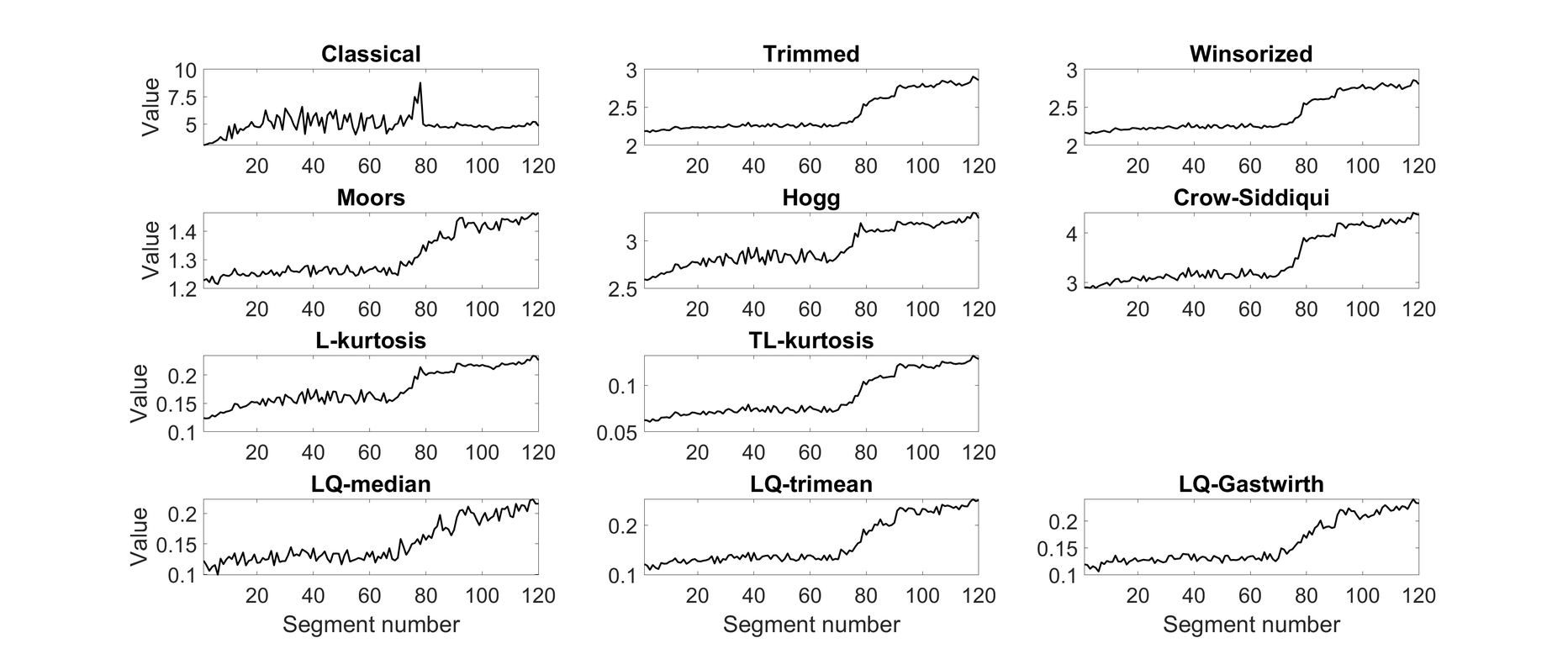}
    \caption{HI trajectories derived for XJTU-SY data set.}
    \label{XJTU_HI}
\end{figure}

In Fig. \ref{XJTU_HI}, the HI trajectories derived from the XJTU-SY data are demonstrated.  To obtain the HI trajectories, the estimators discussed in this article are derived for consecutive segments. As an initial observation from visual inspection, the classical kurtosis estimator demonstrates a distinct lack of monotonicity. Prior to fault progression (up to segment no. 70), the estimator displays high variance; subsequently, a short increase is immediately followed by a steep decline, causing classical kurtosis to yield nearly identical values for healthy and damaged states (segments no. 80 to 120). There is high variability, especially for the healthy state (up to segment no. 70). Then, there is a short increase in HI and a rapid decrease. This estimator takes  similar values for healthy and faulty states (from segment no. 80 to segment no. 120). 

Robust estimators yield completely different feature trends compared to classical kurtosis. They are monotonic and reflect the nature of the degradation process, exhibiting low values for healthy states and high values as damage progresses. The differences among individual robust estimators concern the fluctuations of the HI in both the healthy and faulty states, as well as the difference in levels between these states. In terms of low fluctuations, the Trimmed and Winsorized estimators, as well as TL-kurtosis, are particularly noteworthy, as they are characterized by low dispersion around the mean value of the indicator. It should be noted that individual robust estimators span vastly different value ranges. Inferring the superiority of one measure over another in the context of state separability (fault detection) based on a visual inspection of the trends can be ambiguous and requires objective criteria.

\begin{figure}[H]
    \centering
    \includegraphics[width=0.7\textwidth]{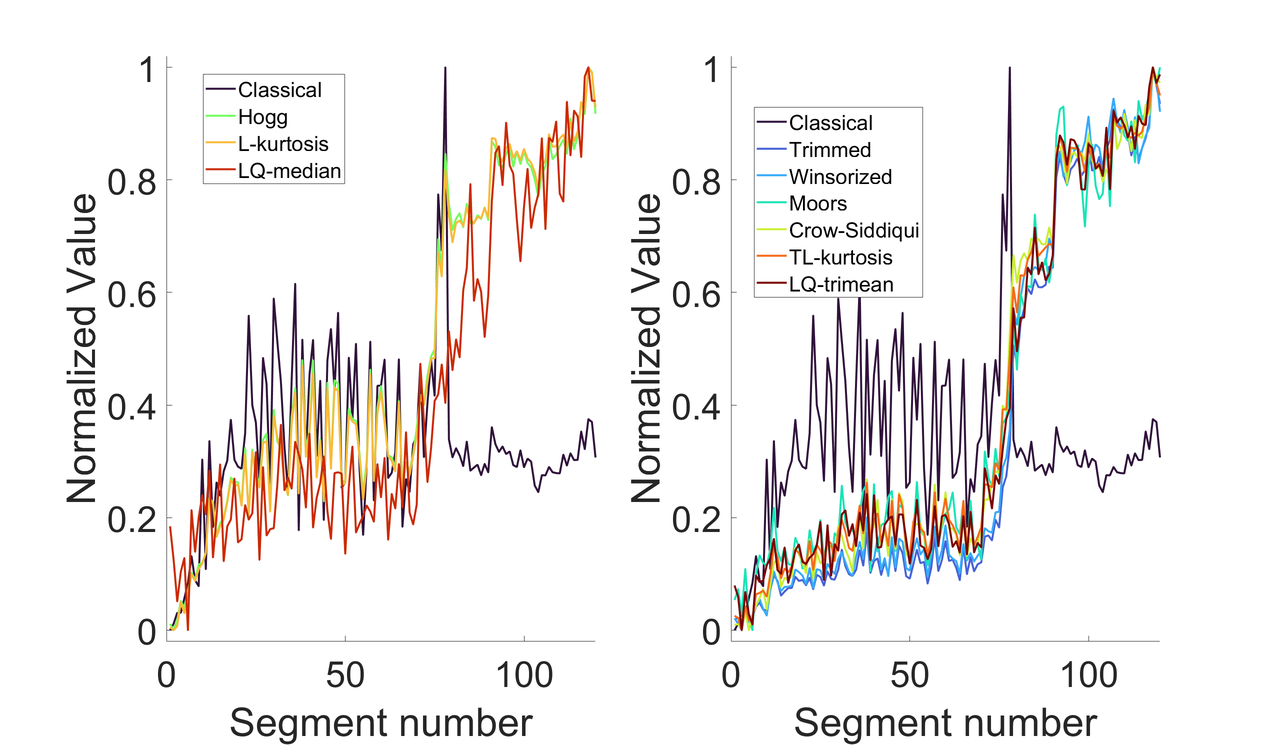}
    \caption{Normalized HI trajectories derived for XJTU-SY data set.}
    \label{XJTU_HI_norm}
\end{figure}

In Fig. \ref{XJTU_HI_norm},  we present the normalized HI trajectories from Fig. \ref{XJTU_HI}. For this purpose, we use the min--max scaling, which for HI trajectory
$Y=\{Y_1,Y_2,\ldots,Y_M\}$ 
is defined by:
\begin{equation}
\mathrm{Y}^{\mathrm{norm}}_j
=
\frac{\mathrm{Y}_j - \min\limits_{k} \mathrm{Y}_k}
{\max\limits_{k} \mathrm{Y}_k - \min\limits_{k} \mathrm{Y}_k}.
\end{equation}

This approach maps the HI trajectories to the interval $[0,1]$. In Fig. \ref{XJTU_HI_norm}, one can see that the classical kurtosis estimator exhibits the highest variability during the healthy state, yielding values in the faulty regime that are comparable to (or even lower than) the baseline. Robust alternatives show a significantly better monotonic character than classical kurtosis. One can detect fault occurrences using the proposed estimators. However, there are differences between robust estimators. The left subplot demonstrates that although the selected group of estimators exhibits fluctuations similar to those of classical kurtosis for the healthy state, it successfully detects the onset of damage, whereas classical kurtosis fails to respond. In the right subplot, we present a group of robust indicators that perform effectively under both conditions, exhibiting a substantial difference from classical kurtosis in both healthy and faulty states.

\begin{figure}[H]
    \centering
    \includegraphics[width=0.7\textwidth]{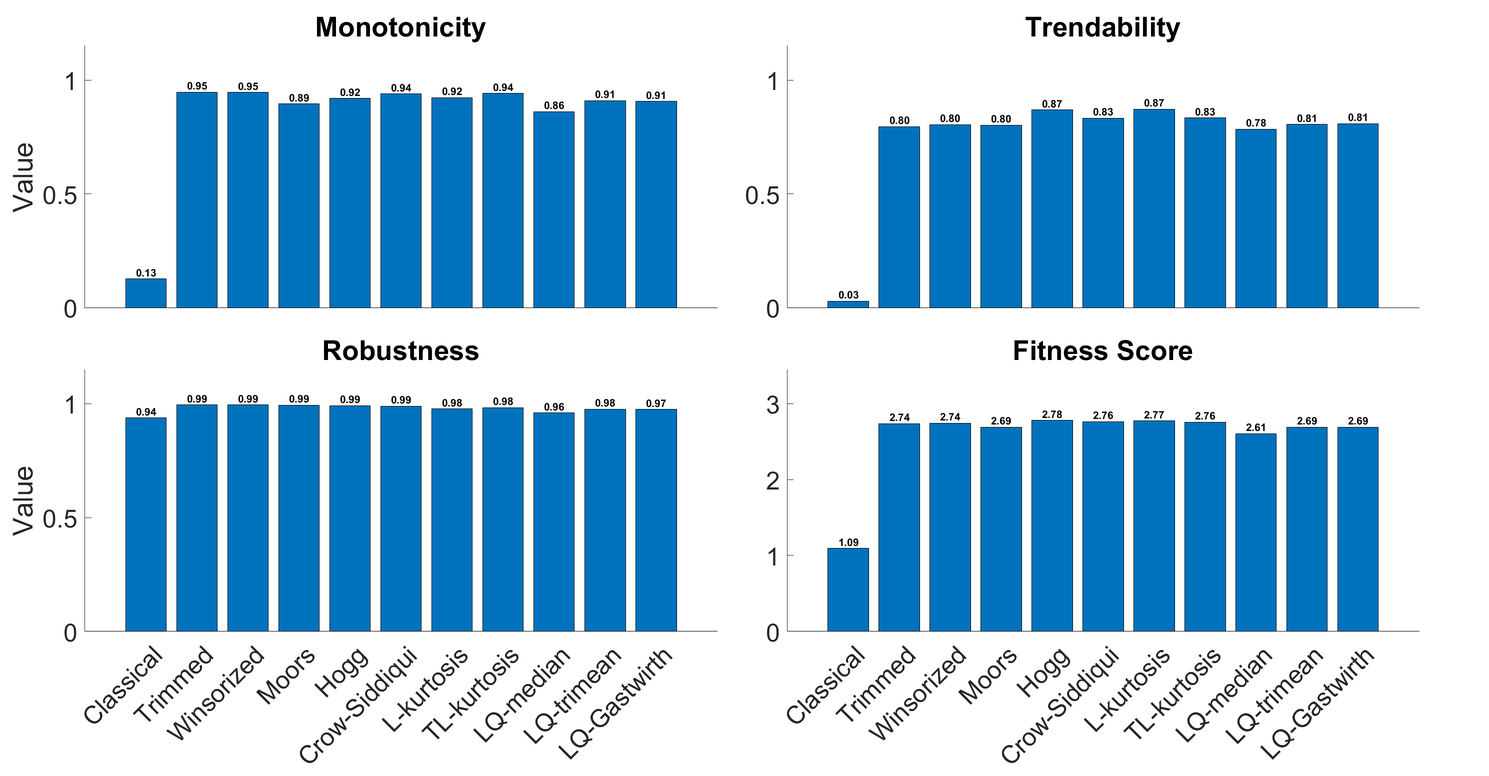}
    \caption{HI trajectory performance metrics derived for XJTU-SY data set based on discussed sample estimators. }
    \label{XJTU_HI_assessment}
\end{figure}

A performance comparison of the considered kurtosis estimators is presented in Fig.~\ref{XJTU_HI_assessment}, incorporating four HI metrics: monotonicity, trendability, robustness, and the fitness score (see \ref{app:definitions} for detailed definitions). Across all four metrics, classical kurtosis yields the lowest values. Among the robust alternatives, the Trimmed, Winsorized, and Crow--Siddiqui estimators achieve the highest monotonicity; nonetheless, all robust estimators exceed a monotonicity threshold of 0.8. Conversely, the Hogg and L-kurtosis estimators exhibit the highest trendability. Robustness remains consistently high across all evaluated estimators, including classical kurtosis, rendering it less effective as a key differentiator. Finally, the fitness score reaches its peak for Hogg and L-kurtosis, consistent with the findings from the simulation study.

\begin{figure}[H]
    \centering
    \includegraphics[width=0.7\textwidth]{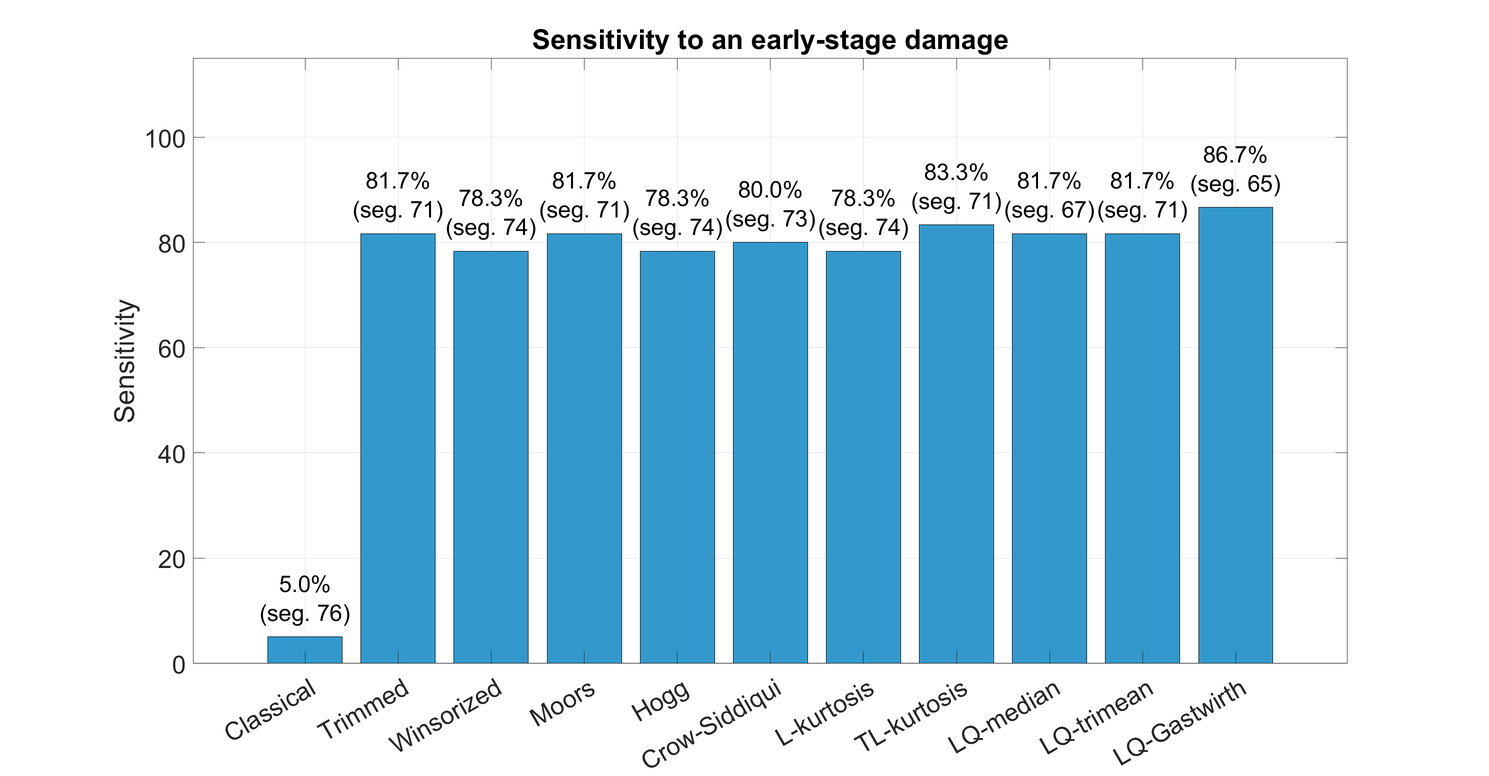}
    \caption{Comparison of sensitivity of HI trajectories derived for XJTU-SY data set based on discussed kurtosis estimators. 
       }
    \label{XJTU_sensitivity}
\end{figure}

In the benchmark data analysis, consistent with the simulation study, the sensitivity of the candidate estimators to early-stage damage was also evaluated (see Fig.~\ref{XJTU_sensitivity}). In this evaluation, segments 1--60 represent the healthy state and are used to estimate the baseline quantiles (see Section~\ref{subsec:sensitivity_early_stage_damage} for the detailed procedure), while segments 61 to 120 serve as the testing set. Fig.~\ref{XJTU_sensitivity} displays both the first passage time (segment index) and the percentage of threshold exceedances. Classical kurtosis achieves only a 5\% exceedance rate across segments 61--120 and exhibits the latest detection time (segment no.~76). Consequently, it is unsuitable as a fault detector in this case because, following a brief spike, its values drop back below the healthy-stage baseline average. In contrast, the robust kurtosis estimators demonstrate consistent performance and prove to be effective fault detectors.

It should be noted that the LQ-Gastwirth estimator achieved both the highest exceedance rate ($86.7\%$) and the earliest nominal detection time (segment no.~65). However, a closer inspection indicates that this early trigger was caused by random indicator fluctuations; careful visual inspection suggests that the actual fault onset most likely occurs at segment no.~74, which aligns with the detection times reported by Winsorized, Hogg, and L-kurtosis.

Another approach to assess the HI trajectories is to measure the separability between healthy and faulty states. To visualize the distributions of HI values across different states and kurtosis estimators, we used kernel density estimation (KDE, see Eq. (\ref{kde_est}) in \ref{appx_XJTU}). Figure \ref{XJTU_ksdensity_raw} in \ref{appx_XJTU} presents the resulting comparisons.
We expect that the KDE derived for HI from the healthy states significantly differs from the KDE derived for HI from the faulty state.
In Fig. \ref{XJTU_ksdensity_raw}, it can be seen that only for classical kurtosis the KDEs overlap.
Additionally, the KDE for HI from the damaged state is entirely contained within the significantly wider KDE for HI from the healthy state, making both states inseparable.
For the other estimators, the KDEs are separated. 
Only for LQ-median there is a small overlap in 0.15.
This demonstrates a clear distinction between the health states for alternative estimators. 
To quantify this observation, we adopt the Fisher criterion  (see \ref{app:definitions} for more details) between HIs from healthy and faulty states.
The Fisher criterion between two data sets measures separability as the ratio of the squared difference between their means to the sum of their variances.
The higher Fisher criterion means a higher separability between the considered data sets. In our case this indicates a higher separability between healthy and faulty states.

\begin{figure}[H]
    \centering
    \includegraphics[width=0.7\textwidth]{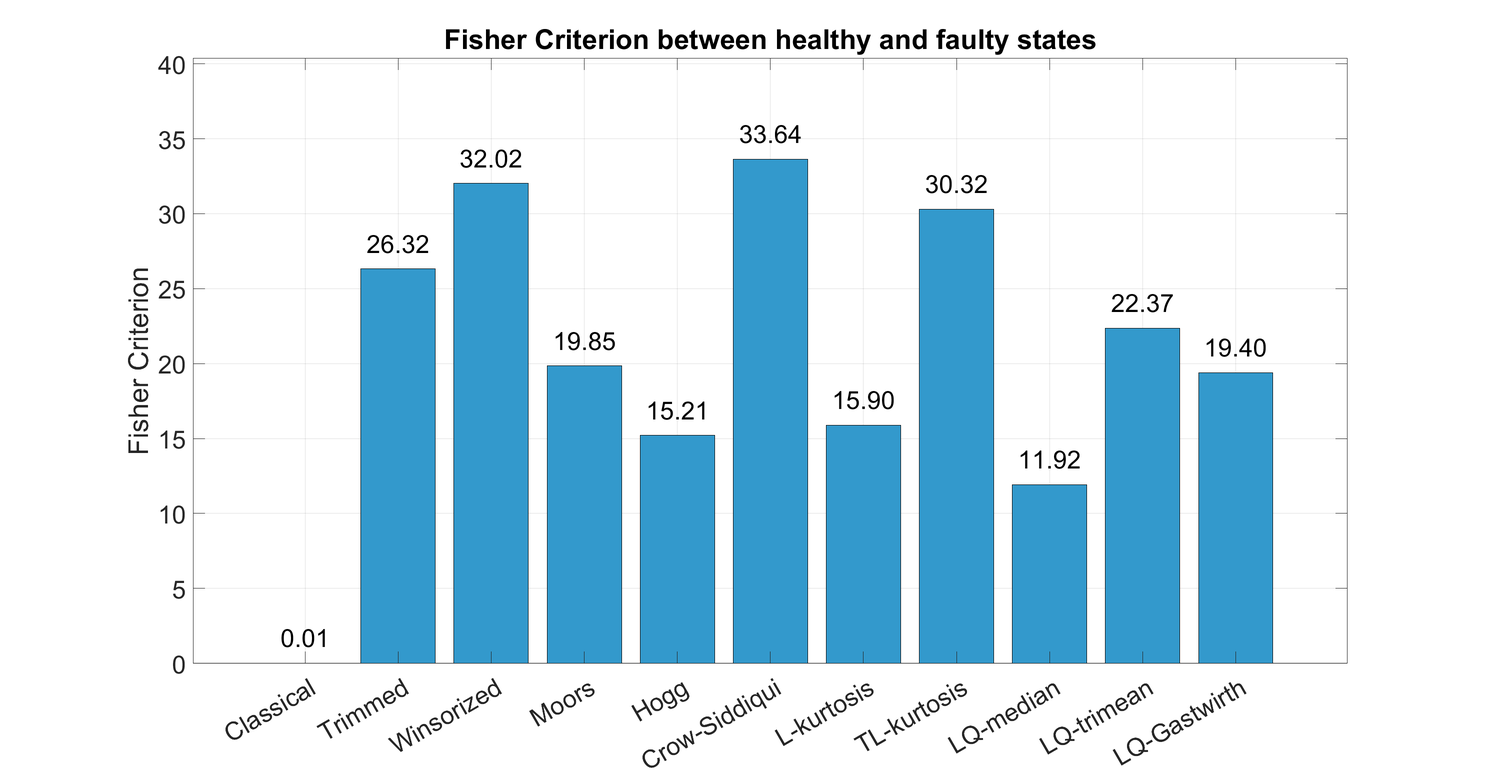}
    \caption{Comparison of Fisher criterion between HI from healthy state and HI from faulty state of XJTU-SY data set based on discussed kurtosis estimators. 
       }
    \label{XJTU_fisher_criterion}
\end{figure}

The corresponding results are presented in Fig. \ref{XJTU_fisher_criterion}.
Similarly, as in Fig. \ref{XJTU_sensitivity}, the healthy state covers HI values from segment no. 1 up to segment no. 60, while the faulty state includes segments 80 - 120. 
In Fig. \ref{XJTU_fisher_criterion}, one can see that the classical kurtosis obtains the smallest Fisher criterion (0.01). Each of the alternative kurtosis estimators obtains higher values of the Fisher criterion, especially Crow-Siddiqui (33.64), Winsorized (32.02), and TL-kurtosis (30.32). This result clearly indicates that these estimators are significantly better at distinguishing machine health states.

In summary, the results presented in this section demonstrate that the classical kurtosis estimator is ineffective for tracking machine degradation in the examined benchmark data set. Notably, this data set was classified as a "light" non-Gaussian case, meaning that the impulsive behavior of the background noise is subtle. In contrast, the robust kurtosis estimators yield consistently comparable performance: they remain robust to disturbances not related to the damage, effectively track developing damage, and provide clear separability between machine health states.
Hogg, L-kurtosis, and LQ-median exhibit the lowest Fisher criterion values due to their relatively high variance and elevated mean levels under healthy conditions. Conversely, according to the Fisher criterion, the top-performing robust estimators are Trimmed, Winsorized, Crow-Siddiqui, and TL-kurtosis, which maintain low variance and small baseline values in the healthy state. These findings are consistent with a visual inspection of the trajectories shown in Fig.~\ref{XJTU_HI_norm}.
 
\section{Conclusions}
\label{sec:conclusions}

In this study, ten robust kurtosis-inspired estimators, classified into four distinct categories, were systematically evaluated as time-domain HIs for machine condition monitoring. The considered alternatives, designed to overcome the high sensitivity of classical sample kurtosis to heavy-tailed distributions and impulsive contamination, were investigated using two synthetic signal scenarios: $\alpha$-stable noise and Gaussian noise contaminated by sparse impulses, as well as a benchmark laboratory vibration dataset.

The preliminary visual inspection shows that the advantages of robust estimators become particularly important under non-Gaussian background conditions. In the synthetic experiments, classical sample kurtosis exhibits large variability in impulsive cases and fails to provide a monotonic indication of fault progression. The robust alternatives, in contrast, produce more stable and regular HI trajectories. The extensive comparative performance analysis, conducted across five quantitative criteria, also demonstrates that robust estimators significantly outperform classical kurtosis in heavy-tailed and impulsive noise environments. While classical sample kurtosis suffers from severe baseline variability in the healthy state and fails to maintain monotonicity during fault progression, the robust alternative estimators provide higher stability, smooth monotonic trends, and improved sensitivity to early-stage damage. This fundamental difference stems from  mathematical formulations: classical sample kurtosis relies on fourth-order central moments, which disproportionately amplify outliers. In contrast, the alternative estimators suppress heavy-tailed disturbances either by discarding or capping extreme observations (as in Trimmed and Winsorized kurtosis) or by relying on order statistics, quantiles, and linear combinations of ranked data (such as L-moments, Hogg, and Crow--Siddiqui estimators) that inherently bound the influence of extreme values.

Ultimately, no single estimator serves as a universal solution across all operating conditions; instead, the optimal choice depends on the specific diagnostic priority. Readers seeking to select the most suitable estimator for a particular criterion are referred to Tab.~\ref{tab:hi-ranking-winners}, which summarizes the top-performing estimators across each evaluated metric. Overall, based on the Monte Carlo simulations across both $\alpha$-stable and contaminated Gaussian background noise scenarios, the recommended estimators can be grouped according to the primary diagnostic objective:
\begin{itemize}
    \item \textbf{Hogg- and L-kurtosis} (best overall diagnostic performance) - both indicators dominate the degradation-tracking criteria, securing the top two podium positions in monotonicity, trendability, and fitness score. Specifically, Hogg-kurtosis ranks first in early-stage sensitivity in the simulation study, while L-kurtosis leads in trendability.
    \item \textbf{Winsorized and Trimmed kurtosis} (highest trajectory stability) - although all robust estimators exhibit high baseline robustness, such two measures consistently occupy the top podium positions for this criterion, making them optimal when maximum suppression of baseline variance is required.
    \end{itemize}
To support practical implementation, the computational cost of the candidate estimators is also evaluated as a secondary selection criterion when diagnostic performance is comparable. Under real-time or online condition monitoring constraints, computational time becomes critical. Here, the \textbf{Crow--Siddiqui} estimator stands out as the most computationally efficient option, achieving the fastest computational time in most scenarios while maintaining podium-level performance in trendability, fitness score, and sensitivity.

In addition, the experimental results confirm that the robust estimators also outperform classical kurtosis for the benchmark data set, which exhibits "light" non-Gaussian behavior. In this case, the discussed robust sample estimators provide clear HI trends where classical kurtosis failed to indicate fault progression. The results received for the benchmark data are consistent with those obtained for the synthetic signals.

Our findings demonstrate that robust kurtosis-inspired estimators can provide an effective alternative to the classical sample kurtosis in technical diagnostics, especially when the background noise is non-Gaussian or affected by sparse impulsive disturbances, offering enhanced stability without requiring additional signal filtering. Consequently, future work will focus on incorporating robust formulations into advanced diagnostic frameworks in which classical kurtosis often fails. In particular, robust extensions of spectral kurtosis and kurtogram-based methods will be investigated with the aim of improving frequency-band selection in the presence of non-Gaussian impulsive background noise. In parallel, more diverse data with various non-Gaussian noise will be measured and analyzed. This is required for a more complete validation of proposed estimators on real data.

\section*{Acknowledgements}
The work  is supported by National Center of Science under Weave-Unisono project \\No. 2025/07/Y/ST8/00070 ''Advanced signal processing techniques for cyclostationary modelling in Gaussian and non-Gaussian noisy environment -detection of cyclic sources, estimation, optimisation of algorithms and validation in the context of fault identification''.

\bibliography{mybibliography}
\clearpage

\appendix

\section{Summary of the population parameters and the corresponding sample estimators}\label{app_tab}
 Table~\ref{tab:robust_kurtosis_summary_table} summarizes the population
parameters and the corresponding sample estimators considered in this study. The table reports the notation of the population parameters, the reference to
the equation defining them, and the corresponding reference value for the standard
Gaussian distribution. The last two columns contain the sample estimators and
the reference to their formulas. For the first group corresponding to the moment-based measures with sample modification, no separate population parameters are reported in the
table. In this case, the robustness is introduced by modifying the observed sample while preserving the classical moment-ratio form of the classical kurtosis. 
\begin{table}[h!]
\renewcommand{\arraystretch}{1.5}
\centering
\caption{Summary of the population parameters and the corresponding sample estimators considered in this study. The classical sample kurtosis is included as the baseline for comparison, Gaussian reference values are given for the theoretical measures, and the vertical line separates population quantities from sample estimators.}
\label{tab:robust_kurtosis_summary_table}

\begin{tabular}{
>{\raggedright\arraybackslash}m{0.25\linewidth}
>{\centering\arraybackslash}m{0.1\linewidth}
>{\centering\arraybackslash}m{0.18\linewidth}
|
>{\raggedright\arraybackslash}m{0.235\linewidth}
>{\centering\arraybackslash}m{0.1\linewidth}
}
\hline
\multicolumn{1}{c}{\textbf{Population parameter}} &
\textbf{Formula} &
\textbf{Ref. value} &
\multicolumn{1}{c}{\textbf{Sample estimator}} &
\textbf{Formula} \\
\hline\hline

\multicolumn{5}{c}{\textbf{Classical kurtosis}} \\
\hline
Kurtosis $K$ &
Eq. (\ref{eq:kurtosis}) &
$3$ &
Sample kurtosis $\widehat{K}$ &
Eq. (\ref{eq:classical_sample_kurtosis}) \\
\hline\hline

\multicolumn{5}{c}{\textbf{1. Moment-based measures with sample modification}} \\
\hline
& & &
Trimmed kurtosis $\widehat{K}_{\mathrm{tr}}$ &
Eq. (\ref{eq:Trimmed_kurtosis}) \\[1em]

& & &
Winsorized kurtosis $\widehat{K}_{w}$ &
Eq. (\ref{eq:Winsorized_kurtosis}) \\
\hline\hline

\multicolumn{5}{c}{\textbf{2. Quantile- and tail-based measures}} \\
\hline
Moors kurtosis $K_{\mathrm{M}}$ &
Eq. (\ref{moors}) &
$1.233$ &
Sample Moors kurtosis $\widehat{K}_{\mathrm{M}}$ &
Eq. (\ref{eq:moors_kurtosis}) \\[1em]
Hogg kurtosis $K_{\mathrm{H}}$ &
Eq. (\ref{Hogg}) &
$2.585$ &
Sample Hogg kurtosis $\widehat{K}_{\mathrm{H}}$ &
Eq. (\ref{eq:hogg_kurtosis}) \\[1em]
\makecell[l]{Crow-Siddiqui kurtosis $K_{\mathrm{CS}}$} &
Eq. (\ref{KCS}) &
$2.906$ &
Sample Crow-Siddiqui kurtosis $\widehat{K}_{\mathrm{CS}}$ &
Eq. (\ref{eq:crow_siddiqui_kurtosis}) \\
\hline\hline

\multicolumn{5}{c}{\textbf{3. L-moment-based measures}} \\
\hline
L-kurtosis $K_{\mathrm{L}}$ &
Eq. (\ref{eq:l_kurtosis_population}) &
$0.123$ &
Sample L-kurtosis $\widehat{K}_{\mathrm{L}}$ &
Eq. (\ref{eq:l_kurtosis}) \\[1em]

TL-kurtosis $K_{\mathrm{TL}}^{(1,1)}$ &
Eq. (\ref{eq:tl_kurtosis_population}) &
$0.062$ &
Sample TL-kurtosis $\widehat{K}_{\mathrm{TL}}^{(1,1)}$ &
Eq. (\ref{eq:tl_kurtosis_general}) \\
\hline\hline

\multicolumn{5}{c}{\textbf{4. LQ-moment-based measures}} \\
\hline
\makecell[l]{Median-based LQ-kurtosis \\$K_{\mathrm{LQ,MED}}$, $p=0$}
&
Eq. (\ref{eq:lq_kurtosis_population}) &
$0.116$ &
Sample median-based LQ-kurtosis $\widehat{K}_{\mathrm{LQ,MED}}$ &
Eq. (\ref{eq:lq_kurtosis}) \\[1em]

\makecell[l]{Trimean-based LQ-kurtosis \\$K_{\mathrm{LQ,TRI}}$, $(p,c)=(1/4,1/4)$} &
Eq. (\ref{eq:lq_kurtosis_population}) &
$0.118$ &
Sample trimean-based LQ-kurtosis $\widehat{K}_{\mathrm{LQ,TRI}}$ &
Eq. (\ref{eq:lq_kurtosis}) \\[1em]

\makecell[l]{Gastwirth-based LQ-kurtosis \\$K_{\mathrm{LQ,G}}$, $(p,c)=(0.3,1/3)$} &
Eq. (\ref{eq:lq_kurtosis_population}) &
$0.117$ &
Sample Gastwirth-based LQ-kurtosis $\widehat{K}_{\mathrm{LQ,G}}$ &
Eq. (\ref{eq:lq_kurtosis}) \\
\hline

\end{tabular}
\end{table}
\clearpage\newpage

\section{Additional plots for synthetic signals}\label{appx_simul}
\begin{figure}[H]
   \centering
    \includegraphics[width=\textwidth]{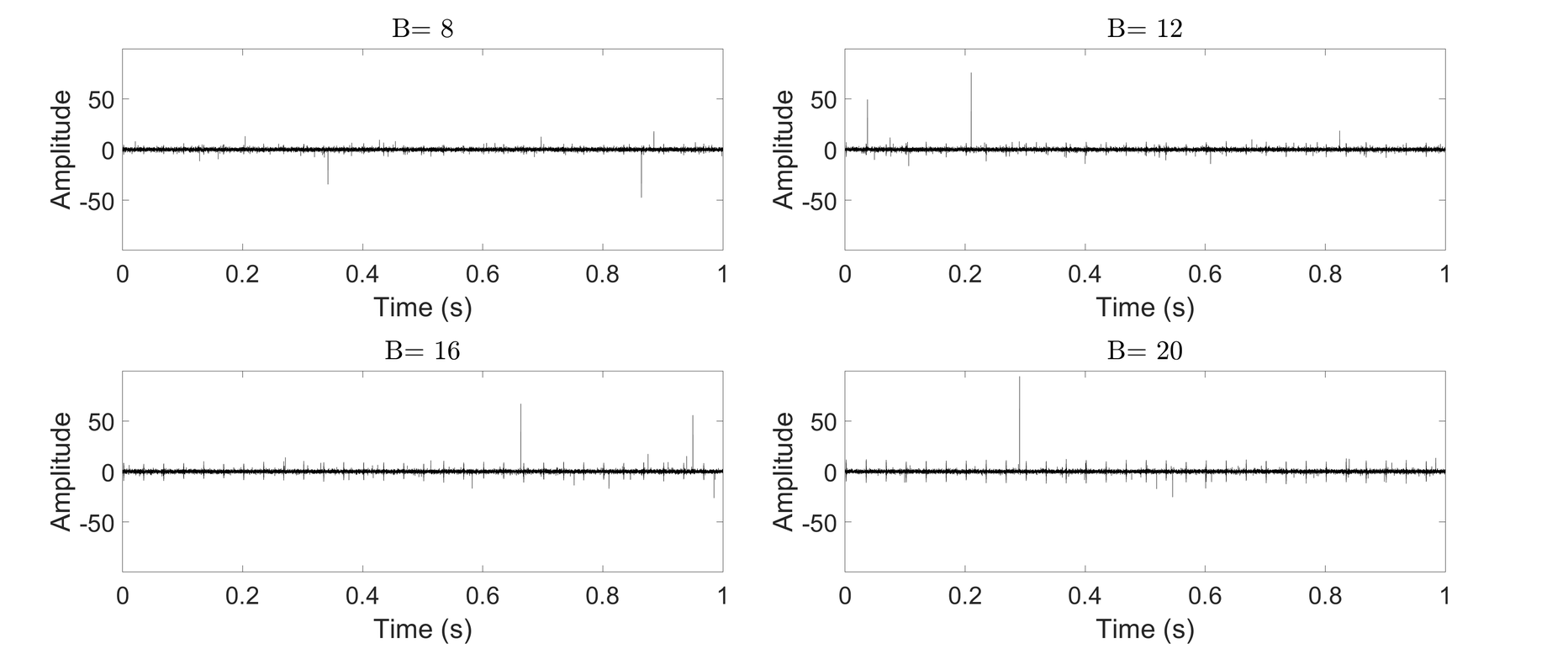}
    \caption{Example raw signals from scenario 1 with $\alpha = 1.95$ with different amplitudes of $B$.}
    \label{fig_stable_with_SOI}
\end{figure}

\begin{figure}[H]
    \centering
    \includegraphics[width=\textwidth]{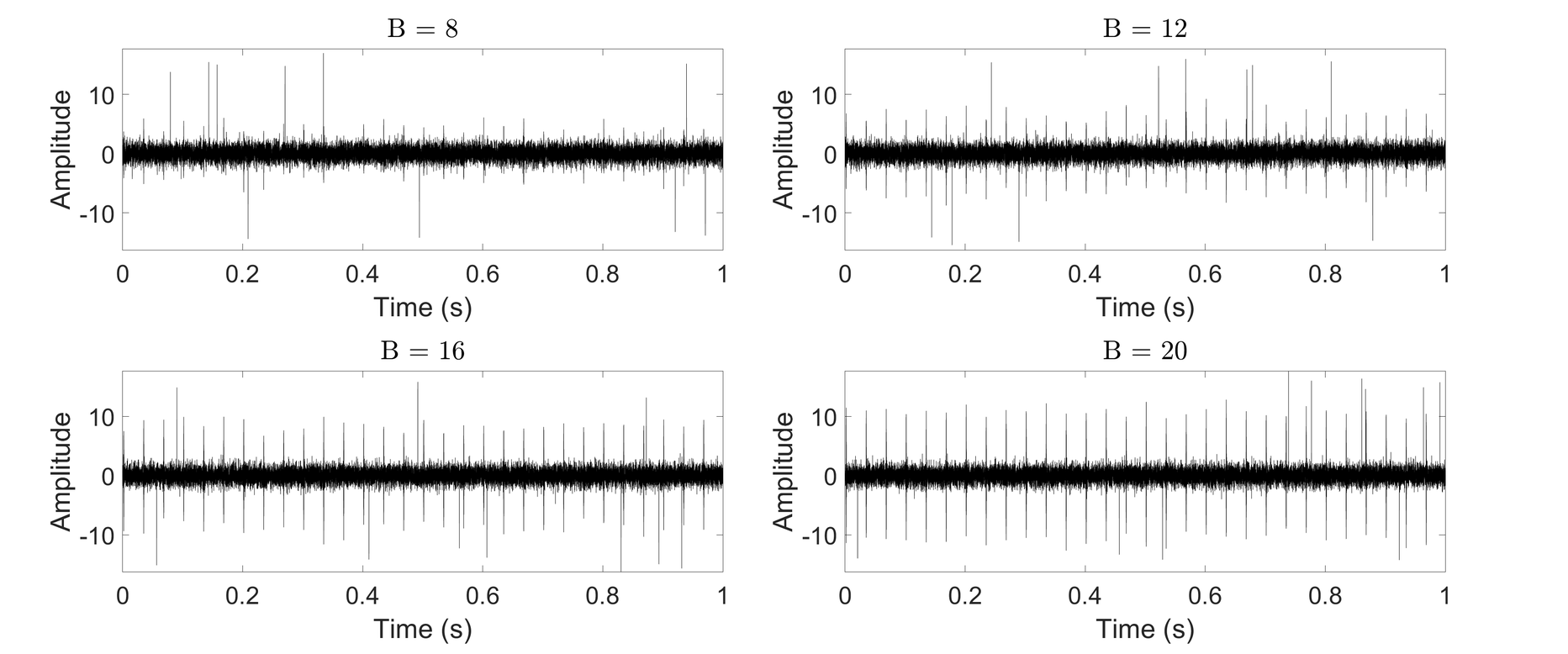}
    \caption{Example raw signals from scenario 2 with $p = 10$ and $A=15$ with different amplitudes of $B$.}
    \label{fig_outlies_SOI}
\end{figure}

In this part, we present the example trajectories of the signals from the adopted model for the selected value of the amplitude of SOI and the selected $\alpha$ value  in scenario 1 (see Fig.  \ref{fig_stable_with_SOI}) and the selected values of $p$ and $A$ in scenario 2 (see Fig. \ref{fig_outlies_SOI}).

\section{Definitions of selected performance metrics}
\label{app:definitions}

In this part we present the definitions of three metrics, that are commonly used to assess the interpretability of sample estimators: monotonicity, trendability, and robustness. We adopt established health-indicator properties from the prognostics literature \cite{coble2009, saxena2008, cobianchi2023, khan2018reliable} and implement them using trajectory-level definitions suitable for the present simulation study. monotonicity is quantified by the absolute Spearman rank correlation with the damage amplitude, trendability by the non-negative coefficient of determination of a linear fit to the damage amplitude, and robustness by the exponential relative-deviation measure introduced for degradation-feature evaluation.

Based on these well-established metrics, we also define a fitness score, as described below. Let $ Y=\{Y_1,Y_2,\ldots,Y_M\}$ denote one health-indicator trajectory, where $Y_j$ is the value of the indicator at the $j$th degradation level. The corresponding degradation variable is denoted by $B=\{B_1,B_2,\ldots,B_M\}=\{0,2,4,\ldots,20\}$, where $B_j$ is the imposed damage amplitude associated with $Y_j$.

\begin{itemize}

\item \textbf{Monotonicity \cite{documentationmatlab}.}
Monotonicity quantifies whether the health indicator changes consistently in
one direction as the degradation variable increases. The metric definition is as follows:

\begin{equation}
    M(Y;B)=
    \left|\operatorname{corr}_{\mathrm{Spearman}}(Y,B)\right|,
\end{equation}
where $\operatorname{corr}_{\mathrm{Spearman}}(\cdot,\cdot)$ denotes a Spearman's rank correlation defined in \cite{hauke2011comparison}. Its value lies in $[0,1]$: a value close to one indicates a strong monotonic association, while a value close to zero indicates a weak monotonic association. The absolute value means that both increasing and decreasing trajectories receive a high score; the metric does not distinguish the direction of the association.

\item \textbf{Trendability \cite{hi_robot_gears_2021}.}
Trendability measures how consistently the health indicator follows the
intended degradation variable. In this study, the reference variable is the
damage amplitude $B$. A convenient general definition is the squared
coefficient of determination of a linear model fitted to the trajectory:
\begin{equation}
    T(Y)=
    1-
    \frac{\displaystyle\sum_{j=1}^{M}
    \left(Y_j-\widehat{Y}_j\right)^2}
    {\displaystyle\sum_{j=1}^{M}
    \left(Y_j-\overline{Y}\right)^2},
\end{equation}
where $\widehat{Y}_j=\widehat{\beta}_0+\widehat{\beta}_1B_j$
denote the least-squares linear fit obtained from the pairs $(B_j,Y_j)$, $\widehat{\beta}_0,\widehat{\beta}_1$ are obtained coefficients, and $\overline{Y}=\frac{1}{M}\sum_{j=1}^{M}Y_j$ is the arithmetic mean of the HI trajectory.

Equivalently, this is the $R^2$ value of the fitted linear trend. Values closer to one indicate that the trajectory is well described by a consistent linear relationship with degradation, whereas lower values indicate stronger departures from a common trend.

The operational definition used
in the experiments is
\begin{equation}
    T(Y)=
    \max\left\{0,\,
    1-
    \frac{\displaystyle\sum_{j=1}^{M}
    \left(Y_j-\widehat{Y}_j\right)^2}
    {\displaystyle\sum_{j=1}^{M}
    \left(Y_j-\overline{Y}\right)^2}
    \right\}.
\end{equation}
If the total sum of squares in the denominator is zero, the implementation sets $T(Y)=0$.

\item \textbf{Robustness \cite{zhang2016degradation}.}
Robustness quantifies how little the observed health-indicator trajectory is affected by local random fluctuations relative to its underlying degradation behavior. To describe the calculation, let $\widetilde{Y}^{(s)}_j$ be a moving average of $Y_j$ that denote a smoothed version of the trajectory, where $s$ is the smoothing-window parameter, and let $e_j=\left|Y_j-\widetilde{Y}^{(s)}_j\right|$ denote the absolute local deviation from the smoothed degradation path. The implementation converts this deviation into a relative error using the
magnitude of the original HI value: $q_j=\frac{e_j}{|Y_j|}.$ Robustness is then defined as
\begin{equation}
    R(Y;s)=
    \frac{1}{M}\sum_{j=1}^{M}\exp(-q_j)
    =
    \frac{1}{M}\sum_{j=1}^{M}
    \exp\left(
    -\frac{\left|Y_j-\widetilde{Y}^{(s)}_j\right|}{|Y_j|}
    \right).
\end{equation}
A value close to one indicates that the observations remain close to their local moving-average trend relative to their magnitude. 
\end{itemize}

\noindent
The three criteria assess different aspects of a useful health indicator. To summarize the three complementary properties, we use the following combined score, called \textit{Fitness score}
\begin{equation}
    F(Y)=M(Y)+T(Y;B)+R(Y;5).
\end{equation}
If all three component metrics lie in $[0,1]$, then $F(Y)\in[0,3]$. A high fitness score therefore indicates a favorable joint balance of monotonicity, trendability, and robustness, but it does not identify which of these properties is responsible for the result. For this reason, the component metrics should always be reported together with the fitness score.

For the XJTU-SY data set, we also apply the Fisher criterion. This measure is commonly used to assess the separability of two data sets. In the considered case, the  Fisher criterion is defined by \cite{kolakowska2005fisher}
\begin{equation}\label{eq_Fisher}
FC(Y^*,Y^{**}) = \dfrac{\left(\overline{Y^*}-\overline{Y^{**}}\right)^2}{\hat{\sigma}^2_{Y^*}+\hat{\sigma}^2_{Y^{**}}}, 
\end{equation}
where $Y^*$ corresponds to values from HI curve for the first subset of signals corresponding to the healthy state of a machine, $Y^{**}$ denotes the values of the HI curve for the second subset of signals corresponding to the faulty state of a machine, $\hat{\sigma}^2_{Y^*}$ and $\hat{\sigma}^2_{Y^{**}}$ are the sample variances of $Y^*$ and $Y^{**}$, respectively, $\overline{(\cdot)}$ is an average value.

\section{Analysis of synthetic signals - rankings}
\label{app:rankings}

\begin{figure}[h!]
    \centering
    \includegraphics[width=0.85\textwidth]{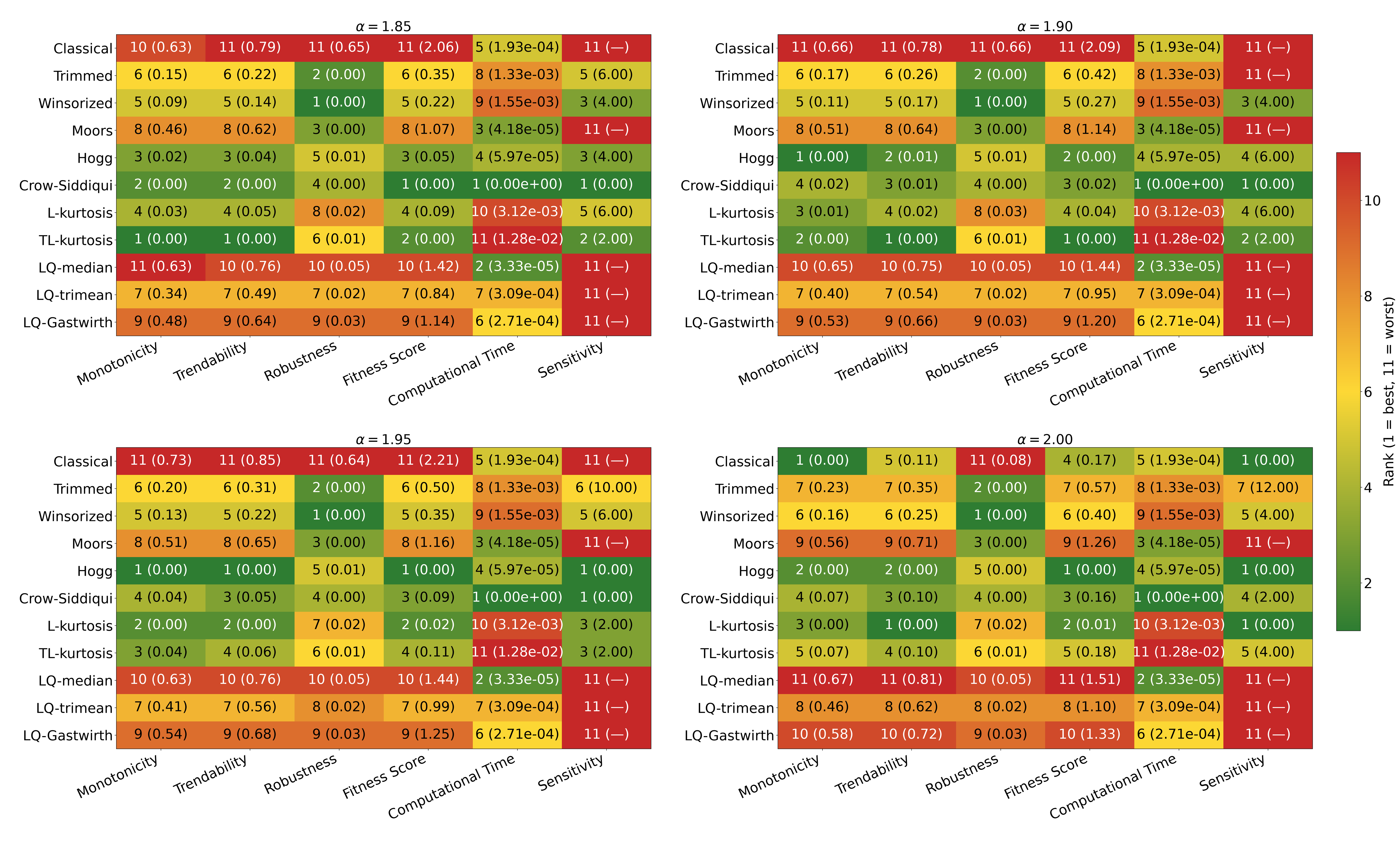}
    \caption{Multi-criterion ranking for scenario 1.}
    \label{fig:ranking_alpha}
\end{figure}

\begin{figure}[h!]
    \centering
    \includegraphics[width=0.85\textwidth]{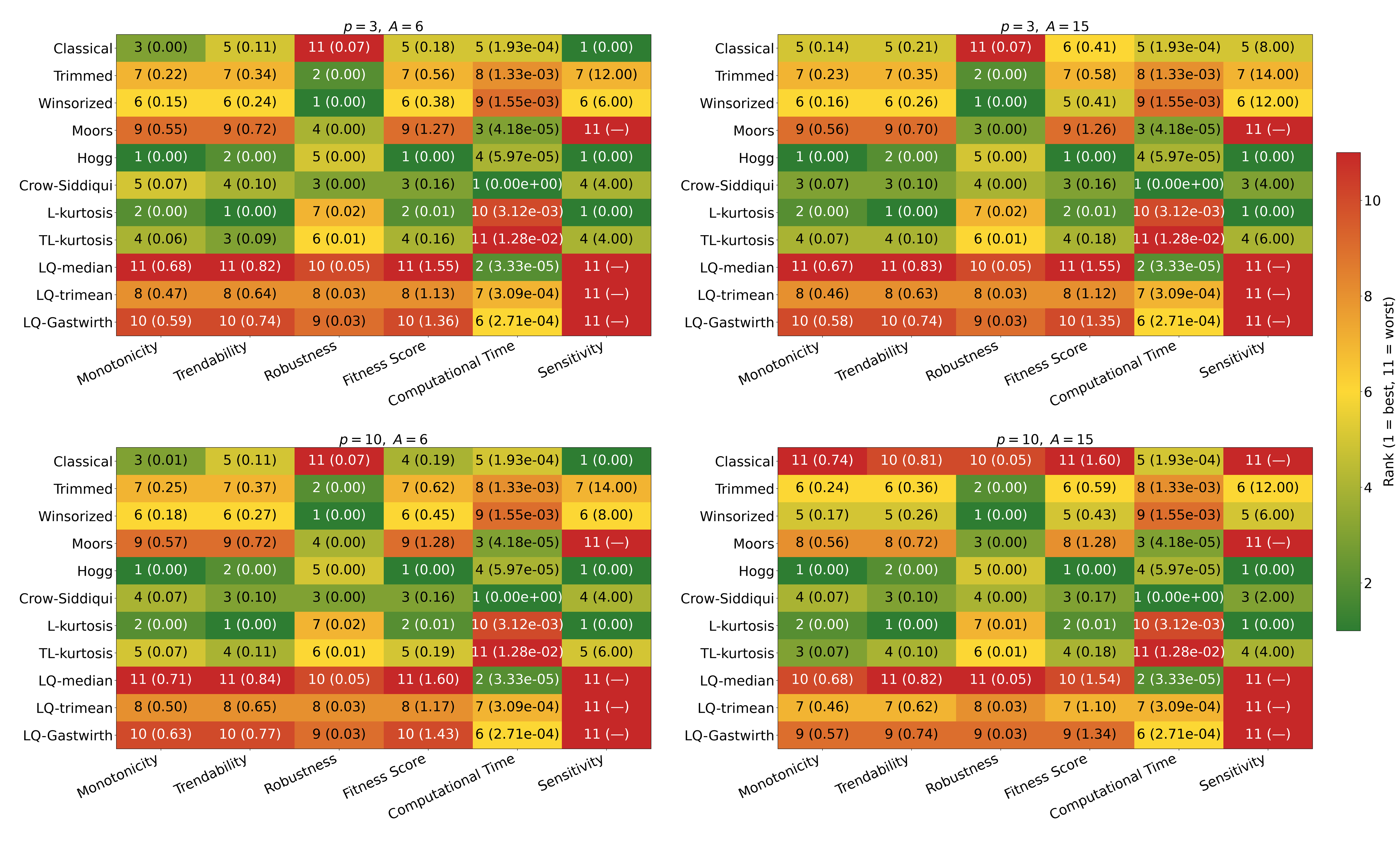}
    \caption{Multi-criterion ranking for scenario 2.}
    \label{fig:ranking_outliers}
\end{figure}

Rankings provide, for each fixed background-noise configuration, an explicit ordering (positions $1$--$11$, best to worst) on six criteria: monotonicity, trendability, robustness, and fitness score (mean over Monte Carlo replicates); sensitivity, defined as the smallest $B>0$ for which $S(B)\geq 90\%$; and  computational time (mean computational time from the benchmark table, shared across scenarios). Higher is better for the four trajectory metrics; lower is better for sensitivity and computational time. Within each scenario, ranks use minimum-rank tie-breaking. Estimators that never reach $90\%$ detection sensitivity are assigned the worst rank (tied last) for sensitivity in that scenario. Figs.~\ref{fig:ranking_alpha}  and~\ref{fig:ranking_outliers} display ranks and each cell has the following form: \texttt{rank (distance)}, where distance is the absolute gap to the best value in that scenario (metric units for quality scores, seconds for computational time). Color indicates rank (green: $1$; red: $11$). The analysis of the figures indicates that there is no single multi-criteria winner across all cases, although some methods consistently outperform others with respect to individual criteria. Importantly, the classical kurtosis ranks almost invariably last across all criteria.

\clearpage
\newpage

\section{Additional results for XJTU-SY data set}\label{appx_XJTU}

\begin{figure}[H]
    \centering
    \includegraphics[width=\textwidth]{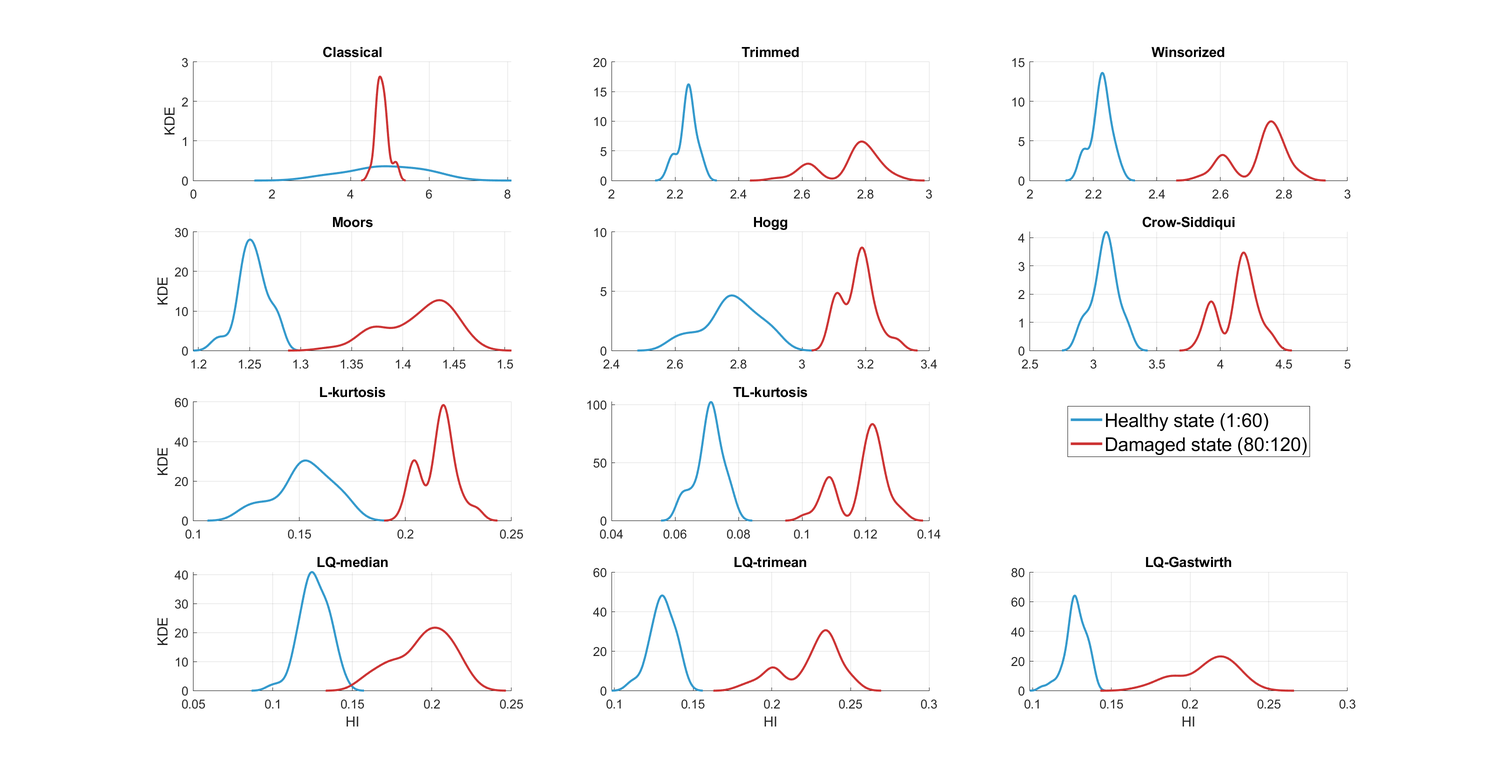}
    \caption{Comparison of KDE for HI values for different kurtosis estimators from healthy and faulty states.}
    \label{XJTU_ksdensity_raw}
\end{figure}

In this section, we present additional results derived for XJTU-SY data set. 
In Fig. \ref{XJTU_ksdensity_raw}, the comparison of KDEs for healthy and faulty states is presented.
To derive KDE, we use the HI values from consecutive segments of the HI trajectory $Y=\{Y_1,Y_2,\ldots,Y_M\}$. 
Then, KDE can be derived by \cite{kde}
\begin{equation}\label{kde_est}
    \mathrm{KDE}_{\mathrm{Y}}(c) = \frac{1}{M\delta}\sum\limits_{j=1}^M K\left(\frac{c-\mathrm{Y}_j}{h}\right),
\end{equation}
where $K(\cdot):\mathbb{R} \to \mathbb{R}$ is the kernel function, $h$ is the step size in the KDE, and $\delta>0$ is the smoothing bandwidth.

\end{document}